%% file: paper.tex
\documentclass[a4paper,11pt]{article}

\usepackage[dvipsnames]{xcolor}
\usepackage{jheppub}
\usepackage{graphicx}
\usepackage{amsmath,amssymb,amsthm,amsfonts}
\usepackage{booktabs}
\usepackage{slashed}
\usepackage{braket}
\usepackage[export]{adjustbox}
\usepackage{enumitem}
\usepackage{placeins}
\usepackage[normalem]{ulem}
\usepackage{multirow}
\usepackage{hyperref}
\usepackage{mathrsfs}  
\usepackage{dsfont}
\usepackage{todonotes}

\usepackage{verbatim}
\usepackage[T1]{fontenc}
\usepackage[utf8]{inputenc}
\usepackage{array}
\usepackage{wrapfig}
\usepackage{tabu}
\usepackage{longtable}
\usepackage{float}
\usepackage{caption}
\usepackage{subcaption}
\usepackage{tikz,tikz-3dplot}
\usetikzlibrary{calc,arrows.meta,shapes.geometric,decorations.markings,decorations.pathmorphing,positioning}
\usepackage{soul}
\usepackage[usestackEOL]{stackengine}
\usepackage{cancel}

\allowdisplaybreaks
\ifdefined\pdfsuppresswarningpagegroup\pdfsuppresswarningpagegroup=1\fi

\def\beq{\begin{equation}}
\def\eeq{\end{equation}}
\def\bea{\begin{eqnarray}}
\def\eea{\end{eqnarray}}

\input{Diagrams/DoubleBubble.tex}
\renewcommand{\imath}{\mathrm{i}}
\newcommand{\alphas}{\alpha_\mathrm{s}}

\definecolor{MRNoteColor}{rgb}{0.0,0.35,0.65}
\definecolor{SBNoteColor}{rgb}{0.75,0.35,0.00}
\definecolor{ASNoteColor}{rgb}{0.35,0.65,0.00}

\providecommand{\preprint}[1]{}

\preprint{SLAC-PUB-261113}

\title{A recipe for computing soft corrections to Higgs production at N$^4$LO in QCD}

\author{Sumit Banik,}
\emailAdd{banik@stanford.edu}

\author{Xin Guan,}
\emailAdd{xinguan2@stanford.edu}

\author{Bernhard Mistlberger,}
\emailAdd{bernhard.mistlberger@gmail.com}

\author{Michael S. Ruf,}
\emailAdd{mruf@slac.stanford.edu}

\author{Adi Suresh,}
\emailAdd{adisur@stanford.edu}

\affiliation{SLAC National Accelerator Laboratory, Stanford University, Stanford, CA 94309, USA}

\abstract{
We present a framework for computing partonic contributions to the inclusive gluon-fusion Higgs boson production cross section at hadron colliders at next-to-next-to-next-to-next-to-leading order (N$^4$LO) in QCD.
In particular, we compute the contribution to the inclusive and differential threshold soft function from the interference of one-loop amplitudes for Higgs boson production in association with two partons, working in the heavy-top effective theory. 
We outline in detail our computational strategy and present our results in electronically readable ancillary files.
We discuss our approach to integrand expansions, partial fraction decomposition, evaluating soft integrals, dimensional recurrence relations, and differential equations for soft, differential phase-space master integrals.
We also introduce a general approach to construct uniform transcendental bases for single-scale Feynman integrals.
To compute required master integrals, we develop a new eikonal variant of the auxiliary mass flow method that introduces the auxiliary mass directly into the linear propagators and enables us to reconstruct the analytic coefficients from high-precision numerical values using the PSLQ algorithm.
Independently, we also evaluate the inclusive master integrals using Mellin--Barnes representations, providing a stringent cross-check of our auxiliary mass flow results.
}
\begin{document}
\maketitle

\input{Chapters/Introduction.tex}
\input{Chapters/Threshold.tex}
\input{Chapters/SoftPhaseSpace.tex}
\input{Chapters/IntegrandExpansion.tex}
\input{Chapters/PartialFractions.tex}
\input{Chapters/DifferentialEquations.tex}
\input{Chapters/DimensionalRecurrence.tex}

\input{Chapters/PhaseSpaceIntegralsAMFlow.tex}
\input{Chapters/PhaseSpaceIntegralsMB_v2.tex}

\input{Chapters/Results.tex}
\input{Chapters/Conclusions.tex}

\section*{Acknowledgments}
We thank Lance Dixon for helpful discussions.
MR, XG, SB, AS, and BM are supported by the United States Department of Energy under Contract DE-AC02-76SF00515. SB is also supported by the Swiss National Science Foundation Project No.\ P500-2\_235325.


\addcontentsline{toc}{section}{References}
\bibliographystyle{jhep}
\bibliography{refs}

\end{document}

%% file: Diagrams/DoubleBubble.tex
\newcommand{\DoubleBubbleDiagram}{%
\begin{tikzpicture}[baseline=(current bounding box.center), scale=0.6]
    \tikzset{
        scalarline/.style={line width=0.9pt},
        higgsline/.style={double, double distance=1.2pt, line width=0.8pt}
    }
    \coordinate (VL) at (-5.0,0);
    \coordinate (AL) at (-2.6,0);
    \coordinate (AR) at (2.6,0);
    \coordinate (VR) at (5.0,0);
    \draw[scalarline] (VL) -- ++(135:1.1) node[left] {$p_1$};
    \draw[scalarline] (VL) -- ++(-135:1.1) node[left] {$p_2$};
    \draw[scalarline] (VR) -- ++(45:1.1) node[right] {$p_1$};
    \draw[scalarline] (VR) -- ++(-45:1.1) node[right] {$p_2$};
    \draw[scalarline] (VL) to[bend left=65] (AL);
    \draw[scalarline] (VL) to[bend right=65] (AL);
    \draw[scalarline] (AR) to[bend left=65] (VR);
    \draw[scalarline] (AR) to[bend right=65] (VR);
    \draw[scalarline] (AL) to[out=60,in=120] node[pos=0.25,above left=-1pt] {$p_3$} (AR);
    \draw[scalarline] (AL) to[out=-60,in=-120] node[pos=0.25,below left=-1pt] {$p_4$} (AR);
    \draw[higgsline] (VL) to[out=70,in=110] node[pos=0.25,above left=-1pt] {$p_h$} (VR);
    \draw[white, line width=5pt] (0,-1.6) -- (0,3.0);
    \draw[dashed, thick] (0,-1.6) -- (0,3.0);
    \node at (-3.8,-1.75) {\small $\mathrm{Bub}(s_{34})$};
    \node at (3.8,-1.75) {\small $\mathrm{Bub}^*(s_{34})$};
\end{tikzpicture}%
}

%% file: Chapters/Introduction.tex
\section{Introduction}
Since the discovery of the Higgs boson at the Large Hadron Collider (LHC)~\cite{ATLAS:2012yve,CMS:2012qbp} in 2012, precision measurements of its production cross section have become central to tests of the Standard Model.
As the experimental precision of Higgs cross-section measurements improves with the order-of-magnitude increase in data expected from the upcoming High-Luminosity LHC (HL-LHC)~\cite{ZurbanoFernandez:2020cco}, theoretical predictions must achieve comparable accuracy~\cite{Cepeda:2019klc} to fully harness the potential of these data.
In this article, we take a step towards this goal by computing a contribution to inclusive Higgs boson production via gluon fusion at next-to-next-to-next-to-next-to-leading order (N$^4$LO) in QCD.

Gluon fusion~\cite{Georgi:1977gs} is the dominant Higgs boson production mechanism at the LHC due to the large gluon luminosity and the size of the top-quark Yukawa coupling. Therefore, making accurate predictions for its cross section is essential for precision phenomenology.
The QCD corrections to this process are large, as was already evident in the 1990s at next-to-leading order (NLO)~\cite{Dawson:1990zj,Graudenz:1992pv,Spira:1995rr}.
This has motivated the computation of higher-order QCD corrections to improve the precision of these predictions.
The limit of an infinitely massive top quark is described by heavy-top effective theory (EFT) in which the Higgs boson couples directly to gluons~\cite{Inami:1982xt,Shifman:1978zn,Spiridonov:1988md,Wilczek:1977zn}.
This EFT captures the dominant effects of perturbative corrections to the cross section and the next-to-next-to-leading order (NNLO) corrections were computed in refs.~\cite{Anastasiou:2002yz,Harlander:2002wh,Ravindran:2003um}, followed by the next-to-next-to-next-to-leading order (N$^3$LO) corrections.
At N$^3$LO, the leading soft-virtual contribution~\cite{Anastasiou:2014vaa,Li:2014afw} and the first sub-leading term in the expansion around the Higgs boson production threshold~\cite{Anastasiou:2014lda} were computed first.
Subsequently, including sufficiently many terms in this expansion yielded an accurate prediction for the inclusive hadronic cross section~\cite{Anastasiou:2015vya}, which was the first N$^3$LO prediction for an LHC cross section.
The full kinematic dependence of the partonic coefficient functions was later determined exactly within the same EFT~\cite{Mistlberger:2018etf}, confirming the accuracy of the earlier inclusive prediction and removing the uncertainty from truncating the threshold expansion.
For precision phenomenology, these EFT results must also be supplemented by finite quark mass effects, which have been studied through corrections to the heavy-top approximation and exact calculations in full QCD~\cite{Marzani:2008az,Harlander:2009bw,Harlander:2009mq,Pak:2009dg,Harlander:2009my,Czakon:2021yub,Bonciani:2022jmb,Czakon:2023kqm,Czakon:2024ywb,Niggetiedt:2024nmp}.
Combining these ingredients with electroweak corrections~\cite{Aglietti:2004nj,Actis:2008ug,Actis:2008ts,Anastasiou:2008tj,Bonetti:2017ovy,Bonetti:2018ukf,Becchetti:2020wof} enabled precise comparisons of LHC measurements with Standard Model predictions~\cite{Anastasiou:2016cez,LHCHiggsCrossSectionWorkingGroup:2016ypw}.
Even at N$^3$LO, however, the uncertainty from missing higher-order QCD corrections, as estimated by scale variation, remains at the level of 2.5\%~\cite{Anastasiou:2016cez,Dulat:2018rbf}.
This residual uncertainty is comparable to that from the parton distribution functions and motivates extending the calculation to N$^4$LO.

The N$^3$LO calculation also suggests how to approach this next order, since it demonstrated the usefulness of computing contributions with different final-state parton multiplicities separately.
Although not physical on their own, these contributions are individually gauge invariant, which allows the full calculation to proceed in stages.
At N$^3$LO, the purely virtual corrections~\cite{Gehrmann:2005pd,Baikov:2009bg,Gehrmann:2010ue,Gehrmann:2010tu}, results with one emitted parton~\cite{Kilgore:2013gba,Anastasiou:2013mca,Dulat:2014mda,Duhr:2014nda} and methods for soft phase-space integrals with two or three emitted partons~\cite{Anastasiou:2013srw,Anastasiou:2015yha,Zhu:2014fma,Li:2014bfa} were essential.
The same approach is now being pursued at N$^4$LO, where
the four-loop gluon form factor required for the purely virtual contribution has been computed analytically~\cite{Lee:2022nhh}, following results for its fermionic contributions~\cite{Lee:2021uqq} and infrared poles~\cite{vonManteuffel:2020vjv,Agarwal:2021zft}, and the contribution with one emitted parton from the interference of one- and two-loop amplitudes, denoted by RVV$\times$V, is also available~\cite{Mistlberger:2025ksa}.
The phase-space integrand for the three-loop contribution with one emitted parton was computed in ref.~\cite{Guan:2026igf}.

In this article, we add a further piece to this program by computing the contribution from the squared one-loop amplitudes for Higgs boson production in association with two partons.
In analogy with RVV$\times$V in ref.~\cite{Mistlberger:2025ksa}, we refer to it as the ``double-real single-virtual cross single-virtual'' or RRV$\times$V contribution.
We work in the same heavy-top EFT as discussed above and retain the leading term in the threshold expansion, for which both emitted partons are soft.
Specifically, we focus on the contribution to the purely soft loop momentum region, which gives the contribution to the RRV$\times$V threshold soft function. 
Other momentum regions contributing to the partonic RRV$\times$V  cross section can simply be obtained from already available contributions in the literature. 
In the soft limit, the RRV$\times$V contribution to the soft function is expressible in terms of soft master integrals, which can contain linear (eikonal) propagators on both sides of the phase-space cut.

The evaluation of these soft master integrals is one of the main challenges of this calculation.
To compute them, we develop a new eikonal variant of the auxiliary mass flow method~\cite{Liu:2017jxz,Liu:2020kpc}, building on its formulation for linear propagators~\cite{Liu:2022tji}.
We implement this variant in a private version of \texttt{AMFlow}~\cite{Liu:2022chg} by introducing the auxiliary mass directly into the linear propagators and applying the flow successively to both sides of the phase-space cut.
This reduces the boundary conditions to simpler integrals and allows us to solve the resulting differential equations numerically to very high precision.
From these numerical values, we then reconstruct the analytic coefficients of the Laurent expansions in the dimensional regulator $\epsilon$ with the PSLQ algorithm~\cite{Ferguson:1999pslq} and find that they are given by multiple zeta values.
We validate these results with dimensional recurrence relations~\cite{Tarasov:1996br,Lee:2009dh} and with an independent evaluation of Mellin--Barnes (MB) representations of the master integrals, which we derive following refs.~\cite{Anastasiou:2013srw,Anastasiou:2015yha}.

The remainder of this article is organized as follows.
In section~\ref{sec:Setup}, we introduce the RRV$\times$V partonic cross section and soft function and define the objects of this calculation.
Next, in section~\ref{sec:PS} we parametrize the soft double-real emission phase spaces we will integrate over and discuss the properties of such phase space integrals.
Then, in section~\ref{sec:Integrand} we discuss our method for the construction of the soft integrand of our loop and phase space integrals that make up the desired scattering cross section.
Subsequently, in section~\ref{sec:pfrac} we introduce a method to eliminate relations among Feynman integrals with linear propagators via systematic partial fractioning.
We discuss the computation of soft, differential phase space master integrals via the method of differential equations in section~\ref{sec:DE}.
In section~\ref{sec:DimShift} we review dimensional recurrence relations and highlight their relation to differential equations.
We then compute soft, inclusive master integrals with the eikonal variant of the auxiliary mass flow method in section~\ref{sec:AMFlow} and cross-check them by evaluating their MB representations in section~\ref{sec:MB}.
Finally, we present our results in section~\ref{sec:Results} and conclude in section~\ref{sec:Conclusions}.

%% file: Chapters/Threshold.tex
\section{Higgs boson production at threshold}
\label{sec:Setup}

In this section, we define the objects which we compute in this article.
We start from the hadronic cross section and its factorization into parton distribution functions and partonic cross sections, both for the inclusive cross section and for the cross section differential in the momentum of the Higgs boson.
We then review the factorization of the partonic cross section near the production threshold into a hard function and a soft function.
The soft function is the central object of this article, and we conclude this section by specifying the contributions we compute.

\subsection{The hadronic cross section}
\label{sec:Threshold_hadronic}

We consider the production of a Higgs boson in the collision of two protons with momenta $P_1$ and $P_2$ and squared center-of-mass energy $S$.
The Higgs boson is a color singlet, and the collinear factorization theorem expresses the inclusive hadronic cross section $\sigma$ as a convolution of the parton distribution functions $f_i$ with partonic cross sections $\hat\sigma_{ij}$ for the scattering of two partons $i$ and $j$,
\beq\label{eq:Threshold_hadronic}
\sigma=\tau\sum_{i,j}\Big[f_i\otimes\frac{\hat\sigma_{ij}}{z}\otimes f_j\Big](\tau)\,.
\eeq
The convolution of two functions is defined as
\beq\label{eq:Threshold_conv}
\big[f\otimes g\big](y)=\int_0^1\mathrm{d}y_1\,\mathrm{d}y_2\,\delta(y-y_1y_2)\,f(y_1)\,g(y_2)\,.
\eeq
The partons carry the momenta $p_1=x_1P_1$ and $p_2=x_2P_2$, where $x_1$ and $x_2$ are the momentum fractions.
The partonic cross section depends on the kinematic variables
\beq\label{eq:Threshold_z}
\tau=\frac{m_H^2}{S}\,,\qquad
s=(p_1+p_2)^2=x_1x_2S\,,\qquad
z=\frac{m_H^2}{s}=\frac{\tau}{x_1x_2}\,,\qquad
\bar z=1-z\,,
\eeq
where $m_H$ is the mass of the Higgs boson.
The production threshold, where the initial-state partons provide just enough energy to produce the Higgs boson, is reached as $\bar z\to0$.

We compute the partonic cross section in an EFT in which the top quark has infinite mass, and its degrees of freedom are integrated out, and all other quarks are massless~\cite{Wilczek:1977zn,Shifman:1978zn,Inami:1982xt,Spiridonov:1988md}.
The Higgs boson then couples to gluons through the Lagrangian
\beq\label{eq:Threshold_LEFT}
\mathcal{L}_{\text{EFT}}=\mathcal{L}_{\text{SM},5}-\frac{1}{4}\,C^0\,H\,G^a_{\mu\nu}G_a^{\mu\nu}\,,
\eeq
where $\mathcal{L}_{\text{SM},5}$ is the Standard Model Lagrangian with five massless quark flavors, $H$ is the Higgs field, $G^a_{\mu\nu}$ is the gluon field-strength tensor, and $C^0$ is the bare Wilson coefficient~\cite{Chetyrkin:1997iv,Kramer:1996iq,Chetyrkin:1997un,Schroder:2005hy,Chetyrkin:2005ia,Gerlach:2018hen}.
We define the bare coupling stripped of the usual $\overline{\text{MS}}$ factors by
\beq\label{eq:Threshold_as0}
a_s^0=\frac{\alphas^0}{\pi}\,(4\pi)^{\epsilon}\,e^{-\epsilon\gamma_E},\,
\eeq
where $\gamma_E$ is the Euler--Mascheroni constant and $\epsilon$ is the dimensional regulator, with $d=4-2\epsilon$.
We expand the partonic cross section in the bare strong coupling $\alpha_s^0$ in terms of coefficient functions $\eta_{ij}^{(n)}$,
\beq\label{eq:Threshold_PCF}
\frac{\hat\sigma_{ij}}{z}=\hat\sigma_0\,(C^0)^2\sum_{n=0}^{\infty}\Big(a_s^0\Big)^n\,\eta^{\text{incl},(n)}_{ij}(z)\,,\qquad
\hat\sigma_0=\frac{\pi}{8D_A}\,.
\eeq
The constant $\hat\sigma_0$ contains the constants of the Born cross section, and $D_A=n_c^2-1$ is the dimension of the adjoint representation of $\text{SU}(n_c)$, with number of colors $n_c$.
The label ``incl'' distinguishes the inclusive coefficient functions from the differential coefficient functions, which we introduce next.

\subsection{Higgs-differential cross sections}
\label{sec:Threshold_diff}

Many observables depend only on the momentum of the Higgs boson $p_H$, for example its rapidity $Y$ or transverse momentum $p_T$.
We call the corresponding cross sections Higgs-differential~\cite{Dulat:2017brz}.
Their factorization into parton densities and partonic cross sections has the same structure as eq.~\eqref{eq:Threshold_hadronic},
\beq\label{eq:Threshold_hadronic_diff}
\frac{\mathrm{d}\sigma}{\mathrm{d}Y\,\mathrm{d}p_T^2}=\sum_{i,j}\int_0^1\mathrm{d}x_1\,\mathrm{d}x_2\;f_i(x_1)\;\frac{\mathrm{d}\hat\sigma_{ij}(x_1,x_2)}{\mathrm{d}Y\,\mathrm{d}p_T^2}\;f_j(x_2)\,.
\eeq
Here, the partonic cross section depends on the momentum fractions $x_1$ and $x_2$ separately, not only through their product.
Consequently, the convolution of eq.~\eqref{eq:Threshold_conv} becomes an integral over both of $x_1$ and $x_2$ at fixed $Y$ and $p_T$.

As the Higgs boson is a color singlet, the partonic cross section depends only on the total momentum of the recoiling radiation, rather than on the momenta of individual emissions.
\beq\label{eq:Threshold_k}
k=p_1+p_2-p_H\,.
\eeq
We parametrize the momentum of the Higgs boson by the following dimensionless invariants.
\beq\label{eq:Threshold_wwx}
w_1=1-\frac{2p_1\!\cdot p_H}{s}=\frac{2p_1\!\cdot k}{s}\,,\qquad
w_2=1-\frac{2p_2\!\cdot p_H}{s}=\frac{2p_2\!\cdot k}{s}\,,\qquad
x=\frac{k^2}{s\,w_1w_2}\,.
\eeq
In the physical region, $w_1,w_2\geq0$ and $0\leq x\leq1$.
Introducing $z$ from eq.~\eqref{eq:Threshold_z}, the on-shell condition of the Higgs boson (i.e. $p_H^2 = m_H^2$) can then be expressed as
\beq\label{eq:Threshold_onshell}
z=1-w_1-w_2+w_1w_2\,x\,,
\eeq
and the rapidity and transverse momentum of the Higgs boson are given by
\beq\label{eq:Threshold_YpT}
Y=\frac{1}{2}\log\frac{x_1(1-w_2)}{x_2(1-w_1)}\,,\qquad
p_T^2=s\,w_1w_2\,(1-x)\,.
\eeq
Hence, specifying $w_1$, $w_2$ and $x$ at fixed $x_1$ and $x_2$ is equivalent to specifying $Y$ and $p_T$.

We define the Higgs-differential coefficient functions $\eta^{	\mathrm{diff},(n)}_{ij}$ by factoring out the on-shell condition of the Higgs boson,
\beq\label{eq:Threshold_PCF_diff}
\frac{1}{z}\frac{\mathrm{d}\hat\sigma_{ij}}{\mathrm{d}w_1\,\mathrm{d}w_2\,\mathrm{d}x}=\hat\sigma_0\, (C^0)^2\,\delta\big(\bar z-w_1-w_2+w_1w_2\,x\big)\sum_{n=0}^{\infty}	\Big(a_s^0\Big)^n\,\eta^{\text{diff},(n)}_{ij}(w_1,w_2,x)\,.
\eeq
Integrating over the differential variables of the Higgs boson recovers the inclusive coefficient functions of eq.~\eqref{eq:Threshold_PCF},
\beq\label{eq:Threshold_incl_from_diff}
\eta^{\text{incl},(n)}_{ij}(z)=\int\mathrm{d}w_1\,\mathrm{d}w_2\,\mathrm{d}x\;\delta\big(\bar z-w_1-w_2+w_1w_2\,x\big)\,\eta^{\text{diff},(n)}_{ij}(w_1,w_2,x)\,.
\eeq
We consider the inclusive and differential cross sections in this article.
They are both obtained from the same integrand (i.e., the squared amplitude) and differ only in their phase-space integrations.
In particular, the inclusive cross section involves an additional integration over $w_1$, $w_2$, and $x$.

\subsection{Coefficient functions from scattering amplitudes}
\label{sec:Threshold_amps}

The coefficient functions are computed from scattering amplitudes in conventional dimensional regularization with $d=4-2\epsilon$.
In the remainder of this article, all coefficient functions and soft functions are bare and expanded in the bare coupling.
We expand the amplitude $\mathcal{A}_{ij\to H+m}$ in $a_s^0$ for the production of the Higgs boson and $m$ partons, with the Wilson coefficient $C^0$ stripped off:
\beq\label{eq:Threshold_Aexp}
\mathcal{A}_{ij\to H+m}=\sum_{L=0}^{\infty}\big(a_s^0\big)^{m/2+L}\mathcal{A}^{(L)}_{ij\to H+m}\,,
\eeq
where $L$ is the number of loops.
The coefficient function at order $n$ is then obtained from the interference of amplitudes, integrated over the phase space of all final-state particles~\cite{Anastasiou:2015yha,Mistlberger:2025ksa}:
\beq\label{eq:Threshold_PCFbare}
\eta^{\text{incl},(n)}_{ij}(z)=\frac{N_{ij}}{2m_H^2\,\hat\sigma_0}\sum_{m=0}^{n}\int\mathrm{d}\Phi^{\text{incl}}_{H+m}\sum_{\text{col, pol}}\,\sum_{L+L'=n-m}\mathcal{A}^{(L)}_{ij\to H+m}\,\mathcal{A}^{\dagger\,(L')}_{ij\to H+m}\,.
\eeq
Here, $\mathrm{d}\Phi^{\text{incl}}_{H+m}$ is the phase-space measure of the Higgs boson and $m$ massless partons, symmetry factors for identical partons are understood, and $N_{ij}$ averages over the colors and polarizations of the incoming partons (see ref.~\cite{Mistlberger:2025ksa} for explicit expressions).
Eq.~\eqref{eq:Threshold_PCFbare} organizes the calculation by the number of real emissions $m$ and by the number of loops $L$ and $L'$ in the amplitude and in its complex conjugate.
The renormalized coefficient functions follow from the sum of all bare contributions at a given order after ultraviolet renormalization and collinear factorization, which we do not discuss here.

To obtain the Higgs-differential coefficient functions, we decompose the phase-space measure as
\beq\label{eq:Threshold_dPhi}
\mathrm{d}\Phi^{\text{incl}}_{H+m}=\mathrm{d}w_1\,\mathrm{d}w_2\,\mathrm{d}x\;\delta\big(\bar z-w_1-w_2+w_1w_2\,x\big)\,\mathrm{d}\Phi^{\text{diff}}_{H+m}\,,
\eeq
where $\mathrm{d}\Phi^{\text{diff}}_{H+m}$ includes the integration over the momenta of the $m$ radiated partons at fixed total momentum $k$, as well as over the azimuthal orientation of the Higgs transverse momentum.
We give it explicitly in the next section.
The full differential coefficient function $\eta^{\text{diff},(n)}_{ij}$ is then given by eq.~\eqref{eq:Threshold_PCFbare} with the inclusive phase-space measure $\mathrm{d}\Phi^{\text{incl}}_{H+m}$ replaced by the differential phase-space measure $\mathrm{d}\Phi^{\text{diff}}_{H+m}$.

\subsection{Threshold factorization and the soft function}
\label{sec:Threshold_factorization}

Near the production threshold, described by $\bar z\to0$, the Higgs boson is produced almost at rest in the partonic center-of-mass frame, and all additional radiation is soft.
In terms of the Higgs-differential variables, this corresponds to the limit $w_1,w_2\to0$ at fixed $x$, and eq.~\eqref{eq:Threshold_onshell} reduces to $\bar z=w_1+w_2$.
At leading power in $\bar z$, only the gluon-fusion channel contributes.
Channels with incoming quarks are power suppressed because they require soft-quark emission.
In this limit, both coefficient functions factorize into so-called hard and soft functions~\cite{Sterman:1986aj,Catani:1989ne,Becher:2009cu}.
\beq\label{eq:Threshold_factorization}
\eta^{\text{incl}}_{gg}(z)=H\;\mathcal{S}^{\text{incl}}_{\text{adj}}(\bar z)+\ldots\,,\qquad
\eta^{\text{diff}}_{gg}(w_1,w_2,x)=H\;\mathcal{S}^{\text{diff}}_{\text{adj}}(w_1,w_2,x)+\ldots\,,
\eeq
where the dots denote terms suppressed by powers of $\bar z$, $w_{1}$, or $w_{2}$.
The hard function $H$ describes the production of the Higgs boson from two gluons at the scale $m_H$.
It is given by the squared modulus of the Higgs–gluon form factor, evaluated at timelike momentum transfer $m_H^2$, normalized by its tree-level counterpart. 
The form factor is known through four loops~\cite{Gehrmann:2005pd,Baikov:2009bg,Gehrmann:2010ue,Lee:2022nhh}.
Since it depends only on $m_H$, it is a dimensionally regulated constant at fixed order and does not depend on $\bar z$, $w_1$, $w_2$ or $x$.
The soft function $\mathcal{S}_{\text{adj}}$ describes soft radiation emitted by the two incoming gluons, with the label ``adj'' indicating their transformation under the adjoint representation of the color group.
It is defined by eq.~\eqref{eq:Threshold_factorization}, as the soft limit of the scattering cross section with the hard function divided out.
Equivalently, it can be written as the vacuum expectation value of a product of soft Wilson lines in the directions of the incoming partons, or, at the level of amplitudes, in terms of soft currents~\cite{Catani:1999ss,Zhu:2020ftr,Czakon:2022dwk,Catani:2021kcy}.

We distinguish two soft functions.
The function $\mathcal{S}^{\text{diff}}_{\text{adj}}$ is differential in the total momentum $k$ of the radiation, and therefore describes a differential cross section in the rapidity and the transverse momentum of the Higgs boson.
The function $\mathcal{S}^{\text{incl}}_{\text{adj}}$ is inclusive and depends only on the energy of the radiation.
At leading power, eq.~\eqref{eq:Threshold_incl_from_diff} becomes
\beq\label{eq:Threshold_S_incl}
\mathcal{S}^{\text{incl}}_{\text{adj}}(\bar z)=\int\mathrm{d}w_1\,\mathrm{d}w_2\,\mathrm{d}x\;\delta\big(\bar z-w_1-w_2\big)\,\mathcal{S}^{\text{diff}}_{\text{adj}}(w_1,w_2,x)\,.
\eeq
Both functions are expanded in the coupling $a_s^0$ of eq.~\eqref{eq:Threshold_as0},
\beq\label{eq:Threshold_S_exp}
\mathcal{S}^{\text{incl/diff}}_{\text{adj}}=\sum_{n=0}^{\infty}\big(a_s^0\big)^n\,\mathcal{S}^{\text{incl/diff},(n)}_{\text{adj}}\,,
\eeq
and each order is given by a sum over the number of real emissions and loops in the amplitude and its complex conjugate, akin to eq.~\eqref{eq:Threshold_PCFbare}.
Specifically, the leading order contribution of \eqref{eq:Threshold_S_exp} is given by:
\beq
\mathcal{S}^{\text{diff},(0)}_{\text{adj}} = \delta(w_1) \delta(w_2) \delta(x).
\eeq
We label each contribution by its number of real final state partons and included loops.
For example, $\mathcal{S}^{\text{RR}}$ denotes the double-real emission of two partons at tree level, which contributes at NNLO.

\subsection{The \texorpdfstring{RRV$\times$V}{RRV×V} contribution}
\label{sec:Threshold_RRVxV}

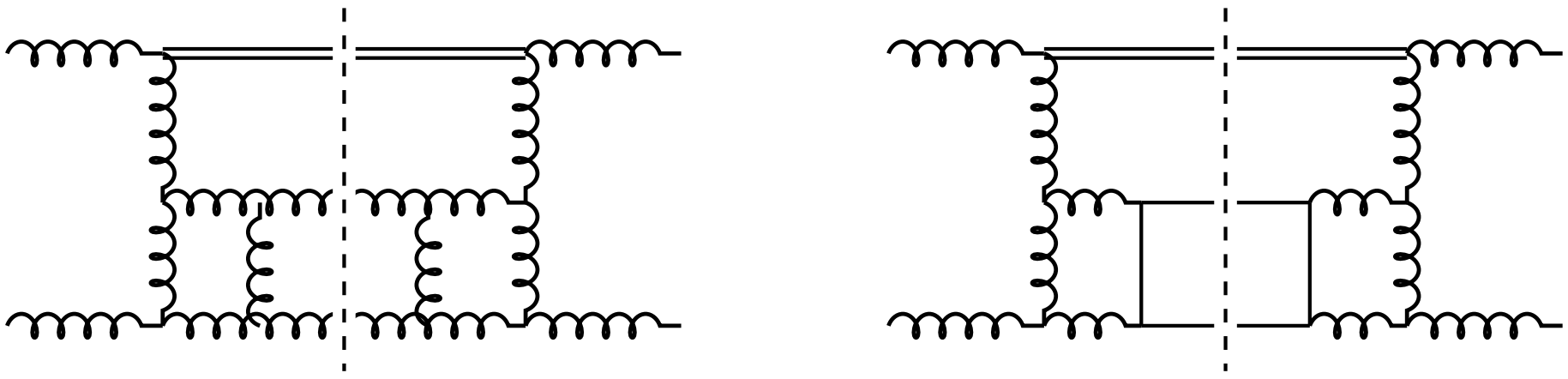
\begin{figure}[t]
\centering
\begin{tikzpicture}[scale=1.0]
    \tikzset{
        gluonline/.style={decorate, decoration={coil, aspect=0.65, amplitude=2.6pt, segment length=5.8pt}, line width=0.9pt},
        fermionline/.style={thick},
        higgsline/.style={double, double distance=1.2pt, line width=0.8pt}
    }
    \begin{scope}[xshift=-3.4cm]
        \coordinate (TL) at (-2.6,1.0);
        \coordinate (TA) at (-1.4,1.0);
        \coordinate (TB) at (1.4,1.0);
        \coordinate (TR) at (2.6,1.0);
        \coordinate (BL) at (-2.6,-1.1);
        \coordinate (BA) at (-1.4,-1.1);
        \coordinate (BB) at (1.4,-1.1);
        \coordinate (BR) at (2.6,-1.1);
        \coordinate (IL) at (-1.4,-0.15);
        \coordinate (IR) at (1.4,-0.15);
        \coordinate (VL) at (-0.65,-1.1);
        \coordinate (VR) at (0.65,-1.1);
        \coordinate (UL) at (-0.65,-0.15);
        \coordinate (UR) at (0.65,-0.15);
        \draw[gluonline] (TL) -- (TA);
        \draw[higgsline] (TA) -- (TB);
        \draw[gluonline] (TB) -- (TR);
        \draw[gluonline] (TA) -- (IL);
        \draw[gluonline] (TB) -- (IR);
        \draw[gluonline] (IL) -- (BA);
        \draw[gluonline] (IR) -- (BB);
        \draw[gluonline] (IL) -- (IR);
        \draw[gluonline] (BA) -- (BB);
        \draw[gluonline] (BL) -- (BA);
        \draw[gluonline] (BB) -- (BR);
        \draw[gluonline] (VL) -- (UL);
        \draw[gluonline] (VR) -- (UR);
        \draw[white, line width=5pt] (0,1.35) -- (0,-1.45);
        \draw[dashed, thick] (0,1.35) -- (0,-1.45);
        \node at (0,-1.95) {(a)};
    \end{scope}
    \begin{scope}[xshift=3.4cm]
        \coordinate (TL) at (-2.6,1.0);
        \coordinate (TA) at (-1.4,1.0);
        \coordinate (TB) at (1.4,1.0);
        \coordinate (TR) at (2.6,1.0);
        \coordinate (BL) at (-2.6,-1.1);
        \coordinate (BA) at (-1.4,-1.1);
        \coordinate (BB) at (1.4,-1.1);
        \coordinate (BR) at (2.6,-1.1);
        \coordinate (IL) at (-1.4,-0.15);
        \coordinate (IR) at (1.4,-0.15);
        \coordinate (VL) at (-0.65,-1.1);
        \coordinate (VR) at (0.65,-1.1);
        \coordinate (UL) at (-0.65,-0.15);
        \coordinate (UR) at (0.65,-0.15);
        \draw[gluonline] (TL) -- (TA);
        \draw[higgsline] (TA) -- (TB);
        \draw[gluonline] (TB) -- (TR);
        \draw[gluonline] (TA) -- (IL);
        \draw[gluonline] (TB) -- (IR);
        \draw[gluonline] (IL) -- (BA);
        \draw[gluonline] (IR) -- (BB);
        \draw[gluonline] (IL) -- (UL);
        \draw[gluonline] (UR) -- (IR);
        \draw[gluonline] (BA) -- (VL);
        \draw[gluonline] (VR) -- (BB);
        \draw[fermionline] (UL) -- (UR);
        \draw[fermionline] (VL) -- (VR);
        \draw[fermionline] (UL) -- (VL);
        \draw[fermionline] (UR) -- (VR);
        \draw[gluonline] (BL) -- (BA);
        \draw[gluonline] (BB) -- (BR);
        \draw[white, line width=5pt] (0,1.35) -- (0,-1.45);
        \draw[dashed, thick] (0,1.35) -- (0,-1.45);
        \node at (0,-1.95) {(b)};
    \end{scope}
\end{tikzpicture}
\caption{Representative diagrams that contribute to the RRV$\times$V contribution, in the channels (a)~$g+g\to H+g+g$ and (b)~$g+g\to H+q+\bar q$.
Curly, solid and double lines denote gluons, quarks and the Higgs boson, respectively.
The vertical dashed line marks the phase-space cut, and all lines crossing it are on-shell.
In each diagram, the one-loop amplitude is drawn to the left of the cut and its complex conjugate to the right.}
\label{fig:Threshold_diagrams}
\end{figure}

At N$^4$LO, the soft function receives contributions from final states with up to four radiated partons.
In this article, we compute the contribution from interfering one-loop amplitudes with two real soft emissions,
\beq\label{eq:Threshold_target}
\mathcal{S}^{\text{RRV}\times\text{V},\,\text{diff}}_{\text{adj}}(w_1,w_2,x)\,,\qquad
\mathcal{S}^{\text{RRV}\times\text{V},\,\text{incl}}_{\text{adj}}(\bar z)\,,
\eeq
which we refer to as the RRV$\times$V contribution to the soft function.
These contributions are the main result of this article.
Figure~\ref{fig:Threshold_diagrams} shows representative Feynman diagrams contributing to the RRV$\times$V process.

The contributions to the inclusive and differential soft functions are related by eq.~\eqref{eq:Threshold_S_incl}.
Together with the lower-order soft functions and the hard function, they determine the RRV$\times$V contribution to the coefficient functions through eq.~\eqref{eq:Threshold_factorization}.
We parametrize the phase space of the two soft partons in section~\ref{sec:PS} and expand the integrand in section~\ref{sec:Integrand}.

%% file: Chapters/SoftPhaseSpace.tex
\section{Soft phase spaces}
\label{sec:PS}

The contributions that we compute are integrals over the phase space of the Higgs boson and the emitted soft partons.
This section gives a self-contained definition of phase space integrals and their properties, repeating results already available in the literature (see for example ref.~\cite{Duhr:2022cob}).

\subsection{Phase space of the Higgs boson and radiation}
\label{sec:PS_fact}

The phase-space measure of the Higgs boson and $m$ massless partons is
\beq\label{eq:PS_dPhiHm}
\mathrm{d}\Phi_{H+m}=(2\pi)^d\delta^{(d)}\left(p_1+p_2-p_H-\sum_{i=3}^{m+2}p_i\right)\,\frac{\mathrm{d}^dp_H}{(2\pi)^{d}}\,\delta_+(p_H^2-m_H^2)\prod_{i=3}^{m+2}\frac{\mathrm{d}^dp_i}{(2\pi)^{d}}\,\delta_+(p_i^2)\,,
\eeq
with
\beq
\delta_+(p^2-M^2)=(2\pi)\delta(p^2-M^2)\,\Theta(p^0).
\eeq
To arrive at cross sections fully differential in the Higgs-boson four momentum, one must integrate out all the individual final-state-parton degrees of freedom and only maintain dependence on the sum of their momenta. 
To achieve this, we insert the identity
\beq\label{eq:PS_unity}
1=\int_0^\infty\frac{\mathrm{d}M^2}{2\pi}\int\frac{\mathrm{d}^dk}{(2\pi)^{d}}\,\delta_+(k^2-M^2)\;(2\pi)^d\,\delta^{(d)}\left(k-\sum_{i=3}^{m+2}p_i\right)
\eeq
into eq.~\eqref{eq:PS_dPhiHm}, which subsequently factorizes into two parts:
\beq\label{eq:PS_fact}
\mathrm{d}\Phi_{H+m}=\int_0^\infty\frac{\mathrm{d}M^2}{2\pi}\;\mathrm{d}\Phi_2(m_H^2,M^2;p_{12})\;\mathrm{d}\Phi_m(k)\,,
\eeq
with $p_{12}=p_1+p_2$. The first is the measure of the two massive particle phase space, given by:
\beq\label{eq:PS_dPhi2H}
\mathrm{d}\Phi_2(m_H^2,M^2;p_{12})=(2\pi)^d\delta^{(d)}(p_{12}-p_H-k)\,\frac{\mathrm{d}^dp_H}{(2\pi)^{d}}\,\delta_+(p_H^2-m_H^2)\,\frac{\mathrm{d}^dk}{(2\pi)^{d}}\,\delta_+(k^2-M^2).
\eeq
It describes the Higgs boson recoiling against a single object of momentum $k$ and invariant mass $M$.
The second is the $m$ massless parton phase space measure, given by:
\beq\label{eq:PS_dPhim}
\mathrm{d}\Phi_m(k)=(2\pi)^d\delta^{(d)}\Big(k-\sum_{i=3}^{m+2}p_i\Big)\prod_{i=3}^{m+2}\frac{\mathrm{d}^dp_i}{(2\pi)^{d}}\,\delta_+(p_i^2).
\eeq
Eq.~\eqref{eq:PS_dPhi2H} is independent of the number of massless partons $m$ and captures the only difference between the inclusive and Higgs-differential cross sections: the latter retains the dependence on $k$, whereas the former integrates over it.

To parametrize our phase space, we introduce the following light-cone decomposition:
\beq\label{eq:Setup_lightcone}
p_1=\frac{\sqrt{s}}{2}\,n_+\,,\qquad p_2=\frac{\sqrt{s}}{2}\,n_-\,,\qquad
r^\mu=r^+\frac{n_-^\mu}{2}+r^-\frac{n_+^\mu}{2}+r_\perp^\mu\,,
\eeq
where $r$ is any momentum, and 
\beq
 n_\pm^2=0, \hspace{1cm} n_+\!\cdot n_-=2,\hspace{1cm }r^\pm=n_\pm\!\cdot r, \hspace{1cm} n_\pm\!\cdot r_\perp=0.
 \eeq
For the momentum $k$, we can then write
\beq\label{eq:PS_kdecomp}
k=w_2\,p_1+w_1\,p_2+k_\perp\,,\hspace{1cm} |k_\perp|^2=s\,w_1w_2\,(1-x),
\eeq
with $w_1$, $w_2$ and $x$ defined in eq.~\eqref{eq:Threshold_wwx}.
The measure of $k$ is then
\beq
\mathrm{d}^dk=\frac{s}{2}\,\mathrm{d}w_1\,\mathrm{d}w_2\,\mathrm{d}^{d-2}k_\perp\,.
\eeq
We trade the radial integration over $k_\perp$ for the integration over $x$, and find the parametrization of our measure is
\beq\label{eq:PS_exact}
\begin{split}
\mathrm{d}\Phi_{H+m}={}&
\frac{(2\pi)^{1-d}}{4}\,(s\,w_1w_2)^{\frac{d}{2}-1}(1-x)^{\frac{d}{2}-2}\;\mathrm{d}w_1\,\mathrm{d}w_2\,\mathrm{d}x\\
&\times\delta\big(\bar z-w_1-w_2+w_1w_2\,x\big)\,\mathrm{d}\Omega_\perp \mathrm{d}\Phi_m(k)\,,
\end{split}
\eeq
where $\mathrm{d}\Omega_\perp$ is the measure of the angle of $\vec k_\perp$ in the $d-2$ transverse dimensions, given by:
\beq
\Omega_\perp=\frac{2\pi^{\frac{d}{2}-1}}{\Gamma\left(\frac{d}{2}-1\right)}.
\eeq
The region of integration is described by 
\beq
w_1,w_2\geq0, \hspace{1cm} 0\leq x\leq1,
\eeq
which follows as a consequence of the kinematics of the measure.
Recalling the definition of $x$ from eq.~\eqref{eq:Threshold_wwx}, one can show that, in the rest frame of the momentum $k$, it is equivalent to
\beq\label{eq:PS_xcos}
x=\frac{s\,k^2}{(2p_1\!\cdot k)(2p_2\!\cdot k)}=\frac{1-\cos\theta_{12}}{2}\,
\eeq
where $\theta_{12}$ is the angle between momenta $p_1$ and $p_2$.

To derive the measure for the differential phase space, we simply remove the corresponding infinitesimal integration measures and delta functions from eq.~\eqref{eq:PS_exact}:
\beq\label{eq:PS_dPhihat}
\mathrm{d}\Phi^{\text{diff}}_{H+m}=\frac{(2\pi)^{1-d}}{4}\,(s\,w_1w_2)^{\frac{d}{2}-1}(1-x)^{\frac{d}{2}-2}\;\mathrm{d}\Omega_\perp\;\mathrm{d}\Phi_m(k)\,.
\eeq

Near threshold, all emitted partons are soft and the parameter $\bar z\to 0$.
We find that final state parton momenta scale as $p_i\sim\bar z\sqrt{s}$; subsequently, the variables of the radiation scale as:
\beq\label{eq:PS_scaling}
w_1\sim w_2\sim\bar z\,,\qquad k^2\sim s \bar  z^{\,2}\,.
\eeq
We arrive at the soft measures simply by expanding eq.~\eqref{eq:PS_exact} and eq.~\eqref{eq:PS_dPhihat} around this limit. 
The soft phase-space measure for the inclusive case is
\beq\label{eq:PS_soft}
\mathrm{d}\Phi^S_{H+m}=\mathrm{d}w_1\,\mathrm{d}w_2\,\mathrm{d}x\;\delta\big(\bar z-w_1-w_2\big)\;\mathrm{d}\Phi^{\text{diff}}_{H+m}\,,
\eeq
while the Higgs-differential measure of eq.~\eqref{eq:PS_dPhihat} remains unchanged.
\subsection{Integrals over the soft phase space}
\label{sec:PS_integrals}

From now on, we work in conventional dimensional regularization by setting $d=4-2\epsilon$, and write exponents in terms of $\epsilon$.
We consider the integral of a momentum-dependent function $\mathcal{J}$ over the Higgs-differential soft phase space for $m=2$, as encountered in the soft function:
\beq\label{eq:PS_IJ}
I[\mathcal{J}]=\int\mathrm{d}\Phi^{\text{diff}}_{H+2}\,\mathcal{J}\,.
\eeq
The resulting integral depends on the external momenta $p_1$, $p_2$, and $k$, or equivalently on the kinematic variables $s$, $w_1$, $w_2$, and $x$.
After the expansion of Feynman integrals, which we will discuss in detail in section~\ref{sec:Integrand}, the soft integrand $\mathcal{J}$ depends on the incoming momenta only through linear propagators and numerators in $p_1$ and $p_2$, so $\mathcal{J}$ is homogeneous in each of them separately and in all momenta together:
\beq\label{eq:PS_degrees}
\begin{gathered}
\mathcal{J}(\lambda_1p_1,p_2,p_3,p_4)=\lambda_1^{\alpha}\,\mathcal{J}\,,\qquad
\mathcal{J}(p_1,\lambda_2p_2,p_3,p_4)=\lambda_2^{\beta}\,\mathcal{J}\,,\\
\mathcal{J}(\Lambda p_1,\Lambda p_2,\Lambda p_3,\Lambda p_4)=\Lambda^{\Delta}\,\mathcal{J}\,,
\end{gathered}
\eeq
where $\Delta$ is the energy dimension of $\mathcal{J}$.

The integral $I[\mathcal{J}]$ inherits these properties.
The measure $\mathrm{d}\Phi^{\text{diff}}_{H+2}$ is invariant under the rescalings of $p_1$ and $p_2$ and it has energy dimension $2-4\epsilon$.
The variables transform as follows under rescaling:
\beq\label{eq:PS_rescale}
\begin{aligned}
p_1\to\lambda_1p_1:&\quad s\to\lambda_1 s\,,\quad w_2\to w_2/\lambda_1\,,\\
p_2\to\lambda_2p_2:&\quad s\to\lambda_2 s\,,\quad w_1\to w_1/\lambda_2\,,\\
p_i\to\Lambda p_i:&\quad s\to\Lambda^2 s\,,
\end{aligned}
\eeq
with $x$ invariant under all transformations.
Hence $I[\mathcal{J}]$ is homogeneous of degree $\alpha$, $\beta$ and $\left(\Delta+2-4\epsilon\right)$ under the three rescalings respectively; this behavior fixes its dependence on $s$, $w_1$ and $w_2$, leaving only an undetermined function of $x$:
\beq\label{eq:PS_diff_form}
I[\mathcal{J}]=s^{\,1-2\epsilon+\Delta/2}\;w_1^{\,1-2\epsilon+\Delta/2-\beta}\;w_2^{\,1-2\epsilon+\Delta/2-\alpha}\;F(x)\,.
\eeq
Thus, the only non-trivial object is the function $F(x)=I[\mathcal{J}]\big|_{s=w_1=w_2=1}$, the Higgs-differential soft integral at unit scales.
For $\mathcal{J}=1$, it is a product of powers of $x$ and $(1-x)$ given by
\beq\label{eq:PS_vdiff}
I[1]=C(\epsilon)\,(s\,w_1w_2)^{1-2\epsilon}\,\big[x(1-x)\big]^{-\epsilon}\,,\qquad
C(\epsilon)=\frac{2^{4\epsilon-7}\,\pi^{2\epsilon-3}}{\Gamma(2-2\epsilon)}\,,
\eeq
which follows from the angular integrations in eq.~\eqref{eq:PS_dPhihat} and the volume of the two-parton phase space at fixed momentum $k$.

The inclusive integral follows from eq.~\eqref{eq:PS_diff_form} by first integrating over $w_1$ and $w_2$, using the delta function of eq.~\eqref{eq:PS_soft}, which gives a beta function, and then integrating over $x$. The result is
\beq\label{eq:app_soft_scaling_main}
\begin{split}
\int\mathrm{d}\Phi^S_{H+2}\,\mathcal{J}={}&s^{\,1-2\epsilon+\Delta/2}\,\bar z^{\,3-4\epsilon+\Delta-\alpha-\beta}\\
&\times\frac{\Gamma\big(2-2\epsilon+\Delta/2-\beta\big)\,\Gamma\big(2-2\epsilon+\Delta/2-\alpha\big)}{\Gamma\big(4-4\epsilon+\Delta-\alpha-\beta\big)}\int_0^1\mathrm{d}x\,F(x)\,.
\end{split}
\eeq
In particular, performing this integration for $\mathcal{J}=1$, corresponding to $\alpha=\beta=\Delta=0$, yields the $(H+2)$-particle reference volume, which also serves as a normalization factor:
\beq\label{eq:phase_volumn}
\Phi_{H+2}^S(\epsilon)=\left.\int\mathrm{d}\Phi^S_{H+2}\right|_{s=\bar z=1}=\frac{1}{2(4\pi)^{3-2\epsilon}} \ \frac{\Gamma(1-\epsilon)^2}{\Gamma(4-4\epsilon)}.
\eeq
For convenience, we set $s=\bar z=1$ for the soft-inclusive integrals and $s=w_1=w_2=1$
for the soft-differential integrals moving forward.
The scale dependence may be restored using
eqs.~\eqref{eq:app_soft_scaling_main} and~\eqref{eq:PS_diff_form},
respectively.
\subsection{An Example - The Double-Bubble}
Here, we give an example of a loop and phase-space integral encountered in this calculation. In fact, it is the simplest integral we must compute. This example is given by integrating two bubble loop integrals over the double-real soft phase space. There is one bubble on each side of the phase-space cut, and both depend on the sum of the final-state parton momenta.
The bubble integral is given by
\bea
\text{Bub}(p^2)&=&(4\pi)^{-\epsilon} e^{\epsilon \gamma_E} \int \frac{\text{d}^{4-2\epsilon} k}{(2\pi)^{4-2\epsilon}}\frac{1}{k^2 (k+p)^2}\nonumber\\
&=&\frac{i e^{\gamma_E  \epsilon } (-p^2)^{-\epsilon } \Gamma (1-\epsilon )^2 \Gamma (\epsilon +1)}{16 \pi ^2 (1-2 \epsilon ) \epsilon  \Gamma (1-2 \epsilon
   )}.
\eea
The integral we are looking for in terms of our differential variables is given by
\bea
M_1^{\text{diff}}&=&(4\pi)^{-2\epsilon} e^{2 \epsilon \gamma_E} \int\mathrm{d}\Phi^{\text{diff}}_{H+2} \text{Bub}(s_{34}) \text{Bub}^*(s_{34})\nonumber\\
&=&\,\DoubleBubbleDiagram\nonumber\\
&=&\frac{e^{4 \gamma_E  \epsilon } (m_H^2)^{1-4 \epsilon } w_1^{1-4 \epsilon } w_2^{1-4 \epsilon } (1-x)^{-\epsilon } x^{-3 \epsilon } \Gamma (1-\epsilon
   )^4 \Gamma (1+\epsilon )^2}{32768 \pi ^7 (1-2 \epsilon )^3 \epsilon ^2 \Gamma (1-2 \epsilon )^3}.
\eea
Integrating over phase space as in eq~\eqref{eq:PS_soft} gives us the inclusive integral
\bea
M_1^{\text{inc}}&=&(4\pi)^{-2\epsilon} e^{2 \epsilon \gamma_E}  \int\mathrm{d}\Phi^{\text{S}}_{H+2} \text{Bub}(s_{34}) \text{Bub}^*(s_{34})\nonumber\\
&=&\int_0^1 \mathrm{d}x \int_0^\infty \mathrm{d}w_1\mathrm{d}w_2 \delta(\bar z -w_1-w_2) M_1^{\text{diff}}\nonumber\\
&=&\frac{e^{4 \gamma_E  \epsilon } (m_H^2)^{1-4 \epsilon } \bar{z}^{3-8 \epsilon } \Gamma (1-4 \epsilon ) \Gamma (1-3 \epsilon ) \Gamma (1-\epsilon )^5 \Gamma
   (1+\epsilon )^2}{65536 \pi ^7 (1-8 \epsilon ) (1-2 \epsilon )^3 \epsilon ^2 (3-8 \epsilon ) \Gamma (1-8 \epsilon ) \Gamma (1-2 \epsilon )^3}.
\eea

%% file: Chapters/IntegrandExpansion.tex
\section{Soft expansion of the integrand}
\label{sec:Integrand}

In this section we derive the integrand of the soft function.
We generate the squared one-loop amplitudes, expand them in the limit in which both the emitted partons and the loop momenta are soft, and study the symmetries of the resulting integrals.
We then explain how we reduce these integrals to master integrals in the framework of reverse unitarity using integration-by-parts (IBP) identities.
The expansion follows the method of Refs.~\cite{Herzog:2023sgb,Anastasiou:2015yha,Anastasiou:2013srw} (see Sec.~\ref{sec:Integrand_power}), which we describe here in the context of the present calculation. The method applies to the RRV$\times$V contribution, as well as to all other contributions to the soft function involving both real emissions and virtual corrections.

\subsection{Generating the integrand}
\label{sec:Integrand_gen}

We compute the contribution to the soft function for Higgs production from the square of the one-loop amplitudes with two radiated partons in two parton collisions, working in the EFT of eq.~\eqref{eq:Threshold_LEFT}.
We generate the Feynman diagrams with \texttt{QGRAF}~\cite{Nogueira:1991ex} and dress them with the Feynman rules of the EFT.
We perform the Lorentz and spinor algebra, and the sum over the polarizations of the external particles in conventional dimensional regularization with a private C++ code based on \texttt{GiNaC}~\cite{Bauer:2000cp}, and carry out color algebra with \texttt{CIFAR}~\cite{Mistlberger:2025ksa,Suresh:CIFAR}.
The squared amplitude is obtained by summing the interference terms between pairs of Feynman diagrams, with one diagram on each side of the phase-space cut.
While the two loop integrations are independent of one another, we treat all loop integrals and phase-space integrals simultaneously such that every term contributing to the soft functions takes the form
\beq\label{eq:Integrand_generic}
\int  \mathrm{d}\Phi^{\text{diff}}_{H+2}\;\frac{\mathrm{d}^d\ell_L}{(2\pi)^d}\,\frac{\mathrm{d}^d\ell_R}{(2\pi)^d}\;
\frac{N(\ell_L,\ell_R,\{p_i\})}{\mathcal{D}_L(\ell_L,\{p_i\})\;\mathcal{D}_R(\ell_R,\{p_i\})}\,,
\eeq
Here the numerator $N$ is a polynomial in the scalar products of all momenta, and $\mathcal{D}_L$ and $\mathcal{D}_R$ are the products of propagators of the loop on the left and on the right side of the cut respectively.
Each side is a one-loop graph with five external momenta which we denote as follows: $p_1$ and $p_2$ are incoming, and $p_3$, $p_4$ and $p_5=p_H$ are outgoing.
The graphs with the most propagators are pentagons, which are labeled by the cyclic order in which the five external legs attach to the loop.
There are twelve independent orderings, up to reflection; all other graphs have fewer propagators and follow from pinching edges of the pentagon graphs.
The invariants of the external momenta are
\beq\label{eq:Setup_sij}
\big\{s_{12},\,s_{13},\,s_{14},\,s_{23},\,s_{24},\,s_{34}\big\}\,,
\eeq
with $s_{ij}=2p_i\cdot p_j$, and $s_{12}=s$.

\subsection{Power counting}
\label{sec:Integrand_power}

To compute the desired soft functions we treat both final state parton momenta $p_3$ and $p_4$ as simultaneously soft.
Introducing a small parameter $\lambda\sim\bar z$ and a hard scale $Q^2\sim s$, the kinematic scalings are
\beq\label{eq:Integrand_power}
p_i^2=0\,,\qquad p_5^2=m_H^2\sim Q^2\,,\qquad
s_{13}, s_{14}, s_{23}, s_{24}\sim\lambda\,Q^2\,,\qquad p_3\!\cdot p_4\sim\lambda^2Q^2\,,
\eeq
for $i=1,\ldots,4$.
The Higgs boson is produced almost at rest, and the incoming partons carry the hard scale.
For pure phase-space integrals (i.e. only real emissions and no virtual corrections), the scalings of eq.~\eqref{eq:Integrand_power} define the expansion completely; this is because every propagator is a function of the scaled momenta, allowing expansion in $\lambda$ directly, as done for the N$^3$LO triple-real contribution in ref.~\cite{Anastasiou:2013srw}.
For loop integrals, expansion in $\lambda$ generally does not commute with loop integration.
We therefore rely on the method of regions~\cite{Beneke:1997zp}: we identify the relevant scalings of the loop momenta, expand the integrand in each region, and then integrate each expanded expression over loop-momenta.
For the one-loop, two-real-emission (RRV) contribution at N$^3$LO, ref.~\cite{Anastasiou:2015yha} presented a strategy to identify the relevant momentum regions.
Since the same pentagon topologies arise in the present calculation, we can apply this strategy directly.
In ref.~\cite{Herzog:2023sgb}, this strategy was generalized to an arbitrary number of loops.
That generalization builds on the expansion by subgraphs approach~\cite{Smirnov:1990rz,Smirnov:1994tg} and on the identification of regions via Landau equations and a graph-finding algorithm in the on-shell expansion of ref.~\cite{Gardi:2022khw}.
To extract the soft function, we retain the contributions in which the loop momenta scale with the emitted soft momenta, $\ell\sim\lambda Q$, which we call the soft region.
Contributions from hard virtual subgraphs are incorporated into the hard function (see Sec. (\ref{sec:Threshold_factorization})), which we factor out and set to unity in this calculation.

\subsection{Regions from on-shell paths}
\label{sec:Integrand_regions}

To identify the graphs that contribute in the soft region, we use that the singular behavior of a Feynman integral is governed by the Landau equations.
The Coleman--Norton theorem~\cite{Coleman:1965xm} gives them a physical interpretation, namely that the singular surfaces of an integral correspond to configurations of its graph that describe the classical propagation of real particles, with all lines on shell and momentum conserved at each vertex.
In an expansion in $\lambda$, the contributing regions are those configurations that remain singular in the limit.
We therefore ask how the process can proceed classically, with the two soft partons in the final state.

The incoming partons $p_1$ and $p_2$ must travel to the hard vertex where the Higgs boson is produced.
On the way, they may emit and absorb soft quanta which changes their momenta only by soft amounts.
A line on the way from $p_1$ to the Higgs boson thus carries the momentum $p_1+r$ with a soft momentum $r$, and its propagator becomes
\beq\label{eq:Integrand_eikonal}
\frac{1}{(p_1+r)^2}=\frac{1}{2p_1\!\cdot r+r^2}\;\longrightarrow\;\frac{1}{2p_1\!\cdot r}\,,
\eeq
where the second step extracts the leading term in $\lambda$, because $2p_1\!\cdot r\sim\lambda$ and $r^2\sim\lambda^2$.
It is a linear, or ``eikonal'', propagator.
The same holds for $p_2$.
All other lines carry soft momenta $q\sim\lambda Q$, so their quadratic denominators scale as $q^2\sim\lambda^2 Q^2$.
We obtain the following rules for a graph.
\begin{itemize}
\item There is a path $P_1$ of lines from the external leg $p_1$ to the Higgs boson, and a path $P_2$ from $p_2$ to the Higgs boson.
All lines on $P_1$ ($P_2$) carry $p_1$ ($p_2$) up to soft momenta.
\item Lines on both paths, which can only be adjacent to the Higgs boson, carry $p_1+p_2$ up to soft momenta and are hard.
Their propagators are not singular and are Taylor-expanded in $\lambda$.
\item All lines that are not on a path are soft, and so are the external legs $p_3$ and $p_4$.
\end{itemize}
A graph and an assignment of its lines to $P_1$, $P_2$ and the soft lines that satisfy these rules is a region.
It is characterized by the choice of the two paths.
We enumerate all noncyclic paths from each incoming leg to the Higgs boson, retain the path pairs that satisfy the rules above, and expand the integrand in each corresponding region.
Cyclic paths result in scale-less integrals and do not have to be considered.
For a one-loop graph the possible paths are the two arcs of the loop between the leg and the Higgs boson.
For all other loop integrals, we find a mapping such that they become subsets of the pentagons, that is such that their propagators are among those of a pentagon, and we apply the expansion that we found for the pentagon accordingly.
In the configurations that satisfy the rules, many integrals turn out to be scaleless and vanish.
Such scaleless integrals, and with them the regions that do not contribute, are easily identified with the Symanzik polynomials~\cite{Pak:2011xt}.
For every pentagon, we find that exactly one region does not vanish.
If there were several, we would sum them.

\subsection{Expanding the integrand: two examples}
\label{sec:Integrand_examples}

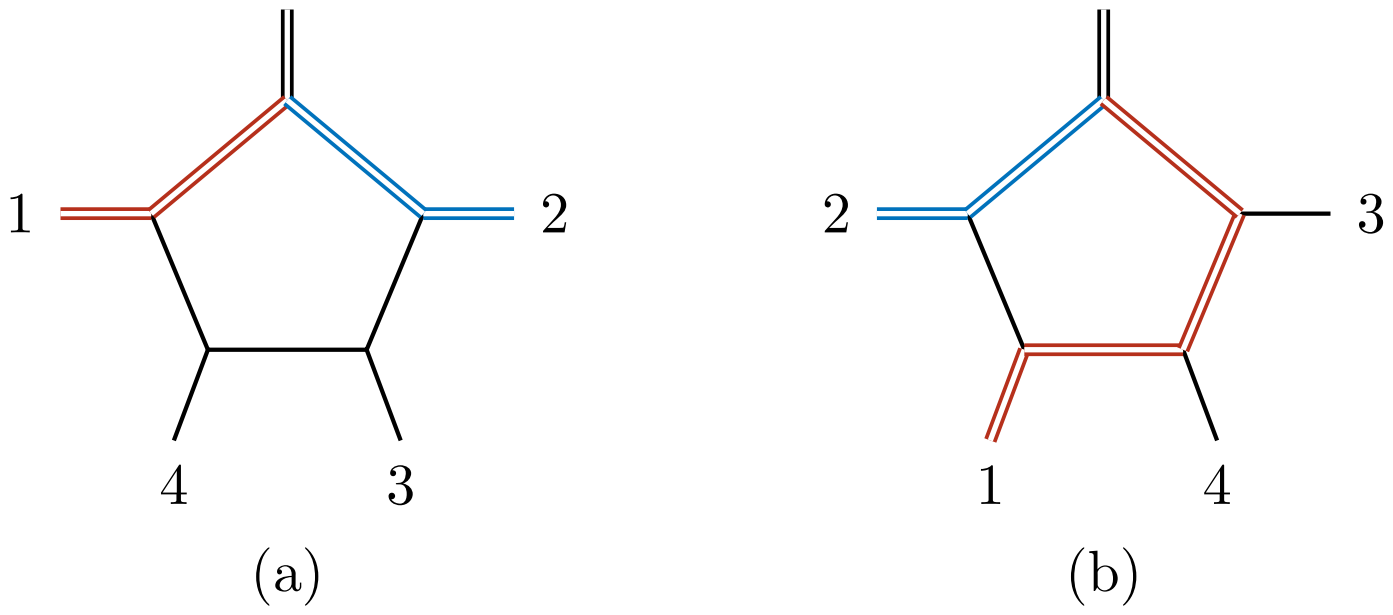
\begin{figure}[t]
\centering
\begin{tikzpicture}[scale=0.75]
    \tikzset{
        wline/.style={double, double distance=1pt, line width=0.7pt},
        lab/.style={font=\small}
    }
    \begin{scope}[xshift=-3.6cm]
        \coordinate (A) at (0,1.2);
        \coordinate (B) at (-1.2,0.2);
        \coordinate (C) at (-0.7,-1.0);
        \coordinate (D) at (0.7,-1.0);
        \coordinate (E) at (1.2,0.2);
        \draw[thick] (A)--(B)--(C)--(D)--(E)--cycle;
        \draw[wline] (0,2.0) -- (A);
        \draw[wline, draw=BrickRed] (-2.0,0.2) -- (B);
        \draw[thick] (-1.0,-1.8) -- (C);
        \draw[thick] (1.0,-1.8) -- (D);
        \draw[wline, draw=RoyalBlue] (2.0,0.2) -- (E);
        \draw[wline, draw=BrickRed] (B) -- (A);
        \draw[wline, draw=RoyalBlue] (A) -- (E);
        \node[left] at (-2.05,0.2) {$1$};
        \node[below] at (-1.0,-1.85) {$4$};
        \node[below] at (1.0,-1.85) {$3$};
        \node[right] at (2.05,0.2) {$2$};
        \node at (0,-3.0) {(a)};
    \end{scope}
    \begin{scope}[xshift=3.6cm]
        \coordinate (A) at (0,1.2);
        \coordinate (B) at (-1.2,0.2);
        \coordinate (C) at (-0.7,-1.0);
        \coordinate (D) at (0.7,-1.0);
        \coordinate (E) at (1.2,0.2);
        \draw[thick] (A)--(B)--(C)--(D)--(E)--cycle;
        \draw[wline] (0,2.0) -- (A);
        \draw[wline, draw=RoyalBlue] (-2.0,0.2) -- (B);
        \draw[wline, draw=BrickRed] (-1.0,-1.8) -- (C);
        \draw[thick] (1.0,-1.8) -- (D);
        \draw[thick] (2.0,0.2) -- (E);
        \draw[wline, draw=RoyalBlue] (B) -- (A);
        \draw[wline, draw=BrickRed] (C) -- (D);
        \draw[wline, draw=BrickRed] (D) -- (E);
        \draw[wline, draw=BrickRed] (E) -- (A);
        \node[left] at (-2.05,0.2) {$2$};
        \node[below] at (-1.0,-1.85) {$1$};
        \node[below] at (1.0,-1.85) {$4$};
        \node[right] at (2.05,0.2) {$3$};
        \node at (0,-3.0) {(b)};
    \end{scope}
\end{tikzpicture}
\caption{Two soft regions of the pentagon: (a) the ordering $\{2\,3\,4\,1\,h\}$ and (b) the ordering $\{3\,4\,1\,2\,h\}$.
Red and blue double lines are the incoming partons $1$ and $2$ and the lines on the paths $P_1$ and $P_2$, which carry $p_1$ and $p_2$ up to soft momenta and become linear propagators in the expansion.
Black lines are soft, and the black double line is the Higgs boson.
The region (a) gives a non-vanishing integral, whereas (b) is scaleless.}
\label{fig:Integrand_pentagons}
\end{figure}

We illustrate the procedure with two orderings of the pentagon, shown in figure~\ref{fig:Integrand_pentagons}.
We denote an ordering by the sequence of legs in the direction of the loop momentum, with $h$ for the Higgs boson.

\paragraph{A non-vanishing region.}
Consider the ordering $\{2\,3\,4\,1\,h\}$ of figure~\ref{fig:Integrand_pentagons}(a).
The Higgs boson is adjacent to $p_1$ and $p_2$, so that the path $P_1$ consists of the single line between $p_1$ and $h$, and $P_2$ of the single line between $h$ and $p_2$.
The other three lines are soft.
We route the loop momentum $\ell$ through the line between the legs $4$ and $1$, which is soft.
Momentum conservation at the vertices then fixes the momenta of the other four lines, so that the five propagators are
\beq\label{eq:Integrand_momenta_a}
\ell^2\,,\qquad (\ell+p_1)^2\,,\qquad (\ell-p_2+p_3+p_4)^2\,,\qquad (\ell+p_3+p_4)^2\,,\qquad (\ell+p_4)^2\,,
\eeq
in the order in which they appear around the loop.
Expanding the second and the third according to eq.~\eqref{eq:Integrand_eikonal} gives the leading term of the scalar integral,
\beq\label{eq:Integrand_example_a}
\int\frac{\mathrm{d}^d\ell}{(2\pi)^d}\;
\frac{1}{\ell^2\;(\ell+p_4)^2\;(\ell+p_3+p_4)^2\;\big(2p_1\!\cdot\ell\big)\;\big(-2p_2\!\cdot\ell-s_{23}-s_{24}\big)}\,.
\eeq
It is a pentagon with three quadratic and two linear propagators.
The soft partons enter the quadratic propagators, and the linear propagator of the path $P_2$ has an offset, which is a scale that is built from the soft momenta.
The integral is not scaleless.

\paragraph{A vanishing region.}
Consider now the ordering $\{3\,4\,1\,2\,h\}$ of figure~\ref{fig:Integrand_pentagons}(b).
The path $P_2$ is again the single line between $p_2$ and $h$.
For $p_1$, we choose the path that goes around the loop through the legs $4$ and $3$, which consists of three lines, and the only soft line is the one between $p_1$ and $p_2$.
Routing the loop momentum through it, the propagators are
\beq\label{eq:Integrand_momenta_b}
\ell^2\,,\qquad(\ell+p_2)^2\,,\qquad(\ell-p_1+p_3+p_4)^2\,,\qquad(\ell-p_1+p_4)^2\,,\qquad(\ell-p_1)^2\,,
\eeq
and the leading term of the integral is
\beq\label{eq:Integrand_example_b}
\int\frac{\mathrm{d}^d\ell}{(2\pi)^d}\;
\frac{1}{\ell^2\;\big(2p_2\!\cdot\ell\big)\;\big(-2p_1\!\cdot\ell-s_{13}-s_{14}\big)\;\big(-2p_1\!\cdot\ell-s_{14}\big)\;\big(-2p_1\!\cdot\ell\big)}\,.
\eeq
All soft momenta couple to the Wilson line of $p_1$, and none to that of $p_2$.
To see that the integral vanishes, we decompose $\ell$ in the light-cone coordinates of eq.~\eqref{eq:Setup_lightcone}.
The propagators that involve $p_1$ depend only on $\ell^+$, the propagator of $p_2$ is $\sqrt{s}\,\ell^-$, and $\ell^2=\ell^+\ell^--\vec\ell_\perp^{\,2}$.
The integral over $\ell_\perp$ gives a factor $(\ell^+\ell^-)^{-\epsilon}$ up to a constant, so that $\ell^-$ appears only in $1/\ell^-$ and $(\ell^-)^{-\epsilon}$.
The remaining integral over $\ell^-$ is a pure power with no scale, which vanishes in dimensional regularization.

\subsection{Beyond one loop and for other contributions}
\label{sec:Integrand_general}

The procedure applies to the amplitude on either side of the cut, and the expansion of the right-hand side is obtained from that of the left-hand side by complex conjugation.
It is also not restricted to one loop or to two emitted partons.
With more loops, all loop momenta are soft in the region, the paths $P_1$ and $P_2$ are as above, and the lines that are not on a path form soft subgraphs that connect the two paths and the soft external legs.
With more emitted partons, there are more soft external legs.
Every contribution to the soft function with real emissions and virtual corrections on either side of the cut follows from the same rules.
For the RRV$\times$V contribution, we obtain the integrand as the product of the expanded integrand on the left of the cut and the one on the right, summed over the orderings and over the assignments of the paths.

\subsection{Properties of the expanded integrand}
\label{sec:Integrand_props}

The expanded integrand has a scaling symmetry which we already introduced before in sec~\ref{sec:PS_integrals}.
In the soft region, the momenta $p_1$ and $p_2$ appear only through the linear propagators of eq.~\eqref{eq:Integrand_eikonal}, through the numerator, and through the invariant $s$ that arises from the hard lines.
Each linear propagator of the path $P_1$ is proportional to $p_1$, so that the expanded integrand is homogeneous under a rescaling of $p_1$, and likewise of $p_2$.
Furthermore, all soft momenta, the loop momenta and the momenta $p_3$ and $p_4$, scale uniformly with $\lambda$, which fixes the overall degree under a common rescaling of $p_3$ and $p_4$ (together with the loop momenta, which are integrated over).
We denote the degrees of homogeneity in $p_1$ and $p_2$ by $\alpha$ and $\beta$ and the energy dimension by $\Delta$, as in eq.~\eqref{eq:PS_degrees}.
The integrand $\mathcal{J}$ of the soft function is the product of the expanded loop integrals on the left and on the right of the cut, times the factors that do not depend on the loop momenta, i.e.\ powers of the invariants of eq.~\eqref{eq:Setup_sij} and of their sums, such as $s_{13}+s_{14}$.
It has exactly these properties.
The propagators of the loop integrals are quadratic for soft lines and linear for lines on the paths, with integer powers.

Two consequences follow.
The first is the structure of the phase-space integrals.
By the results of section~\ref{sec:PS_integrals}, the homogeneity fixes the dependence of the integrals on $s$, $\bar z$ or $w_1$ and $w_2$ to powers, and leaves a single function of the cross ratio $x$.
In the inclusive case, each integral is therefore a pure number multiplied by a known power, and its Laurent expansion in $\epsilon$ is the only unknown.
The second is a stronger statement for the sum of all integrals that make up the soft function.
Its integrand is the square of the soft current, which depends on $p_1$ and $p_2$ only through the directions of the Wilson lines, and is hence invariant under rescalings of $p_1$ and $p_2$ separately.
For the RRV$\times$V contribution, this means that $\alpha=\beta=0$ for the full integrand, and that $\Delta=-4-4\epsilon$, where $-4$ is the degree of the squared tree-level double-soft current and the loop on each side contributes $-2\epsilon$.
Equation~\eqref{eq:app_soft_scaling_main} then gives for the inclusive soft function the power $\bar z^{\,-1-8\epsilon}$, and eq.~\eqref{eq:PS_diff_form} gives $(w_1w_2)^{-1-4\epsilon}$ for the differential one.
The individual integrals in the reduction have other degrees, which are determined by the powers of their propagators.

\subsection{Reverse unitarity and integration-by-parts identities}
\label{sec:Setup_masters}

The integrals of the measure of eq.~\eqref{eq:Integrand_generic} are loop integrals that are integrated over the phase space.
We include a factor $e^{\gamma_E\epsilon}$ for each loop,
\beq\label{eq:MB_generic}
\mathcal{M}=(4\pi)^{-2\epsilon}e^{2\gamma_E\epsilon}\int\mathrm{d}\Phi^S_{H+2}\,\mathcal{J}\,,
\eeq
We reduce them to a minimal set of master integrals with IBP identities~\cite{Tkachov:1981wb,Chetyrkin:1981qh,Laporta:2000dsw}.
The phase-space integrals can be treated in the same way as loop integrals with reverse unitarity~\cite{Anastasiou:2002yz,Anastasiou:2002wq,Anastasiou:2002qz,Anastasiou:2003yy,Anastasiou:2003ds}, which replaces each delta function by a cut propagator,
\beq\label{eq:Integrand_revunitarity}
\delta_+(q)\;\longrightarrow\;\Big(\frac{1}{q}\Big)_c\,,
\eeq
where the subscript $c$ reminds us that the propagator is cut.
A cut propagator can be differentiated like an ordinary propagator, and it obeys the extra rule that an integral in which a cut propagator is absent or has a non-positive power vanishes, because it has no support in the phase space.
With this, the phase-space integrals are cut loop integrals, to which IBP identities apply without change.

The cut propagators of our integrals are the on-shell conditions of the two partons and the conditions that fix the variables of the Higgs boson.
In the inclusive case, we have three cut propagators,
\beq\label{eq:Integrand_cuts_incl}
\big\{p_3^2,\;p_4^2,\;2(p_1+p_2)\!\cdot(p_3+p_4)-1\big\}\,,
\eeq
in units $s=\bar z=1$.
In the Higgs-differential case, there are five,
\beq\label{eq:Integrand_cuts_diff}
\big\{p_3^2,\;p_4^2,\;2p_1\!\cdot(p_3+p_4)-1,\;2p_2\!\cdot(p_3+p_4)-1,\;2p_3\!\cdot p_4-x\big\}\,,
\eeq
in units $s=w_1=w_2=1$.
They are part of every integral and are kept fixed in all steps below.
Together with the propagators of the loops, they define integral families, which are sets of linearly independent propagators and irreducible scalar products that include every scalar product of the loop and phase-space momenta.
Linear propagators are treated in exactly the same way as quadratic ones, because the IBP identities follow from the vanishing of total derivatives with respect to the loop and phase-space momenta.
We generate the identities with the Laporta algorithm~\cite{Laporta:2000dsw} and solve them with \texttt{Blade}~\cite{Guan:2024byi}.
Before the reduction, the integrals must be mapped to the families, which we describe next.

%% file: Chapters/PartialFractions.tex
\section{Partial-fraction relations}
\label{sec:pfrac}

Before the reduction to master integrals, the integrals that arise from the expansion must be mapped onto integral families.
It is standard to identify integrals that are related by a shift of the loop momenta or by a symmetry of the process, and to set integrals that are scaleless to zero.
Shifts and symmetries can be found algorithmically, for example by comparing the Symanzik polynomials of the integrals~\cite{Pak:2011xt} or the canonical form of the momentum representation~\cite{Guan:2024byi}.
Partial fractioning and topology identification are implemented for example in software of refs.~\cite{vonManteuffel:2012np,Hoff:2016pot,Gerlach:2022qnc,Ma:CalcLoop}.
These methods reduce the number of families and of sectors (i.e.\ of sets of propagators with positive powers) that need to be reduced.

Integrals with linear propagators obey additional relations.
Eikonal propagators of the same Wilson line can be linearly dependent.
The corresponding partial-fraction identities relate sectors of different families and these identities are not covered by any such shift or symmetry.
Such relations are invisible to the reduction within a single family, and we use them to remove redundant sectors before the reduction.
We first state our method in terms of rational functions and discuss its validity for Feynman propagators with a definite $\pm i0$ prescription  at the end of this section. 
In particular, we only consider partial fraction relations among propagators with the same prescription. 
These relations originate from so-called eikonal identities (see for example~\cite{Bauer:2001yt,White:2015wha,Becher:2018gno}); their utility is known~\cite{Baranowski:2022vcn,Herrmann:2021tct} and we systematize their application with a concrete algorithm here.

Let $T$ be a set of propagators, and let $D_0$ be a propagator that is not in $T$ but is a linear combination of propagators in $T$,
\beq\label{eq:pfrac}
D_0=\sum_{D_i\in S}a_i\,D_i\,,\qquad S\subseteq T\,,\qquad a_i\in\mathbb{Q}\setminus\{0\}\,.
\eeq
The relation must hold on the support of the cut propagators, which are never in $S$, and it must be homogeneous, i.e.\ without a constant term and without an irreducible scalar product.
Dividing eq.~\eqref{eq:pfrac} by $D_0$ gives $1=\sum_{D_k\in S}a_k D_k/D_0$, and inserting this identity into an integrand that is a product of the propagators of $T$ gives
\beq\label{eq:pf_identity}
\frac{1}{\prod_{D_i\in T}D_i}=\sum_{D_k\in S}\frac{a_k}{D_0\,\prod_{D_i\in T\setminus\{D_k\}}D_i}\,.
\eeq
This expresses an integral with the propagators of $T$ as a sum of integrals, one for each propagator $D_k$ in the linear combination.
In each term, $D_k$ is replaced by $D_0$, and all other propagators of $T$ are kept.
These integrals have the same number of propagators as the original one.
The relation is useful if each of them is either scaleless or equivalent by a shift or a symmetry to an integral that we have already identified.
All eikonal propagators in eq.~\eqref{eq:pfrac} are homogeneous in the soft scaling.
The partial-fraction relations therefore respect this scaling and never mix integrals of different orders in the soft expansion.

In practice, we proceed as follows.
We take the candidates for $D_0$ from the list of all propagators of all families, closed under the symmetries of the process.
For each family and each candidate we solve eq.~\eqref{eq:pfrac} by exact linear algebra in the span of the propagators of the family, and we classify the resulting sectors with the same machinery that we use for the mapping.
A relation is kept only if all its terms are scaleless or equivalent to existing sectors.
When we apply the relations, we eliminate a sector only if the relation expresses it through sectors of a lower rank, according to a particular ordering of the families, such that the recursive use of the relations terminates.
Powers of propagators and numerators are carried along, and the relations are applied to the integrand before the IBP reduction.

\paragraph{Example.}
We consider an integral in the Higgs-differential case and denote the integration measure of eq.~\eqref{eq:Integrand_generic} by
\beq
\mathrm{d}\mu_0=\mathrm{d}\Phi^{\text{diff}}_{H+2}\,\frac{\mathrm{d}^d\ell_L}{(2\pi)^d}\,\frac{\mathrm{d}^d\ell_R}{(2\pi)^d}\,,
\eeq
which supplies the cut propagators of eq.~\eqref{eq:Integrand_cuts_diff}.
The integral is
\beq\label{eq:pf_example}
\begin{gathered}
I=\int\mathrm{d}\mu_0\;\frac{1}{D_a\,D_b\;X}\,,\\
X=(p_4+\ell_L)^2\,(p_4+\ell_R)^2\,\ell_L^2\,\ell_R^2\;\big(2p_2\!\cdot(p_4+\ell_L)\big)\,\big(2p_1\!\cdot(p_3-\ell_L)\big)\,\big(2p_2\!\cdot(p_4+\ell_R)\big)\,.
\end{gathered}
\eeq
Two linear propagators in the denominator belong to the Wilson line of $p_1$,
\beq
D_a=2p_1\!\cdot p_3\,,\qquad D_b=-2p_1\!\cdot\ell_R\,.
\eeq
The propagator $D_0=2p_1\!\cdot(p_3-\ell_R)$ is not in this sector, and it is the sum $D_0=D_a+D_b$.
This corresponds to the eikonal identity for two emissions from the same Wilson line, with momenta $p_3$ and $-\ell_R$:
\beq
\frac{1}{D_a\,D_b}=\frac{1}{D_0}\left(\frac{1}{D_a}+\frac{1}{D_b}\right)\,,
\eeq
and it is an instance of eq.~\eqref{eq:pf_identity}.
It gives
\beq
I=\int\mathrm{d}\mu_0\;\frac{1}{D_0\,D_a\,X}+\int\mathrm{d}\mu_0\;\frac{1}{D_0\,D_b\,X}\,;
\eeq
that is, two integrals in which $D_0$ replaces $D_b$ or $D_a$, respectively.
Each of these integrals can be mapped, through a shift of the loop momenta and a relabeling of the external momenta, to an integral that belongs to a different family from that of $I$ and is already included in the set of integrals to be reduced.
The integral $I$ is therefore redundant and requires no separate reduction.
We emphasize that this relation connects three different families and is not a standard symmetry relation.

\paragraph{Feynman prescription.}
The relations above are identities of rational functions. To elevate them to relations between loop integrals, we must also preserve the Feynman prescriptions.
A simple pathological example is the pair of propagators
\beq
D_1=2p\cdot\ell+i0\,,\qquad D_0=-2p\cdot\ell+i0\,.
\eeq
Ignoring the prescriptions, $D_0=-D_1$, but
\beq
\frac{1}{-2p\cdot\ell+i0}=-\frac{1}{2p\cdot\ell-i0}=-\frac{1}{2p\cdot\ell+i0}-2\pi i\,\delta(2p\cdot\ell)\,.
\eeq
Thus replacing $1/D_1$ by $-1/D_0$ changes the integral: the rational identity alone does not preserve the $+i0$ prescription.
In general, the new propagator $D_0$ inherits its prescription from the propagators entering the relation.
This prescription must match the $+i0$ prescription used to define and evaluate our master-integral basis.
For the RRV$\times$V contribution, however, the loop integral on the complex-conjugated side of the phase-space cut has the opposite prescription, $-i0$.
Partial-fraction relations can never mix the two sides of the cut, so we give the following argument for the $+i0$ side; the corresponding argument for the $-i0$ side follows by complex conjugation.

We first fix the on-shell phase-space momenta at a regular point in the interior of the phase space and consider only the loop integration.
A pure phase-space denominator, such as $s_{14}=2p_1\cdot p_4$, is then a non-zero real constant, whereas a loop-dependent denominator can vanish as the loop momentum varies.
The cut propagators remain unchanged throughout.
For the loop-dependent propagators, we introduce regulators
\beq\label{eq:pf_eta}
D_i\;\to\;D_i+i\eta_i\,,\qquad \eta_i=c_i\eta\,,\qquad c_i>0\,,\qquad \eta>0\,.
\eeq
We keep the $c_i$ fixed as $\eta\to0^+$; that is, all ratios $\eta_i/\eta_j=c_i/c_j$ are fixed.
A pure phase-space denominator has no loop prescription to preserve and may instead be left unregulated or assigned $\eta_i=c_i\eta$ with either sign of $c_i$.
This is understandable from the small-$\eta$ expansion at a fixed (regular) phase-space point:
\beq
\label{eq:taylorExpandDi}
\frac{1}{D_i+ic_i\eta}=\frac{1}{D_i}-\frac{ic_i\eta}{D_i^2}+\mathcal{O}(\eta^2)\,.
\eeq
Its leading Taylor coefficient is therefore independent of this choice.
Thus, we may choose the sign of $\eta_i$ to match that of the coefficient $a_i$, so that $a_i\eta_i>0$, without changing the leading term in eq.~\eqref{eq:taylorExpandDi}.
The branch choices of the loop integrals as functions of the phase-space invariants are fixed by the $+i0$ prescriptions of the loop-dependent propagators, which the argument does not change.
We establish the partial-fraction relations first for loop integrals at fixed phase-space momenta, before performing the phase-space integration.
The removal of the auxiliary regulator after loop integration is addressed in the following three steps.

First, set
\beq\label{eq:pf_eta0}
\eta_0=\sum_{D_i\in S}a_i\eta_i\,,
\eeq
so that the regulated denominators obey
\[
D_0+i\eta_0=\sum_{D_i\in S}a_i(D_i+i\eta_i)\,.
\]
For a loop-dependent $D_0$, we require $\eta_0>0$; the conditions for this choice are discussed in the third step.
At finite $\eta$, the loop-dependent denominators have nonzero imaginary parts and cannot vanish for real loop momenta.
The partial-fraction identity eq.~\eqref{eq:pf_identity} therefore holds pointwise with the regulated denominators.

Now, integrating eq.~\eqref{eq:pf_identity} over the loop momenta in dimensional regularization, while keeping the phase-space momenta fixed, gives
\beq\label{eq:pf_eta_int}
I_T(\eta)=\sum_{D_k\in S}a_k I_k(\eta)\,,
\eeq
where $I_T(\eta)$ and $I_k(\eta)$ denote loop integrals corresponding to the integrands in eq.~\eqref{eq:pf_identity}.

Second, we consider the small-$\eta$ expansion of the loop integrals.
We assume that each integral in eq.~\eqref{eq:pf_eta_int} admits an expansion by regions of the form
\beq\label{eq:pf_eta_regions}
I(\eta)=I^{(0)}+\mathcal{O}(\eta)+\sum_r c_r\,\eta^{\,n_r-m_r\epsilon}\big(1+\mathcal{O}(\eta)\big)\,,\qquad m_r\neq0\,.
\eeq

The Taylor part comes from the region in which the loop momenta remain at a fixed generic scale as $\eta\to0$.
Its leading coefficient $I^{(0)}$ is obtained by expanding the integrand in $\eta$, and corresponds to the original dimensionally regulated loop integral with $+i0$ on all loop-dependent propagators.
This coefficient is independent of the fixed regulator ratios $\eta_i/\eta_j$.

The remaining terms arise from regions in which some denominators scale with $\eta$, such as soft and collinear configurations.
In these regions $\eta$ cannot be neglected, and the (rescaled) integration measure produces the displayed $\epsilon$-dependent powers of $\eta$.

Under the assumed expansion, these additional contributions have powers distinct from $\eta^0$ at generic $\epsilon$.
Comparing the coefficients of $\eta^0$ on both sides of eq.~\eqref{eq:pf_eta_int} therefore gives
\[
I_T^{(0)}=\sum_{D_k\in S}a_k I_k^{(0)}\,,
\]
which is the desired relation between Feynman integrals.
The expansion includes contributions from regions in which the regulator resolves pinches of the integrals.
Under the assumed form of eq.~\eqref{eq:pf_eta_regions}, these contributions carry powers $\eta^{n_r-m_r\epsilon}$ with $m_r\neq0$, and therefore do not contribute to the $\eta^0$ coefficient at generic $\epsilon$.

Third, we determine whether the regulators can be chosen to preserve the required prescription.
If $D_0$ depends on the loop momenta, we require
\[
\eta_0=\sum_{D_i\in S}a_i\eta_i>0\,,
\]
with $\eta_i>0$ for loop-dependent denominators and either sign allowed for pure phase-space denominators.
If $D_0$ is itself a pure phase-space denominator, its regulator has no sign restriction.

A compatible assignment therefore exists if and only if at least one of the following holds:
\begin{itemize}
\item A loop-dependent denominator in $S$ has a positive coefficient $a_i$.
Its regulator ratio $c_i$ can be chosen sufficiently large to make $\eta_0>0$.
\item $S$ contains a pure phase-space denominator with a nonzero coefficient $a_i$.
Its regulator can be chosen with the sign of $a_i$ and a sufficiently large magnitude relative to the other regulators to make $\eta_0>0$.
When $S$ contains a single pure phase-space propagator, $D_0$ and the loop-dependent propagators of $S$ cannot vanish together in the interior of phase space.
\item $D_0$ is a nonzero pure phase-space denominator and requires no loop prescription.
\end{itemize}
If none of these conditions holds, all nonzero contributions to $\eta_0$ are negative, so $D_0$ inherits a $-i0$ prescription, as in the pathological example above.
The resulting integrals do not have the prescriptions of our basis, and we exclude these relations.

The criterion therefore depends on the signs of the coefficients \(a_i\) and on which denominators depend on the loop momenta.
The relations hold between loop integrals at regular points in the interior of phase space.
Joint zeros occurring only at phase-space boundaries, such as \(p_1\cdot p_3=0\), do not affect these local identities. 
Phase space integrals have fixed integration contours that do not require a Feynman prescription. Consequently, a valid identity among loop integrals remains valid when the loop integrals are further integrated over phase space.
All relations found by our algorithm satisfy at least one of the three conditions above.

\paragraph{Example of the prescription.}
We select relations from the soft-inclusive families involving the eikonal denominators to show the first two conditions. Consider
\beq
D_a=2p_1\!\cdot p_3\,,\qquad
D_b=-2p_1\!\cdot\ell_L\,,\qquad
D_c=2p_1\!\cdot p_4=s_{14}\,.
\eeq
Note $D_b$ depends on the loop momentum, while $D_a$ and $D_c$ are pure phase-space denominators.

The first relation is
\beq\label{eq:pf_i0_good}
D_0=-2p_1\!\cdot(p_3+\ell_L)=D_b-D_a\,,\qquad
\frac{1}{D_a\,D_b}=\frac{1}{D_0\,D_a}-\frac{1}{D_0\,D_b}\,.
\eeq
The loop-dependent denominator $D_b$ has coefficient $+1$.
We leave $D_a$ unregulated, $\eta_a=0$, which gives
\beq
\eta_0=\eta_b>0\,;
\eeq
so $D_0$ inherits the required $+i0$ prescription.

The second relation is
\beq\label{eq:pf_i0_naive}
D_0'=2p_1\!\cdot(p_4+\ell_L)=D_c-D_b\,,\qquad
\frac{1}{D_b\,D_c}=\frac{1}{D_0'\,D_b}-\frac{1}{D_0'\,D_c}\,.
\eeq
Here the only loop-dependent coefficient is negative.
With the nominal choice $\eta_c=0$, the denominator $D_0'$ would inherit a $-i0$ prescription from $D_b$.
However, $D_c=s_{14}$ is nonzero in the interior of phase space, and its regulator has no sign restriction.
Choosing
\beq
\eta_c>\eta_b>0\qquad\Longrightarrow\qquad\eta_0'=\eta_c-\eta_b>0
\eeq
preserves the required $+i0$ prescription for $D_0'$.

As a cross-check of the last identity, notice that changing the prescription of $D_0'$ from $-i0$ to $+i0$ changes the partial-fractioned expression by
\beq
-2\pi i\,\delta(D_0')\,\Big(\frac{1}{D_b+i0}-\frac{1}{D_c}\Big)\,.
\eeq
This vanishes because $D_b=D_c\neq0$ on the support of $\delta(D_0')$, so the expression in parentheses is regular and zero there.
The denominators $D_0'$ and $D_b$ can vanish simultaneously only when $D_c=s_{14}=0$, which lies at the boundary, not the interior, of phase space.

%% file: Chapters/DifferentialEquations.tex
\section{Computing master integrals with differential equations}
\label{sec:DE}
In order to express the soft functions we compute in this article we require the calculation of 57 inclusive and 109 differential soft master integrals.
In this section, we discuss the computation of the differential master integrals by virtue of differential equations as well as their relation to inclusive master integrals.
In units $s=w_1=w_2=1$, the Higgs-differential master integrals are functions of the single variable $x$ and the dimensional regulator, see eq.~\eqref{eq:PS_diff_form}.
Inclusive soft master integrals  are functions that only depend on the dimensional regularization parameter $\epsilon$ which are related to the differential master integrals by integrating over $x$ and adding appropriate factors from the integration over the light-cone variables $w_1$ and $w_2$.

This suggests computing the differential integrals with the method of differential equations~\cite{Kotikov:1990kg,Kotikov:1991hm,Kotikov:1991hy,Gehrmann:1999as,Henn:2013pwa} and obtaining the inclusive ones by integration.
We follow the strategy of ref.~\cite{Duhr:2022cob}, where the soft integrals at N$^3$LO and beyond were computed in this way, and we extend it in several aspects.
We derive IBP identities for the integration over $x$, and we show that a canonical basis of differential integrals directly provides canonical inclusive integrals.

\subsection{Differential equations in \texorpdfstring{$x$}{x}}
\label{sec:DE_system}

The variable $x$ enters the differential integrals only through the cut propagator $2p_3\!\cdot p_4-x$ of eq.~\eqref{eq:Integrand_cuts_diff}.
Cut propagators can be differentiated like ordinary ones (section~\ref{sec:Setup_masters}), so the derivative of a master integral with respect to $x$ is an integral in which this cut propagator appears with a power raised by one.
The IBP reduction expresses it through the master integrals again, and we obtain the system
\beq\label{eq:DE_system}
\frac{\mathrm{d}}{\mathrm{d}x}\,\vec{\mathcal{M}}^{\text{diff}}(x,\epsilon)=A(x,\epsilon)\,\vec{\mathcal{M}}^{\text{diff}}(x,\epsilon)\,,
\eeq
where $\vec{\mathcal{M}}^{\text{diff}}$ collects the differential master integrals and $A$ is a matrix of rational functions of $x$ and $\epsilon$.
The endpoints of the physical region $0\leq x\leq1$ are the only finite singular points of the canonical system in eq.~\eqref{eq:DE_canonical}.
At $x=0$ the invariant mass $k^2$ of the two partons vanishes, and at $x=1$ the transverse momentum of the Higgs boson vanishes, see eqs.~\eqref{eq:Threshold_wwx} and~\eqref{eq:Threshold_YpT}.
With a change of basis,
\beq
\vec{\mathcal{M}}^{\text{diff}}=T(x,\epsilon)\,\vec{\mathcal{M}}^{\text{diff}}_c,
\eeq
with a matrix $T$ rational in $x$, which we construct with the methods of refs.~\cite{Lee:2014ioa}, the system takes the canonical form \cite{Henn:2013pwa}.
\bea\label{eq:DE_canonical}
\frac{\mathrm{d}}{\mathrm{d}x}\,\vec{\mathcal{M}}^{\text{diff}}_c(x,\epsilon)&=& A_c(x, \epsilon) \,\vec{\mathcal{M}}^{\text{diff}}_c(x,\epsilon)\nonumber \\
&=&\epsilon\left(\frac{A_0}{x}+\frac{A_1}{1-x}\right)\vec{\mathcal{M}}^{\text{diff}}_c(x,\epsilon)\,,
\eea
with constant rational matrices $A_0$ and $A_1$.
Order by order in $\epsilon$, its solution is given by harmonic polylogarithms $H(a_1,\dots,a_n;x)$ with indices $a_i\in\{0,1\}$~\cite{Remiddi:1999ew}, and the coefficient of $\epsilon^k$ has uniform transcendental weight $k$ if the boundary constants have it.
In ref.~\cite{Duhr:2022cob}, the integration constants were fixed by integrating the differential integrals over $x$ and comparing with inclusive integrals, which we turn to next.
\subsection{The Centralizer}
We document an observation that did not prevent us from solving for the master integrals but complicates working with them.
The structure of the differential equations determines the rotation from the reduction basis to the canonical basis only up to an $x$-independent redefinition $\mathcal{C}$, which we call {\it the centralizer}:
\beq
\vec{\mathcal{M}}_c^{\text{diff}}(x,\epsilon)= \mathcal{C}(\epsilon) \vec{\mathcal{M}}_c^{\text{diff}\,\prime} (x,\epsilon).
\eeq
This redefinition can depend on $\epsilon$ but must leave the canonical form of eq.~\eqref{eq:DE_canonical} unchanged.
In other words, it must satisfy
\beq
A_i=\mathcal{C}^{-1}(\epsilon) \cdot A_i \cdot \mathcal{C}(\epsilon), \hspace{1cm} i\ \in \{0,1\}\,.
\eeq
If the centralizer had only one degree of freedom, this would simply correspond to fixing the overall normalization of our canonical integrals and be the typical scenario for differential equations. 
However, we find twelve independent entries in the centralizer $\mathcal{C}$ that are undetermined and allow for extra, $\epsilon$-dependent degrees of freedom. 
In particular, all of these entries have to be chosen wisely in order to ensure that the boundary conditions of the canonical system are of uniform transcendental weight.
Our strategy to accomplish this was simply ad-hoc and we manually chose the degrees of freedom of $\mathcal{C}$ once we had determined boundary conditions for an initial ad-hoc choice of $\mathcal{C}$.

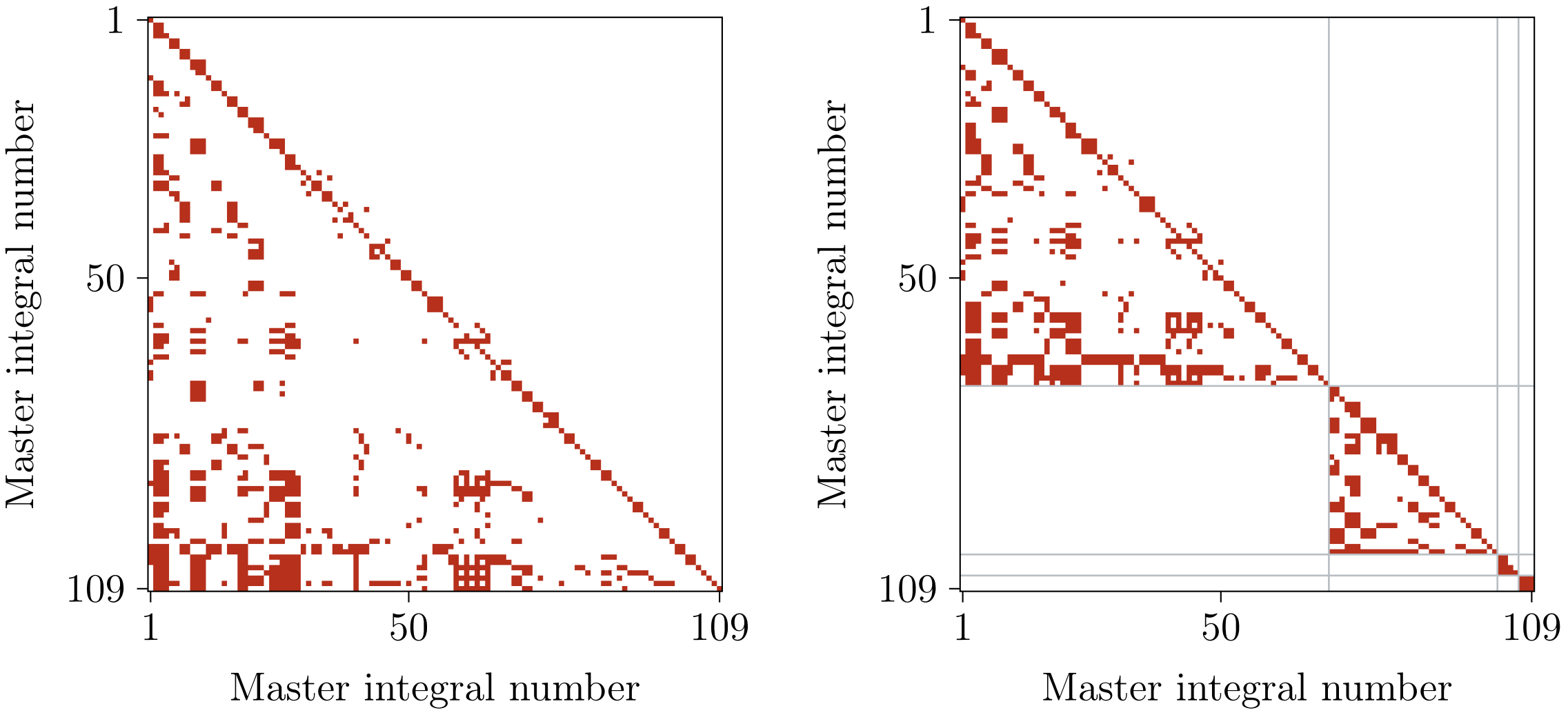
\begin{figure}[tbp]
\centering
\begin{minipage}{0.485\textwidth}
\centering
\input{Diagrams/DE_original_matrix.tex}
\end{minipage}\hfill
\begin{minipage}{0.485\textwidth}
\centering
\input{Diagrams/DE_split_matrix.tex}
\end{minipage}
\caption{Matrix plots of the differential-equation matrix in the original basis (left) and in the split canonical basis (right). The canonical system decomposes into four independent blocks of dimensions $70$, $32$, $4$, and $3$.}
\label{fig:DE_matrix_patterns}
\end{figure}

Once a solution to the differential equations was found, we checked that no linear relations among our canonical integrals exist. 
Analyzing the structure of the centralizer shows that the freedom is of two kinds. A small number of entries rescale entire independent blocks of the system.
The remaining entries represent shifts that add a multiple of a lower-sector canonical integral to another canonical integral.
Both leave the matrices of the canonical differential equation unchanged, since they commute with them.
Within a block, once the normalization of one integral is fixed, the differential equation fixes the relative normalization of the other integrals and specifies how the boundary constants enter each integral.
The rescalings are therefore determined by requiring that one integral per block has uniform transcendental weight, including its boundary constants.
The shifts mix integrals within a block, so we must also check explicitly that the chosen shift preserves uniform transcendental weight.
We find that we need to choose a single shift value different from zero.
A similar freedom in the choice of the canonical basis was also observed in ref.~\cite{Ruf:RADCOR2023,Bern:2023ccb,Duhr:2025xyy}. We can use some of the centralizer freedom to decompose the differential equation into a direct sum. Such a representation exists if and only if the centralizer contains a projector $P$, i.e. a non-trivial idempotent $P^2=P$. If such a $P$ exists we can decompose the underlying space into kernel and image $\mathbb{R}^{k}\simeq\operatorname{ker}P\oplus \operatorname{im}P$. 
By iterating this process we obtain a basis decomposed into subspaces without non-trivial idempotents.
The most general centralizer element in the new basis reads
\begin{equation}
\mathcal{C}
=
r_1 P_{70}
+r_2 P_{32}
+r_3 P_4
+r_4 P_3
+\sum_{i=5}^{12} r_i N_i,
\qquad
\end{equation}
where the $r_i$ are rational functions of $\epsilon$, $P_k$ is the projector onto the block of dimension $k$, and the matrices $N_i$ satisfy
\begin{equation}
N_iN_j=0
\quad\text{for }i,j\in\{5,\ldots,12\}.
\end{equation}
It is straight-forward to verify that this decomposition is minimal, i.e. when restricting to a subspace there are no non-trivial idempotents.
The effect of the direct-sum decomposition on the matrix is displayed in Figure~\ref{fig:DE_matrix_patterns}.

\subsection{Inclusive integrals from differential ones}
\label{sec:DE_incl}

For every integrand $\mathcal{J}$, eqs.~\eqref{eq:PS_diff_form} and~\eqref{eq:app_soft_scaling_main} express the inclusive integral through the $x$-integral of the differential integral with the same integrand,
\beq\label{eq:DE_incl}
\mathcal{M}^{\text{incl}}[\mathcal{J}]=c_{\mathcal{J}}(\epsilon)\int_0^1\mathrm{d}x\;\mathcal{M}^{\text{diff}}[\mathcal{J}](x,\epsilon)\,.
\eeq
The factor $c_{\mathcal{J}}(\epsilon)$ contains the $\Gamma$ functions of the integrations over $w_1$ and $w_2$, and it depends only on the degrees of homogeneity of $\mathcal{J}$.
This relation can be used in two directions~\cite{Duhr:2022cob}.

First, we can integrate a differential master integral over $x$.
Reducing its integrand with the inclusive IBP identities expresses the result through inclusive master integrals.
These relations constrain the integration constants of eq.~\eqref{eq:DE_canonical} and fix them once the inclusive integrals are known.

Second, we can express an inclusive master integral through differential ones.
We impose the cut constraints of the differential case on its integrand, reduce the result with the differential IBP identities, and integrate over $x$,
\beq\label{eq:DE_incl_in_diff}
\mathcal{M}^{\text{incl}}_j=c_j(\epsilon)\int_0^1\mathrm{d}x\,\sum_i r_{ji}(x,\epsilon)\,\mathcal{M}^{\text{diff}}_i(x,\epsilon)\,,
\eeq
with rational functions $r_{ji}$ that only have poles at $x=0$ and $x=1$.
In this way, the inclusive master integrals are written in the basis of the differential ones, and they follow from the solution of eq.~\eqref{eq:DE_canonical} by one integration. 
Using this relation we can relate the boundary conditions of the differential set of master integrals to the inclusive soft integrals.

\subsection{Integration-by-parts identities in \texorpdfstring{$x$}{x}}
\label{sec:DE_xIBP}

The integrals over $x$ in eq.~\eqref{eq:DE_incl_in_diff} do not need to be computed one by one.
After partial fractioning in $x$, they are combinations of the moments
\beq\label{eq:DE_moments}
\Omega_i(a,b)=\int_0^1\mathrm{d}x\;x^{a}(1-x)^{b}\,\mathcal{M}^{\text{diff}}_{c,\,i}(x,\epsilon)\,,\qquad a,b\in\mathbb{Z}\,,
\eeq
which obey linear relations that follow from Gauss' theorem for the integration over $x$,
\beq\label{eq:DE_xIBP}
0=\int_0^1\mathrm{d}x\;\frac{\mathrm{d}}{\mathrm{d}x}\Big[x^{a}(1-x)^{b}\,\mathcal{M}^{\text{diff}}_{c,\,i}(x,\epsilon)\Big]\,.
\eeq
The surface terms vanish in dimensional regularization, because near the end points the differential integrals behave as dimensionally-regulated non-integer powers of $x$ and $1-x$, like the phase-space density of eq.~\eqref{eq:PS_vdiff}.
The $x\to 0$ limit corresponds to a final state collinear singularity and the $x\to 1$ limit to vanishing Higgs boson transverse momentum, both regularized by dimensional regularization. 
We confirm this explicitly via the methods discussed below in sec.~\ref{sec:MB}.

Carrying out the derivative with eq.~\eqref{eq:DE_system} gives
\beq\label{eq:DE_xIBP_explicit}
0=a\,\Omega_i(a-1,b)-b\,\Omega_i(a,b-1)+\sum_k\int_0^1\mathrm{d}x\;x^{a}(1-x)^{b}A_{c, \, ik}(x,\epsilon)\,\mathcal{M}^{\text{diff}}_{c,\,k}(x,\epsilon)\,,
\eeq
and since $A$ has poles only at $x=0$ and $x=1$, the last term is again a combination of moments.
These relations are IBP identities for the last phase-space integration.
We solve them with the Laporta algorithm, which reduces all moments that appear to a small number of them, in the same way as the IBP identities reduce Feynman integrals to master integrals.

Phase space IBPs allow us to easily integrate differential expressions to all orders in $\epsilon$. For example, we make use of this approach when integrating the final differential soft function to compare to the inclusive result.
The approach also allows us to find a transformation of inclusive reduction-basis master integrals to uniform transcendental expressions given by the differential boundary constants.
\begin{equation}
   \mathcal{M}^{\text{incl}}_j=C_{ji}^{(0)}(\epsilon)\times\,\epsilon\!\int_0^1\mathrm{d}x\frac{\mathcal{M}^{\text{diff}}_{\mathrm{c},i}}{x}+C_{ji}^{(1)}(\epsilon)\times\epsilon\!\int_0^1\mathrm{d}x\,\frac{\mathcal{M}^{\text{diff}}_{\mathrm{c},i}}{1-x}\,.
\end{equation}
By row reducing this system, we can obtain a set of inclusive masters represented in terms of integer linear combinations of canonical integrals
\begin{equation}
\,\epsilon\!\int_0^1\mathrm{d}x\frac{\mathcal{M}^{\text{diff}}_{\mathrm{c},i}}{x}\,,\quad\epsilon\!\int_0^1\mathrm{d}x\,\frac{\mathcal{M}^{\text{diff}}_{\mathrm{c},i}}{1-x}\,.    
\end{equation}
This representation is particularly useful e.g. when the series expansions are matched using integer-relation algorithms such as PSLQ.
We use this method to find a transformation from our reduction basis of inclusive master integrals to a pure, uniform transcendental constant basis. 
We provide this transformation as a result of this article in electronically readable form as an ancillary file.

\subsection{Boundary conditions}
\label{sec:DE_bc}

Besides being regulated at the end points, the boundary constants have to reproduce the expected behaviour of the integrals at $x=0$ and $x=1$.
Near $x=0$ the solution of eq.~\eqref{eq:DE_canonical} is a sum of terms $x^{-a\epsilon}$, multiplied by harmonic polylogarithms once expanded in $\epsilon$, where $-a$ runs over the eigenvalues of $A_0$.
Near $x=1$ the corresponding terms are $(1-x)^{-b\epsilon}$ with $b$ running over the eigenvalues of $A_1$.
These powers are infrared singularities, which fixes the sign of $\epsilon$.
The differential equations alone therefore tell us which powers can appear, but not which of them are realized in the integrals.

We impose two sets of conditions, which we motivate heuristically.
First, the phase-space measure already contributes $x^{-\epsilon}$ and $(1-x)^{-\epsilon}$, see eq.~\eqref{eq:PS_vdiff}, and we expect the integrals to contain only powers with exponent at least one in this normalization.
The case of exponent one corresponds to a hard region, in which all loop momenta give hard contributions, so that the integrand of any Feynman integral can be Taylor expanded and the expansion starts at $x^{0-\epsilon}$.
Contributions with a smaller exponent have no counterpart in such a region picture, and we remove them by fixing the corresponding combinations of boundary constants.
Formally solving the reduction-basis integrals in terms of a generalized power-series expansion reveals unphysical $x^{-n-\epsilon}$ scaling for positive integer $n$.
Demanding this kind of scaling must vanish partially fixes the boundary constants. 
Conditions of this type are known as regularity conditions in the literature, see for example refs.~~\cite{Henn:2020lye,Dulat:2014mda,Henn:2013nsa}. 
This is a heuristic argument and not a proof, since we have not derived the regions of the integrals in the limit $x\to0$ from an integrand parametrization, and the exponents of regions depend on the choice of variables.
We assume the same to hold for the limit $x\to1$.
The regularity is also consistent with the vanishing of the surface terms in eq.~\eqref{eq:DE_xIBP}.

Second, the limit $x\to0$ is a genuine factorization limit, so the integrals should behave as pure powers $x^{-a\epsilon}$ without explicit logarithmic enhancement of the form $x^{-a\epsilon}\log^c x$ with $c>0$.
The differential equations generate such terms in general, and we choose the boundary constants such that they vanish.
In the limit $x\to1$ the solution may contain terms of the form $(1-x)^{-b\epsilon}\log^c (1-x)$, and only powers with $b>0$ are allowed.

The boundary values that we compute independently with the methods discussed in subsequent sections satisfy all of these relations, which is a non-trivial check of the assumptions.
Together they fix all but 12 boundary constants.
The inclusive master integrals and the boundary data of the differential equations can also be computed directly.
We do so with the auxiliary mass flow method in section~\ref{sec:AMFlow} and with MB representations in section~\ref{sec:MB}, which provides independent checks of the results.

%% file: Diagrams/DE_original_matrix.tex
\begingroup
\definecolor{DEBlockSeparator}{RGB}{185,190,196}
\pgfmathsetlengthmacro{\DECellSize}{(\linewidth-52pt)/109}
\begin{tikzpicture}[x=\DECellSize,y=-\DECellSize,font=\normalsize]
\path[fill=white] (0,0) rectangle (109,109);
\path[fill=BrickRed,draw=none]
  (0,0) rectangle (1,1)
  (1,1) rectangle (2,2)
  (2,1) rectangle (3,2)
  (1,2) rectangle (2,3)
  (2,2) rectangle (3,3)
  (1,3) rectangle (2,4)
  (2,3) rectangle (3,4)
  (3,3) rectangle (4,4)
  (4,4) rectangle (5,5)
  (5,4) rectangle (6,5)
  (4,5) rectangle (5,6)
  (5,5) rectangle (6,6)
  (6,6) rectangle (7,7)
  (7,6) rectangle (8,7)
  (6,7) rectangle (7,8)
  (7,7) rectangle (8,8)
  (8,8) rectangle (9,9)
  (9,8) rectangle (10,9)
  (10,8) rectangle (11,9)
  (8,9) rectangle (9,10)
  (9,9) rectangle (10,10)
  (10,9) rectangle (11,10)
  (9,10) rectangle (10,11)
  (10,10) rectangle (11,11)
  (0,11) rectangle (1,12)
  (11,11) rectangle (12,12)
  (1,12) rectangle (2,13)
  (2,12) rectangle (3,13)
  (12,12) rectangle (13,13)
  (13,12) rectangle (14,13)
  (1,13) rectangle (2,14)
  (2,13) rectangle (3,14)
  (12,13) rectangle (13,14)
  (13,13) rectangle (14,14)
  (1,14) rectangle (2,15)
  (2,14) rectangle (3,15)
  (3,14) rectangle (4,15)
  (5,14) rectangle (6,15)
  (14,14) rectangle (15,15)
  (7,15) rectangle (8,16)
  (15,15) rectangle (16,16)
  (16,15) rectangle (17,16)
  (6,16) rectangle (7,17)
  (7,16) rectangle (8,17)
  (15,16) rectangle (16,17)
  (16,16) rectangle (17,17)
  (1,17) rectangle (2,18)
  (17,17) rectangle (18,18)
  (18,17) rectangle (19,18)
  (2,18) rectangle (3,19)
  (17,18) rectangle (18,19)
  (18,18) rectangle (19,19)
  (19,19) rectangle (20,20)
  (20,19) rectangle (21,20)
  (21,19) rectangle (22,20)
  (19,20) rectangle (20,21)
  (20,20) rectangle (21,21)
  (21,20) rectangle (22,21)
  (20,21) rectangle (21,22)
  (21,21) rectangle (22,22)
  (1,22) rectangle (2,23)
  (2,22) rectangle (3,23)
  (3,22) rectangle (4,23)
  (22,22) rectangle (23,23)
  (8,23) rectangle (9,24)
  (9,23) rectangle (10,24)
  (10,23) rectangle (11,24)
  (23,23) rectangle (24,24)
  (24,23) rectangle (25,24)
  (25,23) rectangle (26,24)
  (8,24) rectangle (9,25)
  (9,24) rectangle (10,25)
  (10,24) rectangle (11,25)
  (23,24) rectangle (24,25)
  (24,24) rectangle (25,25)
  (25,24) rectangle (26,25)
  (8,25) rectangle (9,26)
  (9,25) rectangle (10,26)
  (10,25) rectangle (11,26)
  (25,25) rectangle (26,26)
  (1,26) rectangle (2,27)
  (2,26) rectangle (3,27)
  (26,26) rectangle (27,27)
  (27,26) rectangle (28,27)
  (1,27) rectangle (2,28)
  (2,27) rectangle (3,28)
  (26,27) rectangle (27,28)
  (27,27) rectangle (28,28)
  (1,28) rectangle (2,29)
  (2,28) rectangle (3,29)
  (26,28) rectangle (27,29)
  (27,28) rectangle (28,29)
  (28,28) rectangle (29,29)
  (1,29) rectangle (2,30)
  (2,29) rectangle (3,30)
  (3,29) rectangle (4,30)
  (29,29) rectangle (30,30)
  (32,29) rectangle (33,30)
  (4,30) rectangle (5,31)
  (5,30) rectangle (6,31)
  (30,30) rectangle (31,31)
  (34,30) rectangle (35,31)
  (1,31) rectangle (2,32)
  (2,31) rectangle (3,32)
  (3,31) rectangle (4,32)
  (12,31) rectangle (13,32)
  (13,31) rectangle (14,32)
  (29,31) rectangle (30,32)
  (31,31) rectangle (32,32)
  (32,31) rectangle (33,32)
  (1,32) rectangle (2,33)
  (2,32) rectangle (3,33)
  (3,32) rectangle (4,33)
  (12,32) rectangle (13,33)
  (13,32) rectangle (14,33)
  (31,32) rectangle (32,33)
  (32,32) rectangle (33,33)
  (4,33) rectangle (5,34)
  (5,33) rectangle (6,34)
  (30,33) rectangle (31,34)
  (33,33) rectangle (34,34)
  (34,33) rectangle (35,34)
  (5,34) rectangle (6,35)
  (33,34) rectangle (34,35)
  (34,34) rectangle (35,35)
  (6,35) rectangle (7,36)
  (7,35) rectangle (8,36)
  (15,35) rectangle (16,36)
  (16,35) rectangle (17,36)
  (35,35) rectangle (36,36)
  (37,35) rectangle (38,36)
  (6,36) rectangle (7,37)
  (7,36) rectangle (8,37)
  (15,36) rectangle (16,37)
  (16,36) rectangle (17,37)
  (36,36) rectangle (37,37)
  (41,36) rectangle (42,37)
  (6,37) rectangle (7,38)
  (7,37) rectangle (8,38)
  (15,37) rectangle (16,38)
  (16,37) rectangle (17,38)
  (38,37) rectangle (39,38)
  (6,38) rectangle (7,39)
  (7,38) rectangle (8,39)
  (15,38) rectangle (16,39)
  (16,38) rectangle (17,39)
  (35,38) rectangle (36,39)
  (37,38) rectangle (38,39)
  (38,38) rectangle (39,39)
  (3,39) rectangle (4,40)
  (17,39) rectangle (18,40)
  (18,39) rectangle (19,40)
  (39,39) rectangle (40,40)
  (1,40) rectangle (2,41)
  (2,40) rectangle (3,41)
  (3,40) rectangle (4,41)
  (12,40) rectangle (13,41)
  (13,40) rectangle (14,41)
  (40,40) rectangle (41,41)
  (6,41) rectangle (7,42)
  (7,41) rectangle (8,42)
  (15,41) rectangle (16,42)
  (16,41) rectangle (17,42)
  (36,41) rectangle (37,42)
  (41,41) rectangle (42,42)
  (19,42) rectangle (20,43)
  (20,42) rectangle (21,43)
  (21,42) rectangle (22,43)
  (45,42) rectangle (46,43)
  (21,43) rectangle (22,44)
  (42,43) rectangle (43,44)
  (43,43) rectangle (44,44)
  (44,43) rectangle (45,44)
  (19,44) rectangle (20,45)
  (20,44) rectangle (21,45)
  (21,44) rectangle (22,45)
  (42,44) rectangle (43,45)
  (44,44) rectangle (45,45)
  (19,45) rectangle (20,46)
  (20,45) rectangle (21,46)
  (21,45) rectangle (22,46)
  (42,45) rectangle (43,46)
  (43,45) rectangle (44,46)
  (45,45) rectangle (46,46)
  (4,46) rectangle (5,47)
  (46,46) rectangle (47,47)
  (47,46) rectangle (48,47)
  (5,47) rectangle (6,48)
  (46,47) rectangle (47,48)
  (47,47) rectangle (48,48)
  (4,48) rectangle (5,49)
  (5,48) rectangle (6,49)
  (48,48) rectangle (49,49)
  (49,48) rectangle (50,49)
  (4,49) rectangle (5,50)
  (5,49) rectangle (6,50)
  (48,49) rectangle (49,50)
  (49,49) rectangle (50,50)
  (19,50) rectangle (20,51)
  (20,50) rectangle (21,51)
  (21,50) rectangle (22,51)
  (50,50) rectangle (51,51)
  (51,50) rectangle (52,51)
  (19,51) rectangle (20,52)
  (20,51) rectangle (21,52)
  (21,51) rectangle (22,52)
  (50,51) rectangle (51,52)
  (51,51) rectangle (52,52)
  (1,52) rectangle (2,53)
  (2,52) rectangle (3,53)
  (8,52) rectangle (9,53)
  (9,52) rectangle (10,53)
  (10,52) rectangle (11,53)
  (18,52) rectangle (19,53)
  (25,52) rectangle (26,53)
  (26,52) rectangle (27,53)
  (27,52) rectangle (28,53)
  (52,52) rectangle (53,53)
  (0,53) rectangle (1,54)
  (53,53) rectangle (54,54)
  (54,53) rectangle (55,54)
  (55,53) rectangle (56,54)
  (0,54) rectangle (1,55)
  (53,54) rectangle (54,55)
  (54,54) rectangle (55,55)
  (55,54) rectangle (56,55)
  (0,55) rectangle (1,56)
  (53,55) rectangle (54,56)
  (54,55) rectangle (55,56)
  (55,55) rectangle (56,56)
  (56,56) rectangle (57,57)
  (11,57) rectangle (12,58)
  (57,57) rectangle (58,58)
  (1,58) rectangle (2,59)
  (2,58) rectangle (3,59)
  (26,58) rectangle (27,59)
  (27,58) rectangle (28,59)
  (58,58) rectangle (59,59)
  (62,58) rectangle (63,59)
  (8,59) rectangle (9,60)
  (9,59) rectangle (10,60)
  (10,59) rectangle (11,60)
  (23,59) rectangle (24,60)
  (24,59) rectangle (25,60)
  (25,59) rectangle (26,60)
  (63,59) rectangle (64,60)
  (1,60) rectangle (2,61)
  (2,60) rectangle (3,61)
  (3,60) rectangle (4,61)
  (26,60) rectangle (27,61)
  (27,60) rectangle (28,61)
  (60,60) rectangle (61,61)
  (64,60) rectangle (65,61)
  (1,61) rectangle (2,62)
  (2,61) rectangle (3,62)
  (3,61) rectangle (4,62)
  (8,61) rectangle (9,62)
  (9,61) rectangle (10,62)
  (10,61) rectangle (11,62)
  (17,61) rectangle (18,62)
  (18,61) rectangle (19,62)
  (23,61) rectangle (24,62)
  (24,61) rectangle (25,62)
  (25,61) rectangle (26,62)
  (26,61) rectangle (27,62)
  (27,61) rectangle (28,62)
  (28,61) rectangle (29,62)
  (39,61) rectangle (40,62)
  (52,61) rectangle (53,62)
  (58,61) rectangle (59,62)
  (59,61) rectangle (60,62)
  (60,61) rectangle (61,62)
  (61,61) rectangle (62,62)
  (62,61) rectangle (63,62)
  (63,61) rectangle (64,62)
  (64,61) rectangle (65,62)
  (1,62) rectangle (2,63)
  (2,62) rectangle (3,63)
  (26,62) rectangle (27,63)
  (27,62) rectangle (28,63)
  (28,62) rectangle (29,63)
  (58,62) rectangle (59,63)
  (62,62) rectangle (63,63)
  (8,63) rectangle (9,64)
  (9,63) rectangle (10,64)
  (10,63) rectangle (11,64)
  (23,63) rectangle (24,64)
  (24,63) rectangle (25,64)
  (25,63) rectangle (26,64)
  (59,63) rectangle (60,64)
  (63,63) rectangle (64,64)
  (1,64) rectangle (2,65)
  (2,64) rectangle (3,65)
  (3,64) rectangle (4,65)
  (26,64) rectangle (27,65)
  (27,64) rectangle (28,65)
  (60,64) rectangle (61,65)
  (64,64) rectangle (65,65)
  (0,65) rectangle (1,66)
  (65,65) rectangle (66,66)
  (67,65) rectangle (68,66)
  (68,65) rectangle (69,66)
  (66,66) rectangle (67,67)
  (0,67) rectangle (1,68)
  (65,67) rectangle (66,68)
  (67,67) rectangle (68,68)
  (68,67) rectangle (69,68)
  (0,68) rectangle (1,69)
  (65,68) rectangle (66,69)
  (67,68) rectangle (68,69)
  (68,68) rectangle (69,69)
  (8,69) rectangle (9,70)
  (9,69) rectangle (10,70)
  (10,69) rectangle (11,70)
  (20,69) rectangle (21,70)
  (21,69) rectangle (22,70)
  (25,69) rectangle (26,70)
  (69,69) rectangle (70,70)
  (70,69) rectangle (71,70)
  (8,70) rectangle (9,71)
  (9,70) rectangle (10,71)
  (10,70) rectangle (11,71)
  (20,70) rectangle (21,71)
  (21,70) rectangle (22,71)
  (69,70) rectangle (70,71)
  (70,70) rectangle (71,71)
  (8,71) rectangle (9,72)
  (9,71) rectangle (10,72)
  (10,71) rectangle (11,72)
  (25,71) rectangle (26,72)
  (71,71) rectangle (72,72)
  (72,71) rectangle (73,72)
  (8,72) rectangle (9,73)
  (9,72) rectangle (10,73)
  (10,72) rectangle (11,73)
  (71,72) rectangle (72,73)
  (72,72) rectangle (73,73)
  (73,73) rectangle (74,74)
  (74,73) rectangle (75,74)
  (73,74) rectangle (74,75)
  (74,74) rectangle (75,75)
  (75,75) rectangle (76,76)
  (76,75) rectangle (77,76)
  (77,75) rectangle (78,76)
  (76,76) rectangle (77,77)
  (77,76) rectangle (78,77)
  (75,77) rectangle (76,78)
  (76,77) rectangle (77,78)
  (77,77) rectangle (78,78)
  (14,78) rectangle (15,79)
  (17,78) rectangle (18,79)
  (18,78) rectangle (19,79)
  (39,78) rectangle (40,79)
  (47,78) rectangle (48,79)
  (78,78) rectangle (79,79)
  (1,79) rectangle (2,80)
  (2,79) rectangle (3,80)
  (3,79) rectangle (4,80)
  (5,79) rectangle (6,80)
  (12,79) rectangle (13,80)
  (13,79) rectangle (14,80)
  (14,79) rectangle (15,80)
  (40,79) rectangle (41,80)
  (49,79) rectangle (50,80)
  (79,79) rectangle (80,80)
  (80,79) rectangle (81,80)
  (1,80) rectangle (2,81)
  (2,80) rectangle (3,81)
  (12,80) rectangle (13,81)
  (13,80) rectangle (14,81)
  (40,80) rectangle (41,81)
  (49,80) rectangle (50,81)
  (79,80) rectangle (80,81)
  (80,80) rectangle (81,81)
  (6,81) rectangle (7,82)
  (7,81) rectangle (8,82)
  (15,81) rectangle (16,82)
  (16,81) rectangle (17,82)
  (19,81) rectangle (20,82)
  (20,81) rectangle (21,82)
  (21,81) rectangle (22,82)
  (41,81) rectangle (42,82)
  (51,81) rectangle (52,82)
  (81,81) rectangle (82,82)
  (6,82) rectangle (7,83)
  (7,82) rectangle (8,83)
  (15,82) rectangle (16,83)
  (16,82) rectangle (17,83)
  (41,82) rectangle (42,83)
  (82,82) rectangle (83,83)
  (17,83) rectangle (18,84)
  (18,83) rectangle (19,84)
  (22,83) rectangle (23,84)
  (39,83) rectangle (40,84)
  (83,83) rectangle (84,84)
  (1,84) rectangle (2,85)
  (2,84) rectangle (3,85)
  (3,84) rectangle (4,85)
  (12,84) rectangle (13,85)
  (13,84) rectangle (14,85)
  (22,84) rectangle (23,85)
  (40,84) rectangle (41,85)
  (84,84) rectangle (85,85)
  (85,84) rectangle (86,85)
  (1,85) rectangle (2,86)
  (2,85) rectangle (3,86)
  (12,85) rectangle (13,86)
  (13,85) rectangle (14,86)
  (40,85) rectangle (41,86)
  (84,85) rectangle (85,86)
  (85,85) rectangle (86,86)
  (1,86) rectangle (2,87)
  (2,86) rectangle (3,87)
  (3,86) rectangle (4,87)
  (8,86) rectangle (9,87)
  (9,86) rectangle (10,87)
  (10,86) rectangle (11,87)
  (18,86) rectangle (19,87)
  (23,86) rectangle (24,87)
  (24,86) rectangle (25,87)
  (25,86) rectangle (26,87)
  (26,86) rectangle (27,87)
  (27,86) rectangle (28,87)
  (59,86) rectangle (60,87)
  (60,86) rectangle (61,87)
  (64,86) rectangle (65,87)
  (86,86) rectangle (87,87)
  (87,86) rectangle (88,87)
  (1,87) rectangle (2,88)
  (2,87) rectangle (3,88)
  (3,87) rectangle (4,88)
  (8,87) rectangle (9,88)
  (9,87) rectangle (10,88)
  (10,87) rectangle (11,88)
  (17,87) rectangle (18,88)
  (18,87) rectangle (19,88)
  (23,87) rectangle (24,88)
  (24,87) rectangle (25,88)
  (25,87) rectangle (26,88)
  (26,87) rectangle (27,88)
  (27,87) rectangle (28,88)
  (28,87) rectangle (29,88)
  (39,87) rectangle (40,88)
  (58,87) rectangle (59,88)
  (60,87) rectangle (61,88)
  (62,87) rectangle (63,88)
  (63,87) rectangle (64,88)
  (64,87) rectangle (65,88)
  (86,87) rectangle (87,88)
  (87,87) rectangle (88,88)
  (0,88) rectangle (1,89)
  (1,88) rectangle (2,89)
  (2,88) rectangle (3,89)
  (3,88) rectangle (4,89)
  (26,88) rectangle (27,89)
  (27,88) rectangle (28,89)
  (28,88) rectangle (29,89)
  (58,88) rectangle (59,89)
  (60,88) rectangle (61,89)
  (62,88) rectangle (63,89)
  (64,88) rectangle (65,89)
  (65,88) rectangle (66,89)
  (66,88) rectangle (67,89)
  (67,88) rectangle (68,89)
  (68,88) rectangle (69,89)
  (88,88) rectangle (89,89)
  (1,89) rectangle (2,90)
  (2,89) rectangle (3,90)
  (3,89) rectangle (4,90)
  (8,89) rectangle (9,90)
  (9,89) rectangle (10,90)
  (10,89) rectangle (11,90)
  (17,89) rectangle (18,90)
  (18,89) rectangle (19,90)
  (19,89) rectangle (20,90)
  (20,89) rectangle (21,90)
  (21,89) rectangle (22,90)
  (23,89) rectangle (24,90)
  (24,89) rectangle (25,90)
  (25,89) rectangle (26,90)
  (26,89) rectangle (27,90)
  (27,89) rectangle (28,90)
  (28,89) rectangle (29,90)
  (39,89) rectangle (40,90)
  (51,89) rectangle (52,90)
  (52,89) rectangle (53,90)
  (58,89) rectangle (59,90)
  (59,89) rectangle (60,90)
  (60,89) rectangle (61,90)
  (61,89) rectangle (62,90)
  (62,89) rectangle (63,90)
  (63,89) rectangle (64,90)
  (64,89) rectangle (65,90)
  (69,89) rectangle (70,90)
  (70,89) rectangle (71,90)
  (89,89) rectangle (90,90)
  (1,90) rectangle (2,91)
  (2,90) rectangle (3,91)
  (3,90) rectangle (4,91)
  (8,90) rectangle (9,91)
  (9,90) rectangle (10,91)
  (10,90) rectangle (11,91)
  (17,90) rectangle (18,91)
  (18,90) rectangle (19,91)
  (23,90) rectangle (24,91)
  (24,90) rectangle (25,91)
  (25,90) rectangle (26,91)
  (26,90) rectangle (27,91)
  (27,90) rectangle (28,91)
  (28,90) rectangle (29,91)
  (39,90) rectangle (40,91)
  (52,90) rectangle (53,91)
  (58,90) rectangle (59,91)
  (59,90) rectangle (60,91)
  (60,90) rectangle (61,91)
  (61,90) rectangle (62,91)
  (62,90) rectangle (63,91)
  (63,90) rectangle (64,91)
  (64,90) rectangle (65,91)
  (71,90) rectangle (72,91)
  (72,90) rectangle (73,91)
  (90,90) rectangle (91,91)
  (8,91) rectangle (9,92)
  (9,91) rectangle (10,92)
  (10,91) rectangle (11,92)
  (23,91) rectangle (24,92)
  (24,91) rectangle (25,92)
  (25,91) rectangle (26,92)
  (59,91) rectangle (60,92)
  (63,91) rectangle (64,92)
  (71,91) rectangle (72,92)
  (72,91) rectangle (73,92)
  (91,91) rectangle (92,92)
  (1,92) rectangle (2,93)
  (2,92) rectangle (3,93)
  (3,92) rectangle (4,93)
  (22,92) rectangle (23,93)
  (26,92) rectangle (27,93)
  (27,92) rectangle (28,93)
  (28,92) rectangle (29,93)
  (58,92) rectangle (59,93)
  (62,92) rectangle (63,93)
  (92,92) rectangle (93,93)
  (93,92) rectangle (94,93)
  (1,93) rectangle (2,94)
  (2,93) rectangle (3,94)
  (3,93) rectangle (4,94)
  (22,93) rectangle (23,94)
  (26,93) rectangle (27,94)
  (27,93) rectangle (28,94)
  (28,93) rectangle (29,94)
  (62,93) rectangle (63,94)
  (92,93) rectangle (93,94)
  (93,93) rectangle (94,94)
  (1,94) rectangle (2,95)
  (2,94) rectangle (3,95)
  (22,94) rectangle (23,95)
  (26,94) rectangle (27,95)
  (27,94) rectangle (28,95)
  (28,94) rectangle (29,95)
  (64,94) rectangle (65,95)
  (94,94) rectangle (95,95)
  (19,95) rectangle (20,96)
  (20,95) rectangle (21,96)
  (21,95) rectangle (22,96)
  (51,95) rectangle (52,96)
  (74,95) rectangle (75,96)
  (95,95) rectangle (96,96)
  (1,96) rectangle (2,97)
  (2,96) rectangle (3,97)
  (14,96) rectangle (15,97)
  (26,96) rectangle (27,97)
  (27,96) rectangle (28,97)
  (28,96) rectangle (29,97)
  (49,96) rectangle (50,97)
  (64,96) rectangle (65,97)
  (96,96) rectangle (97,97)
  (1,97) rectangle (2,98)
  (2,97) rectangle (3,98)
  (3,97) rectangle (4,98)
  (4,97) rectangle (5,98)
  (5,97) rectangle (6,98)
  (14,97) rectangle (15,98)
  (26,97) rectangle (27,98)
  (27,97) rectangle (28,98)
  (28,97) rectangle (29,98)
  (30,97) rectangle (31,98)
  (33,97) rectangle (34,98)
  (34,97) rectangle (35,98)
  (58,97) rectangle (59,98)
  (62,97) rectangle (63,98)
  (97,97) rectangle (98,98)
  (98,97) rectangle (99,98)
  (1,98) rectangle (2,99)
  (2,98) rectangle (3,99)
  (3,98) rectangle (4,99)
  (5,98) rectangle (6,99)
  (14,98) rectangle (15,99)
  (26,98) rectangle (27,99)
  (27,98) rectangle (28,99)
  (28,98) rectangle (29,99)
  (34,98) rectangle (35,99)
  (62,98) rectangle (63,99)
  (97,98) rectangle (98,99)
  (98,98) rectangle (99,99)
  (8,99) rectangle (9,100)
  (9,99) rectangle (10,100)
  (10,99) rectangle (11,100)
  (19,99) rectangle (20,100)
  (20,99) rectangle (21,100)
  (21,99) rectangle (22,100)
  (23,99) rectangle (24,100)
  (24,99) rectangle (25,100)
  (25,99) rectangle (26,100)
  (42,99) rectangle (43,100)
  (43,99) rectangle (44,100)
  (45,99) rectangle (46,100)
  (59,99) rectangle (60,100)
  (63,99) rectangle (64,100)
  (69,99) rectangle (70,100)
  (70,99) rectangle (71,100)
  (99,99) rectangle (100,100)
  (0,100) rectangle (1,101)
  (1,100) rectangle (2,101)
  (2,100) rectangle (3,101)
  (3,100) rectangle (4,101)
  (6,100) rectangle (7,101)
  (7,100) rectangle (8,101)
  (11,100) rectangle (12,101)
  (12,100) rectangle (13,101)
  (13,100) rectangle (14,101)
  (15,100) rectangle (16,101)
  (16,100) rectangle (17,101)
  (17,100) rectangle (18,101)
  (18,100) rectangle (19,101)
  (29,100) rectangle (30,101)
  (31,100) rectangle (32,101)
  (32,100) rectangle (33,101)
  (35,100) rectangle (36,101)
  (36,100) rectangle (37,101)
  (38,100) rectangle (39,101)
  (39,100) rectangle (40,101)
  (40,100) rectangle (41,101)
  (41,100) rectangle (42,101)
  (54,100) rectangle (55,101)
  (55,100) rectangle (56,101)
  (56,100) rectangle (57,101)
  (57,100) rectangle (58,101)
  (100,100) rectangle (101,101)
  (101,100) rectangle (102,101)
  (0,101) rectangle (1,102)
  (1,101) rectangle (2,102)
  (2,101) rectangle (3,102)
  (3,101) rectangle (4,102)
  (6,101) rectangle (7,102)
  (7,101) rectangle (8,102)
  (11,101) rectangle (12,102)
  (12,101) rectangle (13,102)
  (13,101) rectangle (14,102)
  (15,101) rectangle (16,102)
  (16,101) rectangle (17,102)
  (17,101) rectangle (18,102)
  (18,101) rectangle (19,102)
  (29,101) rectangle (30,102)
  (31,101) rectangle (32,102)
  (32,101) rectangle (33,102)
  (35,101) rectangle (36,102)
  (36,101) rectangle (37,102)
  (37,101) rectangle (38,102)
  (38,101) rectangle (39,102)
  (39,101) rectangle (40,102)
  (40,101) rectangle (41,102)
  (41,101) rectangle (42,102)
  (54,101) rectangle (55,102)
  (55,101) rectangle (56,102)
  (56,101) rectangle (57,102)
  (100,101) rectangle (101,102)
  (101,101) rectangle (102,102)
  (0,102) rectangle (1,103)
  (1,102) rectangle (2,103)
  (2,102) rectangle (3,103)
  (3,102) rectangle (4,103)
  (8,102) rectangle (9,103)
  (9,102) rectangle (10,103)
  (10,102) rectangle (11,103)
  (11,102) rectangle (12,103)
  (17,102) rectangle (18,103)
  (18,102) rectangle (19,103)
  (23,102) rectangle (24,103)
  (24,102) rectangle (25,103)
  (25,102) rectangle (26,103)
  (26,102) rectangle (27,103)
  (27,102) rectangle (28,103)
  (28,102) rectangle (29,103)
  (39,102) rectangle (40,103)
  (52,102) rectangle (53,103)
  (57,102) rectangle (58,103)
  (58,102) rectangle (59,103)
  (60,102) rectangle (61,103)
  (62,102) rectangle (63,103)
  (63,102) rectangle (64,103)
  (64,102) rectangle (65,103)
  (65,102) rectangle (66,103)
  (66,102) rectangle (67,103)
  (67,102) rectangle (68,103)
  (86,102) rectangle (87,103)
  (87,102) rectangle (88,103)
  (88,102) rectangle (89,103)
  (102,102) rectangle (103,103)
  (103,102) rectangle (104,103)
  (0,103) rectangle (1,104)
  (1,103) rectangle (2,104)
  (2,103) rectangle (3,104)
  (3,103) rectangle (4,104)
  (8,103) rectangle (9,104)
  (9,103) rectangle (10,104)
  (10,103) rectangle (11,104)
  (17,103) rectangle (18,104)
  (18,103) rectangle (19,104)
  (25,103) rectangle (26,104)
  (26,103) rectangle (27,104)
  (27,103) rectangle (28,104)
  (28,103) rectangle (29,104)
  (39,103) rectangle (40,104)
  (52,103) rectangle (53,104)
  (57,103) rectangle (58,104)
  (58,103) rectangle (59,104)
  (60,103) rectangle (61,104)
  (62,103) rectangle (63,104)
  (64,103) rectangle (65,104)
  (65,103) rectangle (66,104)
  (66,103) rectangle (67,104)
  (67,103) rectangle (68,104)
  (68,103) rectangle (69,104)
  (102,103) rectangle (103,104)
  (103,103) rectangle (104,104)
  (1,104) rectangle (2,105)
  (2,104) rectangle (3,105)
  (3,104) rectangle (4,105)
  (8,104) rectangle (9,105)
  (9,104) rectangle (10,105)
  (10,104) rectangle (11,105)
  (17,104) rectangle (18,105)
  (18,104) rectangle (19,105)
  (19,104) rectangle (20,105)
  (20,104) rectangle (21,105)
  (21,104) rectangle (22,105)
  (23,104) rectangle (24,105)
  (24,104) rectangle (25,105)
  (25,104) rectangle (26,105)
  (26,104) rectangle (27,105)
  (27,104) rectangle (28,105)
  (28,104) rectangle (29,105)
  (39,104) rectangle (40,105)
  (51,104) rectangle (52,105)
  (52,104) rectangle (53,105)
  (58,104) rectangle (59,105)
  (59,104) rectangle (60,105)
  (60,104) rectangle (61,105)
  (61,104) rectangle (62,105)
  (62,104) rectangle (63,105)
  (63,104) rectangle (64,105)
  (64,104) rectangle (65,105)
  (69,104) rectangle (70,105)
  (70,104) rectangle (71,105)
  (71,104) rectangle (72,105)
  (72,104) rectangle (73,105)
  (81,104) rectangle (82,105)
  (82,104) rectangle (83,105)
  (89,104) rectangle (90,105)
  (90,104) rectangle (91,105)
  (104,104) rectangle (105,105)
  (1,105) rectangle (2,106)
  (2,105) rectangle (3,106)
  (3,105) rectangle (4,106)
  (8,105) rectangle (9,106)
  (9,105) rectangle (10,106)
  (10,105) rectangle (11,106)
  (17,105) rectangle (18,106)
  (18,105) rectangle (19,106)
  (22,105) rectangle (23,106)
  (23,105) rectangle (24,106)
  (24,105) rectangle (25,106)
  (25,105) rectangle (26,106)
  (26,105) rectangle (27,106)
  (27,105) rectangle (28,106)
  (28,105) rectangle (29,106)
  (39,105) rectangle (40,106)
  (58,105) rectangle (59,106)
  (60,105) rectangle (61,106)
  (62,105) rectangle (63,106)
  (64,105) rectangle (65,106)
  (71,105) rectangle (72,106)
  (72,105) rectangle (73,106)
  (83,105) rectangle (84,106)
  (86,105) rectangle (87,106)
  (87,105) rectangle (88,106)
  (91,105) rectangle (92,106)
  (92,105) rectangle (93,106)
  (93,105) rectangle (94,106)
  (94,105) rectangle (95,106)
  (105,105) rectangle (106,106)
  (1,106) rectangle (2,107)
  (2,106) rectangle (3,107)
  (3,106) rectangle (4,107)
  (8,106) rectangle (9,107)
  (9,106) rectangle (10,107)
  (10,106) rectangle (11,107)
  (17,106) rectangle (18,107)
  (18,106) rectangle (19,107)
  (19,106) rectangle (20,107)
  (20,106) rectangle (21,107)
  (21,106) rectangle (22,107)
  (23,106) rectangle (24,107)
  (24,106) rectangle (25,107)
  (25,106) rectangle (26,107)
  (26,106) rectangle (27,107)
  (27,106) rectangle (28,107)
  (28,106) rectangle (29,107)
  (39,106) rectangle (40,107)
  (51,106) rectangle (52,107)
  (52,106) rectangle (53,107)
  (58,106) rectangle (59,107)
  (59,106) rectangle (60,107)
  (60,106) rectangle (61,107)
  (61,106) rectangle (62,107)
  (62,106) rectangle (63,107)
  (63,106) rectangle (64,107)
  (64,106) rectangle (65,107)
  (69,106) rectangle (70,107)
  (70,106) rectangle (71,107)
  (74,106) rectangle (75,107)
  (89,106) rectangle (90,107)
  (95,106) rectangle (96,107)
  (106,106) rectangle (107,107)
  (1,107) rectangle (2,108)
  (2,107) rectangle (3,108)
  (3,107) rectangle (4,108)
  (4,107) rectangle (5,108)
  (5,107) rectangle (6,108)
  (8,107) rectangle (9,108)
  (9,107) rectangle (10,108)
  (10,107) rectangle (11,108)
  (14,107) rectangle (15,108)
  (17,107) rectangle (18,108)
  (18,107) rectangle (19,108)
  (19,107) rectangle (20,108)
  (20,107) rectangle (21,108)
  (21,107) rectangle (22,108)
  (23,107) rectangle (24,108)
  (24,107) rectangle (25,108)
  (25,107) rectangle (26,108)
  (26,107) rectangle (27,108)
  (27,107) rectangle (28,108)
  (28,107) rectangle (29,108)
  (30,107) rectangle (31,108)
  (33,107) rectangle (34,108)
  (34,107) rectangle (35,108)
  (39,107) rectangle (40,108)
  (42,107) rectangle (43,108)
  (43,107) rectangle (44,108)
  (44,107) rectangle (45,108)
  (45,107) rectangle (46,108)
  (46,107) rectangle (47,108)
  (47,107) rectangle (48,108)
  (49,107) rectangle (50,108)
  (58,107) rectangle (59,108)
  (60,107) rectangle (61,108)
  (62,107) rectangle (63,108)
  (64,107) rectangle (65,108)
  (69,107) rectangle (70,108)
  (70,107) rectangle (71,108)
  (78,107) rectangle (79,108)
  (86,107) rectangle (87,108)
  (87,107) rectangle (88,108)
  (96,107) rectangle (97,108)
  (97,107) rectangle (98,108)
  (98,107) rectangle (99,108)
  (99,107) rectangle (100,108)
  (107,107) rectangle (108,108)
  (1,108) rectangle (2,109)
  (2,108) rectangle (3,109)
  (3,108) rectangle (4,109)
  (8,108) rectangle (9,109)
  (9,108) rectangle (10,109)
  (10,108) rectangle (11,109)
  (17,108) rectangle (18,109)
  (18,108) rectangle (19,109)
  (23,108) rectangle (24,109)
  (24,108) rectangle (25,109)
  (25,108) rectangle (26,109)
  (26,108) rectangle (27,109)
  (27,108) rectangle (28,109)
  (28,108) rectangle (29,109)
  (39,108) rectangle (40,109)
  (52,108) rectangle (53,109)
  (58,108) rectangle (59,109)
  (59,108) rectangle (60,109)
  (60,108) rectangle (61,109)
  (61,108) rectangle (62,109)
  (62,108) rectangle (63,109)
  (63,108) rectangle (64,109)
  (64,108) rectangle (65,109)
  (71,108) rectangle (72,109)
  (72,108) rectangle (73,109)
  (90,108) rectangle (91,109)
  (108,108) rectangle (109,109)
;
\draw[black,line width=0.4pt] (0,0) rectangle (109,109);
\draw[line width=0.4pt] (0.5,109) -- ([yshift=-3pt]0.5,109);
\node[anchor=north,inner sep=0pt,yshift=-6pt] at (0.5,109) {1};
\draw[line width=0.4pt] (0,0.5) -- ([xshift=-3pt]0,0.5);
\node[anchor=east,inner sep=0pt,xshift=-6pt] at (0,0.5) {1};
\draw[line width=0.4pt] (49.5,109) -- ([yshift=-3pt]49.5,109);
\node[anchor=north,inner sep=0pt,yshift=-6pt] at (49.5,109) {50};
\draw[line width=0.4pt] (0,49.5) -- ([xshift=-3pt]0,49.5);
\node[anchor=east,inner sep=0pt,xshift=-6pt] at (0,49.5) {50};
\draw[line width=0.4pt] (108.5,109) -- ([yshift=-3pt]108.5,109);
\node[anchor=north,inner sep=0pt,yshift=-6pt] at (108.5,109) {109};
\draw[line width=0.4pt] (0,108.5) -- ([xshift=-3pt]0,108.5);
\node[anchor=east,inner sep=0pt,xshift=-6pt] at (0,108.5) {109};
\node[anchor=north,inner sep=0pt,yshift=-22pt] at (54.5,109) {Master integral number};
\node[rotate=90,anchor=south,inner sep=0pt] at ([xshift=-29pt]0,54.5) {Master integral number};
\end{tikzpicture}
\endgroup

%% file: Diagrams/DE_split_matrix.tex
\begingroup
\definecolor{DEBlockSeparator}{RGB}{185,190,196}
\pgfmathsetlengthmacro{\DECellSize}{(\linewidth-52pt)/109}
\begin{tikzpicture}[x=\DECellSize,y=-\DECellSize,font=\normalsize]
\path[fill=white] (0,0) rectangle (109,109);
\path[fill=BrickRed,draw=none]
  (0,0) rectangle (1,1)
  (1,1) rectangle (2,2)
  (2,1) rectangle (3,2)
  (1,2) rectangle (2,3)
  (2,2) rectangle (3,3)
  (1,3) rectangle (2,4)
  (2,3) rectangle (3,4)
  (3,3) rectangle (4,4)
  (4,4) rectangle (5,5)
  (5,4) rectangle (6,5)
  (4,5) rectangle (5,6)
  (5,5) rectangle (6,6)
  (6,6) rectangle (7,7)
  (7,6) rectangle (8,7)
  (8,6) rectangle (9,7)
  (6,7) rectangle (7,8)
  (7,7) rectangle (8,8)
  (8,7) rectangle (9,8)
  (6,8) rectangle (7,9)
  (7,8) rectangle (8,9)
  (8,8) rectangle (9,9)
  (0,9) rectangle (1,10)
  (9,9) rectangle (10,10)
  (1,10) rectangle (2,11)
  (2,10) rectangle (3,11)
  (10,10) rectangle (11,11)
  (11,10) rectangle (12,11)
  (1,11) rectangle (2,12)
  (2,11) rectangle (3,12)
  (10,11) rectangle (11,12)
  (11,11) rectangle (12,12)
  (5,12) rectangle (6,13)
  (12,12) rectangle (13,13)
  (13,12) rectangle (14,13)
  (4,13) rectangle (5,14)
  (5,13) rectangle (6,14)
  (12,13) rectangle (13,14)
  (13,13) rectangle (14,14)
  (1,14) rectangle (2,15)
  (14,14) rectangle (15,15)
  (15,14) rectangle (16,15)
  (2,15) rectangle (3,16)
  (14,15) rectangle (15,16)
  (15,15) rectangle (16,16)
  (1,16) rectangle (2,17)
  (2,16) rectangle (3,17)
  (3,16) rectangle (4,17)
  (16,16) rectangle (17,17)
  (6,17) rectangle (7,18)
  (7,17) rectangle (8,18)
  (8,17) rectangle (9,18)
  (17,17) rectangle (18,18)
  (18,17) rectangle (19,18)
  (6,18) rectangle (7,19)
  (7,18) rectangle (8,19)
  (8,18) rectangle (9,19)
  (17,18) rectangle (18,19)
  (18,18) rectangle (19,19)
  (19,18) rectangle (20,19)
  (6,19) rectangle (7,20)
  (7,19) rectangle (8,20)
  (8,19) rectangle (9,20)
  (19,19) rectangle (20,20)
  (1,20) rectangle (2,21)
  (2,20) rectangle (3,21)
  (20,20) rectangle (21,21)
  (21,20) rectangle (22,21)
  (1,21) rectangle (2,22)
  (2,21) rectangle (3,22)
  (20,21) rectangle (21,22)
  (21,21) rectangle (22,22)
  (1,22) rectangle (2,23)
  (2,22) rectangle (3,23)
  (20,22) rectangle (21,23)
  (21,22) rectangle (22,23)
  (22,22) rectangle (23,23)
  (1,23) rectangle (2,24)
  (2,23) rectangle (3,24)
  (3,23) rectangle (4,24)
  (23,23) rectangle (24,24)
  (24,23) rectangle (25,24)
  (25,23) rectangle (26,24)
  (1,24) rectangle (2,25)
  (2,24) rectangle (3,25)
  (3,24) rectangle (4,25)
  (10,24) rectangle (11,25)
  (11,24) rectangle (12,25)
  (23,24) rectangle (24,25)
  (24,24) rectangle (25,25)
  (25,24) rectangle (26,25)
  (1,25) rectangle (2,26)
  (2,25) rectangle (3,26)
  (3,25) rectangle (4,26)
  (10,25) rectangle (11,26)
  (11,25) rectangle (12,26)
  (23,25) rectangle (24,26)
  (24,25) rectangle (25,26)
  (25,25) rectangle (26,26)
  (4,26) rectangle (5,27)
  (5,26) rectangle (6,27)
  (12,26) rectangle (13,27)
  (13,26) rectangle (14,27)
  (26,26) rectangle (27,27)
  (28,26) rectangle (29,27)
  (4,27) rectangle (5,28)
  (5,27) rectangle (6,28)
  (12,27) rectangle (13,28)
  (13,27) rectangle (14,28)
  (27,27) rectangle (28,28)
  (32,27) rectangle (33,28)
  (4,28) rectangle (5,29)
  (5,28) rectangle (6,29)
  (12,28) rectangle (13,29)
  (13,28) rectangle (14,29)
  (28,28) rectangle (29,29)
  (29,28) rectangle (30,29)
  (4,29) rectangle (5,30)
  (5,29) rectangle (6,30)
  (12,29) rectangle (13,30)
  (13,29) rectangle (14,30)
  (26,29) rectangle (27,30)
  (28,29) rectangle (29,30)
  (29,29) rectangle (30,30)
  (3,30) rectangle (4,31)
  (14,30) rectangle (15,31)
  (15,30) rectangle (16,31)
  (30,30) rectangle (31,31)
  (1,31) rectangle (2,32)
  (2,31) rectangle (3,32)
  (3,31) rectangle (4,32)
  (10,31) rectangle (11,32)
  (11,31) rectangle (12,32)
  (31,31) rectangle (32,32)
  (4,32) rectangle (5,33)
  (5,32) rectangle (6,33)
  (12,32) rectangle (13,33)
  (13,32) rectangle (14,33)
  (27,32) rectangle (28,33)
  (32,32) rectangle (33,33)
  (1,33) rectangle (2,34)
  (2,33) rectangle (3,34)
  (6,33) rectangle (7,34)
  (7,33) rectangle (8,34)
  (8,33) rectangle (9,34)
  (15,33) rectangle (16,34)
  (20,33) rectangle (21,34)
  (21,33) rectangle (22,34)
  (33,33) rectangle (34,34)
  (0,34) rectangle (1,35)
  (34,34) rectangle (35,35)
  (35,34) rectangle (36,35)
  (36,34) rectangle (37,35)
  (0,35) rectangle (1,36)
  (34,35) rectangle (35,36)
  (35,35) rectangle (36,36)
  (36,35) rectangle (37,36)
  (0,36) rectangle (1,37)
  (34,36) rectangle (35,37)
  (35,36) rectangle (36,37)
  (36,36) rectangle (37,37)
  (37,37) rectangle (38,38)
  (9,38) rectangle (10,39)
  (38,38) rectangle (39,39)
  (1,39) rectangle (2,40)
  (2,39) rectangle (3,40)
  (20,39) rectangle (21,40)
  (21,39) rectangle (22,40)
  (22,39) rectangle (23,40)
  (39,39) rectangle (40,40)
  (43,39) rectangle (44,40)
  (6,40) rectangle (7,41)
  (7,40) rectangle (8,41)
  (8,40) rectangle (9,41)
  (17,40) rectangle (18,41)
  (18,40) rectangle (19,41)
  (19,40) rectangle (20,41)
  (40,40) rectangle (41,41)
  (44,40) rectangle (45,41)
  (1,41) rectangle (2,42)
  (2,41) rectangle (3,42)
  (3,41) rectangle (4,42)
  (20,41) rectangle (21,42)
  (21,41) rectangle (22,42)
  (41,41) rectangle (42,42)
  (45,41) rectangle (46,42)
  (1,42) rectangle (2,43)
  (2,42) rectangle (3,43)
  (3,42) rectangle (4,43)
  (6,42) rectangle (7,43)
  (7,42) rectangle (8,43)
  (8,42) rectangle (9,43)
  (14,42) rectangle (15,43)
  (17,42) rectangle (18,43)
  (18,42) rectangle (19,43)
  (19,42) rectangle (20,43)
  (20,42) rectangle (21,43)
  (21,42) rectangle (22,43)
  (22,42) rectangle (23,43)
  (30,42) rectangle (31,43)
  (33,42) rectangle (34,43)
  (39,42) rectangle (40,43)
  (40,42) rectangle (41,43)
  (41,42) rectangle (42,43)
  (42,42) rectangle (43,43)
  (43,42) rectangle (44,43)
  (44,42) rectangle (45,43)
  (45,42) rectangle (46,43)
  (1,43) rectangle (2,44)
  (2,43) rectangle (3,44)
  (20,43) rectangle (21,44)
  (21,43) rectangle (22,44)
  (22,43) rectangle (23,44)
  (39,43) rectangle (40,44)
  (43,43) rectangle (44,44)
  (6,44) rectangle (7,45)
  (7,44) rectangle (8,45)
  (8,44) rectangle (9,45)
  (17,44) rectangle (18,45)
  (19,44) rectangle (20,45)
  (40,44) rectangle (41,45)
  (44,44) rectangle (45,45)
  (1,45) rectangle (2,46)
  (2,45) rectangle (3,46)
  (3,45) rectangle (4,46)
  (20,45) rectangle (21,46)
  (21,45) rectangle (22,46)
  (41,45) rectangle (42,46)
  (45,45) rectangle (46,46)
  (0,46) rectangle (1,47)
  (46,46) rectangle (47,47)
  (49,46) rectangle (50,47)
  (47,47) rectangle (48,48)
  (0,48) rectangle (1,49)
  (46,48) rectangle (47,49)
  (48,48) rectangle (49,49)
  (0,49) rectangle (1,50)
  (46,49) rectangle (47,50)
  (48,49) rectangle (49,50)
  (49,49) rectangle (50,50)
  (6,50) rectangle (7,51)
  (7,50) rectangle (8,51)
  (8,50) rectangle (9,51)
  (19,50) rectangle (20,51)
  (50,50) rectangle (51,51)
  (51,50) rectangle (52,51)
  (6,51) rectangle (7,52)
  (7,51) rectangle (8,52)
  (8,51) rectangle (9,52)
  (50,51) rectangle (51,52)
  (51,51) rectangle (52,52)
  (4,52) rectangle (5,53)
  (5,52) rectangle (6,53)
  (12,52) rectangle (13,53)
  (13,52) rectangle (14,53)
  (27,52) rectangle (28,53)
  (32,52) rectangle (33,53)
  (52,52) rectangle (53,53)
  (14,53) rectangle (15,54)
  (15,53) rectangle (16,54)
  (16,53) rectangle (17,54)
  (30,53) rectangle (31,54)
  (53,53) rectangle (54,54)
  (1,54) rectangle (2,55)
  (2,54) rectangle (3,55)
  (3,54) rectangle (4,55)
  (10,54) rectangle (11,55)
  (11,54) rectangle (12,55)
  (16,54) rectangle (17,55)
  (31,54) rectangle (32,55)
  (54,54) rectangle (55,55)
  (55,54) rectangle (56,55)
  (1,55) rectangle (2,56)
  (2,55) rectangle (3,56)
  (3,55) rectangle (4,56)
  (10,55) rectangle (11,56)
  (11,55) rectangle (12,56)
  (16,55) rectangle (17,56)
  (31,55) rectangle (32,56)
  (54,55) rectangle (55,56)
  (55,55) rectangle (56,56)
  (1,56) rectangle (2,57)
  (2,56) rectangle (3,57)
  (3,56) rectangle (4,57)
  (6,56) rectangle (7,57)
  (7,56) rectangle (8,57)
  (8,56) rectangle (9,57)
  (14,56) rectangle (15,57)
  (15,56) rectangle (16,57)
  (17,56) rectangle (18,57)
  (18,56) rectangle (19,57)
  (19,56) rectangle (20,57)
  (20,56) rectangle (21,57)
  (21,56) rectangle (22,57)
  (22,56) rectangle (23,57)
  (30,56) rectangle (31,57)
  (39,56) rectangle (40,57)
  (40,56) rectangle (41,57)
  (41,56) rectangle (42,57)
  (43,56) rectangle (44,57)
  (44,56) rectangle (45,57)
  (45,56) rectangle (46,57)
  (56,56) rectangle (57,57)
  (57,56) rectangle (58,57)
  (1,57) rectangle (2,58)
  (2,57) rectangle (3,58)
  (3,57) rectangle (4,58)
  (6,57) rectangle (7,58)
  (7,57) rectangle (8,58)
  (8,57) rectangle (9,58)
  (14,57) rectangle (15,58)
  (15,57) rectangle (16,58)
  (17,57) rectangle (18,58)
  (18,57) rectangle (19,58)
  (19,57) rectangle (20,58)
  (20,57) rectangle (21,58)
  (21,57) rectangle (22,58)
  (22,57) rectangle (23,58)
  (30,57) rectangle (31,58)
  (39,57) rectangle (40,58)
  (41,57) rectangle (42,58)
  (43,57) rectangle (44,58)
  (44,57) rectangle (45,58)
  (45,57) rectangle (46,58)
  (56,57) rectangle (57,58)
  (57,57) rectangle (58,58)
  (1,58) rectangle (2,59)
  (2,58) rectangle (3,59)
  (3,58) rectangle (4,59)
  (20,58) rectangle (21,59)
  (21,58) rectangle (22,59)
  (22,58) rectangle (23,59)
  (39,58) rectangle (40,59)
  (41,58) rectangle (42,59)
  (43,58) rectangle (44,59)
  (45,58) rectangle (46,59)
  (47,58) rectangle (48,59)
  (49,58) rectangle (50,59)
  (58,58) rectangle (59,59)
  (1,59) rectangle (2,60)
  (2,59) rectangle (3,60)
  (3,59) rectangle (4,60)
  (6,59) rectangle (7,60)
  (7,59) rectangle (8,60)
  (8,59) rectangle (9,60)
  (14,59) rectangle (15,60)
  (17,59) rectangle (18,60)
  (18,59) rectangle (19,60)
  (19,59) rectangle (20,60)
  (20,59) rectangle (21,60)
  (21,59) rectangle (22,60)
  (22,59) rectangle (23,60)
  (30,59) rectangle (31,60)
  (33,59) rectangle (34,60)
  (39,59) rectangle (40,60)
  (40,59) rectangle (41,60)
  (41,59) rectangle (42,60)
  (42,59) rectangle (43,60)
  (43,59) rectangle (44,60)
  (44,59) rectangle (45,60)
  (45,59) rectangle (46,60)
  (50,59) rectangle (51,60)
  (51,59) rectangle (52,60)
  (59,59) rectangle (60,60)
  (6,60) rectangle (7,61)
  (7,60) rectangle (8,61)
  (8,60) rectangle (9,61)
  (17,60) rectangle (18,61)
  (18,60) rectangle (19,61)
  (19,60) rectangle (20,61)
  (40,60) rectangle (41,61)
  (44,60) rectangle (45,61)
  (50,60) rectangle (51,61)
  (51,60) rectangle (52,61)
  (60,60) rectangle (61,61)
  (1,61) rectangle (2,62)
  (2,61) rectangle (3,62)
  (3,61) rectangle (4,62)
  (16,61) rectangle (17,62)
  (20,61) rectangle (21,62)
  (21,61) rectangle (22,62)
  (22,61) rectangle (23,62)
  (39,61) rectangle (40,62)
  (43,61) rectangle (44,62)
  (61,61) rectangle (62,62)
  (62,61) rectangle (63,62)
  (1,62) rectangle (2,63)
  (2,62) rectangle (3,63)
  (3,62) rectangle (4,63)
  (16,62) rectangle (17,63)
  (20,62) rectangle (21,63)
  (21,62) rectangle (22,63)
  (22,62) rectangle (23,63)
  (39,62) rectangle (40,63)
  (43,62) rectangle (44,63)
  (61,62) rectangle (62,63)
  (62,62) rectangle (63,63)
  (1,63) rectangle (2,64)
  (2,63) rectangle (3,64)
  (3,63) rectangle (4,64)
  (16,63) rectangle (17,64)
  (20,63) rectangle (21,64)
  (21,63) rectangle (22,64)
  (22,63) rectangle (23,64)
  (41,63) rectangle (42,64)
  (45,63) rectangle (46,64)
  (63,63) rectangle (64,64)
  (0,64) rectangle (1,65)
  (1,64) rectangle (2,65)
  (2,64) rectangle (3,65)
  (3,64) rectangle (4,65)
  (4,64) rectangle (5,65)
  (5,64) rectangle (6,65)
  (9,64) rectangle (10,65)
  (10,64) rectangle (11,65)
  (11,64) rectangle (12,65)
  (12,64) rectangle (13,65)
  (13,64) rectangle (14,65)
  (14,64) rectangle (15,65)
  (15,64) rectangle (16,65)
  (23,64) rectangle (24,65)
  (24,64) rectangle (25,65)
  (25,64) rectangle (26,65)
  (26,64) rectangle (27,65)
  (27,64) rectangle (28,65)
  (28,64) rectangle (29,65)
  (29,64) rectangle (30,65)
  (30,64) rectangle (31,65)
  (31,64) rectangle (32,65)
  (32,64) rectangle (33,65)
  (34,64) rectangle (35,65)
  (35,64) rectangle (36,65)
  (36,64) rectangle (37,65)
  (37,64) rectangle (38,65)
  (38,64) rectangle (39,65)
  (64,64) rectangle (65,65)
  (65,64) rectangle (66,65)
  (0,65) rectangle (1,66)
  (1,65) rectangle (2,66)
  (2,65) rectangle (3,66)
  (3,65) rectangle (4,66)
  (4,65) rectangle (5,66)
  (5,65) rectangle (6,66)
  (9,65) rectangle (10,66)
  (10,65) rectangle (11,66)
  (11,65) rectangle (12,66)
  (12,65) rectangle (13,66)
  (13,65) rectangle (14,66)
  (14,65) rectangle (15,66)
  (15,65) rectangle (16,66)
  (23,65) rectangle (24,66)
  (24,65) rectangle (25,66)
  (25,65) rectangle (26,66)
  (26,65) rectangle (27,66)
  (27,65) rectangle (28,66)
  (28,65) rectangle (29,66)
  (29,65) rectangle (30,66)
  (30,65) rectangle (31,66)
  (31,65) rectangle (32,66)
  (32,65) rectangle (33,66)
  (34,65) rectangle (35,66)
  (35,65) rectangle (36,66)
  (36,65) rectangle (37,66)
  (37,65) rectangle (38,66)
  (38,65) rectangle (39,66)
  (64,65) rectangle (65,66)
  (65,65) rectangle (66,66)
  (0,66) rectangle (1,67)
  (1,66) rectangle (2,67)
  (2,66) rectangle (3,67)
  (3,66) rectangle (4,67)
  (6,66) rectangle (7,67)
  (7,66) rectangle (8,67)
  (8,66) rectangle (9,67)
  (9,66) rectangle (10,67)
  (14,66) rectangle (15,67)
  (15,66) rectangle (16,67)
  (17,66) rectangle (18,67)
  (18,66) rectangle (19,67)
  (19,66) rectangle (20,67)
  (20,66) rectangle (21,67)
  (21,66) rectangle (22,67)
  (22,66) rectangle (23,67)
  (30,66) rectangle (31,67)
  (33,66) rectangle (34,67)
  (38,66) rectangle (39,67)
  (39,66) rectangle (40,67)
  (40,66) rectangle (41,67)
  (41,66) rectangle (42,67)
  (43,66) rectangle (44,67)
  (44,66) rectangle (45,67)
  (45,66) rectangle (46,67)
  (46,66) rectangle (47,67)
  (47,66) rectangle (48,67)
  (48,66) rectangle (49,67)
  (49,66) rectangle (50,67)
  (56,66) rectangle (57,67)
  (57,66) rectangle (58,67)
  (58,66) rectangle (59,67)
  (66,66) rectangle (67,67)
  (67,66) rectangle (68,67)
  (0,67) rectangle (1,68)
  (1,67) rectangle (2,68)
  (2,67) rectangle (3,68)
  (3,67) rectangle (4,68)
  (6,67) rectangle (7,68)
  (7,67) rectangle (8,68)
  (8,67) rectangle (9,68)
  (9,67) rectangle (10,68)
  (14,67) rectangle (15,68)
  (15,67) rectangle (16,68)
  (17,67) rectangle (18,68)
  (18,67) rectangle (19,68)
  (19,67) rectangle (20,68)
  (20,67) rectangle (21,68)
  (21,67) rectangle (22,68)
  (22,67) rectangle (23,68)
  (30,67) rectangle (31,68)
  (33,67) rectangle (34,68)
  (38,67) rectangle (39,68)
  (39,67) rectangle (40,68)
  (40,67) rectangle (41,68)
  (41,67) rectangle (42,68)
  (43,67) rectangle (44,68)
  (44,67) rectangle (45,68)
  (45,67) rectangle (46,68)
  (46,67) rectangle (47,68)
  (47,67) rectangle (48,68)
  (48,67) rectangle (49,68)
  (49,67) rectangle (50,68)
  (56,67) rectangle (57,68)
  (57,67) rectangle (58,68)
  (58,67) rectangle (59,68)
  (66,67) rectangle (67,68)
  (67,67) rectangle (68,68)
  (1,68) rectangle (2,69)
  (2,68) rectangle (3,69)
  (3,68) rectangle (4,69)
  (6,68) rectangle (7,69)
  (7,68) rectangle (8,69)
  (8,68) rectangle (9,69)
  (14,68) rectangle (15,69)
  (15,68) rectangle (16,69)
  (16,68) rectangle (17,69)
  (17,68) rectangle (18,69)
  (18,68) rectangle (19,69)
  (19,68) rectangle (20,69)
  (20,68) rectangle (21,69)
  (21,68) rectangle (22,69)
  (22,68) rectangle (23,69)
  (30,68) rectangle (31,69)
  (39,68) rectangle (40,69)
  (41,68) rectangle (42,69)
  (43,68) rectangle (44,69)
  (45,68) rectangle (46,69)
  (50,68) rectangle (51,69)
  (51,68) rectangle (52,69)
  (53,68) rectangle (54,69)
  (56,68) rectangle (57,69)
  (57,68) rectangle (58,69)
  (60,68) rectangle (61,69)
  (61,68) rectangle (62,69)
  (62,68) rectangle (63,69)
  (63,68) rectangle (64,69)
  (68,68) rectangle (69,69)
  (1,69) rectangle (2,70)
  (2,69) rectangle (3,70)
  (3,69) rectangle (4,70)
  (6,69) rectangle (7,70)
  (7,69) rectangle (8,70)
  (8,69) rectangle (9,70)
  (14,69) rectangle (15,70)
  (17,69) rectangle (18,70)
  (19,69) rectangle (20,70)
  (20,69) rectangle (21,70)
  (21,69) rectangle (22,70)
  (22,69) rectangle (23,70)
  (30,69) rectangle (31,70)
  (33,69) rectangle (34,70)
  (39,69) rectangle (40,70)
  (40,69) rectangle (41,70)
  (41,69) rectangle (42,70)
  (42,69) rectangle (43,70)
  (43,69) rectangle (44,70)
  (44,69) rectangle (45,70)
  (45,69) rectangle (46,70)
  (59,69) rectangle (60,70)
  (69,69) rectangle (70,70)
  (70,70) rectangle (71,71)
  (71,70) rectangle (72,71)
  (70,71) rectangle (71,72)
  (71,71) rectangle (72,72)
  (70,72) rectangle (71,73)
  (72,72) rectangle (73,73)
  (73,73) rectangle (74,74)
  (74,73) rectangle (75,74)
  (75,73) rectangle (76,74)
  (73,74) rectangle (74,75)
  (74,74) rectangle (75,75)
  (75,74) rectangle (76,75)
  (74,75) rectangle (75,76)
  (75,75) rectangle (76,76)
  (70,76) rectangle (71,77)
  (71,76) rectangle (72,77)
  (76,76) rectangle (77,77)
  (77,76) rectangle (78,77)
  (78,76) rectangle (79,77)
  (70,77) rectangle (71,78)
  (71,77) rectangle (72,78)
  (76,77) rectangle (77,78)
  (77,77) rectangle (78,78)
  (78,77) rectangle (79,78)
  (70,78) rectangle (71,79)
  (71,78) rectangle (72,79)
  (76,78) rectangle (77,79)
  (77,78) rectangle (78,79)
  (78,78) rectangle (79,79)
  (73,79) rectangle (74,80)
  (74,79) rectangle (75,80)
  (75,79) rectangle (76,80)
  (79,79) rectangle (80,80)
  (80,79) rectangle (81,80)
  (81,79) rectangle (82,80)
  (82,79) rectangle (83,80)
  (75,80) rectangle (76,81)
  (79,80) rectangle (80,81)
  (80,80) rectangle (81,81)
  (81,80) rectangle (82,81)
  (82,80) rectangle (83,81)
  (73,81) rectangle (74,82)
  (74,81) rectangle (75,82)
  (75,81) rectangle (76,82)
  (79,81) rectangle (80,82)
  (81,81) rectangle (82,82)
  (82,81) rectangle (83,82)
  (73,82) rectangle (74,83)
  (74,82) rectangle (75,83)
  (75,82) rectangle (76,83)
  (79,82) rectangle (80,83)
  (81,82) rectangle (82,83)
  (82,82) rectangle (83,83)
  (70,83) rectangle (71,84)
  (83,83) rectangle (84,84)
  (84,83) rectangle (85,84)
  (71,84) rectangle (72,85)
  (83,84) rectangle (84,85)
  (84,84) rectangle (85,85)
  (70,85) rectangle (71,86)
  (71,85) rectangle (72,86)
  (85,85) rectangle (86,86)
  (86,85) rectangle (87,86)
  (70,86) rectangle (71,87)
  (71,86) rectangle (72,87)
  (85,86) rectangle (86,87)
  (86,86) rectangle (87,87)
  (73,87) rectangle (74,88)
  (74,87) rectangle (75,88)
  (75,87) rectangle (76,88)
  (87,87) rectangle (88,88)
  (88,87) rectangle (89,88)
  (73,88) rectangle (74,89)
  (74,88) rectangle (75,89)
  (75,88) rectangle (76,89)
  (87,88) rectangle (88,89)
  (88,88) rectangle (89,89)
  (74,89) rectangle (75,90)
  (75,89) rectangle (76,90)
  (89,89) rectangle (90,90)
  (90,89) rectangle (91,90)
  (74,90) rectangle (75,91)
  (75,90) rectangle (76,91)
  (89,90) rectangle (90,91)
  (90,90) rectangle (91,91)
  (72,91) rectangle (73,92)
  (83,91) rectangle (84,92)
  (91,91) rectangle (92,92)
  (70,92) rectangle (71,93)
  (71,92) rectangle (72,93)
  (72,92) rectangle (73,93)
  (85,92) rectangle (86,93)
  (86,92) rectangle (87,93)
  (92,92) rectangle (93,93)
  (93,92) rectangle (94,93)
  (70,93) rectangle (71,94)
  (71,93) rectangle (72,94)
  (72,93) rectangle (73,94)
  (85,93) rectangle (86,94)
  (86,93) rectangle (87,94)
  (92,93) rectangle (93,94)
  (93,93) rectangle (94,94)
  (73,94) rectangle (74,95)
  (74,94) rectangle (75,95)
  (75,94) rectangle (76,95)
  (87,94) rectangle (88,95)
  (88,94) rectangle (89,95)
  (89,94) rectangle (90,95)
  (90,94) rectangle (91,95)
  (94,94) rectangle (95,95)
  (73,95) rectangle (74,96)
  (74,95) rectangle (75,96)
  (75,95) rectangle (76,96)
  (87,95) rectangle (88,96)
  (88,95) rectangle (89,96)
  (95,95) rectangle (96,96)
  (73,96) rectangle (74,97)
  (74,96) rectangle (75,97)
  (75,96) rectangle (76,97)
  (79,96) rectangle (80,97)
  (80,96) rectangle (81,97)
  (81,96) rectangle (82,97)
  (82,96) rectangle (83,97)
  (89,96) rectangle (90,97)
  (90,96) rectangle (91,97)
  (96,96) rectangle (97,97)
  (70,97) rectangle (71,98)
  (71,97) rectangle (72,98)
  (72,97) rectangle (73,98)
  (76,97) rectangle (77,98)
  (77,97) rectangle (78,98)
  (78,97) rectangle (79,98)
  (97,97) rectangle (98,98)
  (98,97) rectangle (99,98)
  (70,98) rectangle (71,99)
  (71,98) rectangle (72,99)
  (72,98) rectangle (73,99)
  (76,98) rectangle (77,99)
  (77,98) rectangle (78,99)
  (78,98) rectangle (79,99)
  (97,98) rectangle (98,99)
  (98,98) rectangle (99,99)
  (70,99) rectangle (71,100)
  (71,99) rectangle (72,100)
  (72,99) rectangle (73,100)
  (85,99) rectangle (86,100)
  (86,99) rectangle (87,100)
  (99,99) rectangle (100,100)
  (73,100) rectangle (74,101)
  (74,100) rectangle (75,101)
  (75,100) rectangle (76,101)
  (87,100) rectangle (88,101)
  (88,100) rectangle (89,101)
  (94,100) rectangle (95,101)
  (95,100) rectangle (96,101)
  (100,100) rectangle (101,101)
  (70,101) rectangle (71,102)
  (71,101) rectangle (72,102)
  (72,101) rectangle (73,102)
  (73,101) rectangle (74,102)
  (74,101) rectangle (75,102)
  (75,101) rectangle (76,102)
  (76,101) rectangle (77,102)
  (77,101) rectangle (78,102)
  (78,101) rectangle (79,102)
  (79,101) rectangle (80,102)
  (80,101) rectangle (81,102)
  (81,101) rectangle (82,102)
  (82,101) rectangle (83,102)
  (83,101) rectangle (84,102)
  (84,101) rectangle (85,102)
  (85,101) rectangle (86,102)
  (86,101) rectangle (87,102)
  (89,101) rectangle (90,102)
  (90,101) rectangle (91,102)
  (91,101) rectangle (92,102)
  (96,101) rectangle (97,102)
  (97,101) rectangle (98,102)
  (98,101) rectangle (99,102)
  (99,101) rectangle (100,102)
  (101,101) rectangle (102,102)
  (102,102) rectangle (103,103)
  (103,102) rectangle (104,103)
  (102,103) rectangle (103,104)
  (103,103) rectangle (104,104)
  (102,104) rectangle (103,105)
  (103,104) rectangle (104,105)
  (104,104) rectangle (105,105)
  (102,105) rectangle (103,106)
  (103,105) rectangle (104,106)
  (104,105) rectangle (105,106)
  (105,105) rectangle (106,106)
  (106,106) rectangle (107,107)
  (107,106) rectangle (108,107)
  (108,106) rectangle (109,107)
  (106,107) rectangle (107,108)
  (107,107) rectangle (108,108)
  (108,107) rectangle (109,108)
  (106,108) rectangle (107,109)
  (107,108) rectangle (108,109)
  (108,108) rectangle (109,109)
;
\draw[DEBlockSeparator,line width=0.5pt] (70,0) -- (70,109);
\draw[DEBlockSeparator,line width=0.5pt] (0,70) -- (109,70);
\draw[DEBlockSeparator,line width=0.5pt] (102,0) -- (102,109);
\draw[DEBlockSeparator,line width=0.5pt] (0,102) -- (109,102);
\draw[DEBlockSeparator,line width=0.5pt] (106,0) -- (106,109);
\draw[DEBlockSeparator,line width=0.5pt] (0,106) -- (109,106);
\draw[black,line width=0.4pt] (0,0) rectangle (109,109);
\draw[line width=0.4pt] (0.5,109) -- ([yshift=-3pt]0.5,109);
\node[anchor=north,inner sep=0pt,yshift=-6pt] at (0.5,109) {1};
\draw[line width=0.4pt] (0,0.5) -- ([xshift=-3pt]0,0.5);
\node[anchor=east,inner sep=0pt,xshift=-6pt] at (0,0.5) {1};
\draw[line width=0.4pt] (49.5,109) -- ([yshift=-3pt]49.5,109);
\node[anchor=north,inner sep=0pt,yshift=-6pt] at (49.5,109) {50};
\draw[line width=0.4pt] (0,49.5) -- ([xshift=-3pt]0,49.5);
\node[anchor=east,inner sep=0pt,xshift=-6pt] at (0,49.5) {50};
\draw[line width=0.4pt] (108.5,109) -- ([yshift=-3pt]108.5,109);
\node[anchor=north,inner sep=0pt,yshift=-6pt] at (108.5,109) {109};
\draw[line width=0.4pt] (0,108.5) -- ([xshift=-3pt]0,108.5);
\node[anchor=east,inner sep=0pt,xshift=-6pt] at (0,108.5) {109};
\node[anchor=north,inner sep=0pt,yshift=-22pt] at (54.5,109) {Master integral number};
\node[rotate=90,anchor=south,inner sep=0pt] at ([xshift=-29pt]0,54.5) {Master integral number};
\end{tikzpicture}
\endgroup

%% file: Chapters/DimensionalRecurrence.tex
\section{Dimensional recurrence relations}
\label{sec:DimShift}

The master integrals depend on the dimension $d=4-2\epsilon$ of space-time only through $\epsilon$, and integrals in the dimensions $d$ and $d+2$ are related by dimensional recurrence relations~\cite{Tarasov:1996br,Baikov:1996iu,Lee:2009dh}.
We use them in two ways.
First, they provide a non-trivial check of the inclusive master integrals.
Second, we show how to determine the relation between the dimensions from the differential equations alone up to a few coefficients independent of $x$, without any additional integral reduction.
\subsection{Baikov representation and the dimension shift}
\label{sec:DimShift_Baikov}

A change of the dimension changes the measure of the integration, and it is instructive to see how, for a simple example.
In spherical coordinates the measure of the angular integration over the direction of a vector in $d-1$ spatial dimensions is
\beq
\mathrm{d}\Omega_{d-1}=(\sin\theta)^{d-3}\,\mathrm{d}\theta\;\mathrm{d}\Omega_{d-2}\,,
\eeq
so that the dimension enters through a power of the sine of each angle, and a shift $d\to d+2$ multiplies the integrand by $\sin^2\theta$, which is the Gram determinant of the two vectors that span the angle up to a factor.
This is how the dimension enters the phase-space parametrizations of refs.~\cite{Gehrmann-DeRidder:2003pne,Anastasiou:2013srw}, where the integrals are expressed through angular variables.
The Baikov representation~\cite{Baikov:1996iu,Frellesvig:2017aai} does the same for all angles at once, with the scalar products of the momenta as integration variables.
The dimension then appears only in the exponent of a single polynomial, which is the Gram determinant of all momenta.

The integrals of the Higgs-differential case are integrals over the momenta $p_3$, $p_4$, $\ell$ and $\ell'$, with the cut propagators of eq.~\eqref{eq:Integrand_cuts_diff} in the integrand, in the presence of the external momenta $p_1$ and $p_2$.
Denoting the four integration momenta by $k_i$, the Baikov representation of the measure is
\beq\label{eq:DS_baikov}
\prod_{i=1}^{4}\mathrm{d}^dk_i=\mathcal{N}_d\;G(p_1,p_2)^{\frac{3-d}{2}}\;\prod_{i\leq j}\mathrm{d}(k_i\!\cdot k_j)\prod_{i,a}\mathrm{d}(k_i\!\cdot p_a)\;G(k_1,\dots,k_4,p_1,p_2)^{\frac{d-7}{2}}\,,
\eeq
where $G$ is the Gram determinant of the momenta in its argument, and $\mathcal{N}_d$ is a product of powers of $\pi$ and of $\Gamma$ functions of $d$.
There are $18$ integration variables, which are the scalar products of the integration momenta with each other and with the external momenta.
Every propagator, linear or quadratic, and every cut propagator is a linear function of them, and the integral families of section~\ref{sec:Setup_masters} contain exactly these $18$ propagators and irreducible scalar products.
The expanded integrals have the same representation as the unexpanded ones, because the expansion only changes the functions of the scalar products.

Going from $d$ to $d+2$ changes only the exponents in eq.~\eqref{eq:DS_baikov}, by $-1$ for $G(p_1,p_2)$ and by $+1$ for the large Gram determinant, and the ratio $\mathcal{N}_{d+2}/\mathcal{N}_d$ is a rational function of $d$, up to powers of $\pi$ that we absorb into the normalization of the master integrals.
For an integrand $\mathcal{J}$ we therefore have
\beq\label{eq:DS_shift}
I_{d+2}[\mathcal{J}]=\frac{\mathcal{N}_{d+2}}{\mathcal{N}_d}\,\frac{1}{G(p_1,p_2)}\;I_{d}\Big[G(p_3,p_4,\ell,\ell',p_1,p_2)\,\mathcal{J}\Big]\,,
\eeq
with $I_d$ defined as in eq.~\eqref{eq:PS_IJ}, but for general $d$, and with $G(p_1,p_2)=-s^2/4$.
The Gram determinant is a polynomial in the scalar products, hence in the propagators and irreducible scalar products of the family, and the right-hand side of eq.~\eqref{eq:DS_shift} is a sum of integrals of the same family, with numerators, in the dimension $d$.
Furthermore, it is homogeneous in the soft rescaling. 

The integrals on the right-hand side of eq.~\eqref{eq:DS_shift} are reduced to the master integrals in dimension $d$ with the IBP identities of section~\ref{sec:Setup_masters}.
Applied to each master integral, this gives the matrix $\Sigma$ that shifts the dimension from $4-2\epsilon$ to $6-2\epsilon$,
\beq\label{eq:DS_Sigma}
\vec{\mathcal{M}}^{\text{diff}}_{d=6-2\epsilon}(x,\epsilon)=\Sigma^{\text{diff}}(x,\epsilon)\,\vec{\mathcal{M}}^{\text{diff}}_{d=4-2\epsilon}(x,\epsilon)\,,
\eeq
in units $s=w_1=w_2=1$, where both sides contain the same master integrals, defined by the same integrands in the two dimensions.
The entries of $\Sigma$ are rational functions of $x$ and $\epsilon$.
For the $109$ Higgs-differential master integrals, it is a matrix of that size.

Eq.~\eqref{eq:DS_Sigma} and the differential equation, eq.~\eqref{eq:DE_system}, are compatible only if $\Sigma$ satisfies a differential equation of its own, which we derive in the next subsection.
Since $\Sigma$ is computed from the reduction of the integrals with the Gram determinant, independently of the derivation of the differential equations, this is a check of the matrix $A$ and of the reduction.

\subsection{The dimension shift from the differential equations}
\label{sec:DimShift_DE}

The master integrals in $d=6-2\epsilon$ are the master integrals in $d=4-2\epsilon^\prime$ with
\beq
\epsilon^\prime=\epsilon-1\,.
\eeq
Since the reduction depends on the dimension only through $\epsilon$, they therefore satisfy the differential equation of eq.~\eqref{eq:DE_system} with $\epsilon$ replaced by $\epsilon-1$,
\beq
\frac{\mathrm{d}}{\mathrm{d}x}\,\vec{\mathcal{M}}^{\text{diff}}_{d=6-2\epsilon}=A(x,\epsilon-1)\,\vec{\mathcal{M}}^{\text{diff}}_{d=6-2\epsilon}\,.
\eeq
No new reduction is needed for this equation.
We insert eq.~\eqref{eq:DS_Sigma}, differentiate with respect to $x$, and use the differential equations on both sides.
The master integrals are linearly independent over the rational functions, and the coefficient of each of them must vanish.
This gives a differential equation for the shift matrix,
\beq\label{eq:DS_DE}
\frac{\mathrm{d}}{\mathrm{d}x}\,\Sigma^{\text{diff}}(x,\epsilon)=A(x,\epsilon-1)\,\Sigma^{\text{diff}}(x,\epsilon)-\Sigma^{\text{diff}}(x,\epsilon)\,A(x,\epsilon)\,.
\eeq
If $\Sigma$ from the reduction of the Gram determinant does not satisfy eq.~\eqref{eq:DS_DE}, then either the reduction or the differential equation is wrong.

The same equation can instead be used to derive $\Sigma$.
It is linear and homogeneous in $\Sigma$.
We use that $\Sigma$ is rational in $x$ with poles only at the singular points $x=0$ and $x=1$ of the differential equation, because it is built from reductions, and that the order of the poles is bounded by the degree of the polynomial of eq.~\eqref{eq:DS_shift}.
With an ansatz for $\Sigma$ of this form, eq.~\eqref{eq:DS_DE} becomes a system of linear equations for its coefficients, which we solve exactly over the field of rational functions in $\epsilon$.

The equation is particularly simple in the canonical basis of eq.~\eqref{eq:DE_canonical}.
The basis transformation $T$ used in section~\ref{sec:DE_system} depends on the dimension only through $\epsilon$.
The canonical masters in $d=4-2\epsilon$ are therefore
\beq
\vec{\mathcal{M}}^{\text{diff}}_{c}=T(x,\epsilon)^{-1}\,\vec{\mathcal{M}}^{\text{diff}}_{d=4-2\epsilon}\,,
\eeq
and the same transformation with $\epsilon\to\epsilon-1$ turns the masters in $d=6-2\epsilon$ into
\beq
\vec{\mathcal{M}}_{c}^{\text{diff},\prime}=T(x,\epsilon-1)^{-1}\,\vec{\mathcal{M}}^{\text{diff}}_{d=6-2\epsilon}\,.
\eeq
These satisfy the canonical equation with $\epsilon$ replaced by $\epsilon-1$, but they are not canonical in the sense of an $\epsilon$-expansion around $d=6$.
The shift matrix between the two sets, $\vec{\mathcal{M}}_{c}^{\,\prime}=\Sigma_c\,\vec{\mathcal{M}}_{c}$, is therefore related to $\Sigma$ by
\beq
\Sigma^{\text{diff}}_c(x,\epsilon)=T(x,\epsilon-1)^{-1}\,\Sigma^{\text{diff}}(x,\epsilon)\,T(x,\epsilon)\,,
\eeq
and it satisfies
\beq\label{eq:DS_DE_canonical}
\frac{\mathrm{d}}{\mathrm{d}x}\,\Sigma^{\text{diff}}_c=(\epsilon-1)\left(\frac{A_0}{x}+\frac{A_1}{1-x}\right)\Sigma^{\text{diff}}_c-\epsilon\,\Sigma_c^{\text{diff}}\left(\frac{A_0}{x}+\frac{A_1}{1-x}\right)\,,
\eeq
with matrices $A_0$ and $A_1$ with constant entries that do not depend on $\epsilon$.
Note that the solution to the above differential equation depends on unknown boundary constants that cannot be inferred from the differential equation alone. 
For our system, eq.~\eqref{eq:DS_DE_canonical} leaves twelve coefficients undetermined.
These coefficients are independent of $x$ but may depend on $\epsilon$.

The method replaces the reduction of integrals with the Gram determinant, which has a high rank of numerators and is the expensive step of the Baikov-based derivation, by linear algebra on matrices that we already have.
It also does not rely on the Baikov representation, and applies to every family of integrals that obeys a differential equation in a variable and whose reduction depends on the dimension only through $\epsilon$.
The relation between dimension shifts and differential equations in the Baikov representation was discussed in ref.~\cite{Bosma:2017hrk}, where differential equations are derived without dimension-shift identities, which are expensive to generate, and the derivation from dimension-shift identities is given as an alternative.
Our construction goes in the opposite direction, and obtains the dimension shift from the differential equations.
The remaining unknown constants however have to be fixed by other methods. Here, we achieve this in the following way.
As shown in section~\ref{sec:DE_xIBP}, the inclusive canonical master integrals can be expressed as linear combinations of moments of the differential canonical masters with kernels $1/x$ and $1/(1-x)$.
We use this definition, the computation of the matrix $\Sigma_c^{\text{diff}}$ and the phase-space IBPs described in section~\ref{sec:DE_xIBP} to create the dimensional recurrence relations among inclusive, canonical soft master integrals. 
In addition, we compute the dimensional recurrence relations among these integrals explicitly using IBP relations as described in this section above. 
We compare the results and find agreement after constraining the remaining unknown constants in $\Sigma_c^{\text{diff}}$. 
We attach the matrix relating the inclusive soft master integrals computed around $d=6-2\epsilon$ and $d=4-2\epsilon$ together with the arXiv submission of this article in an electronically readable file.

%% file: Chapters/PhaseSpaceIntegralsAMFlow.tex
\section{The auxiliary mass flow method for soft master integrals}
\label{sec:AMFlow}

Computing a Feynman integral using the method of auxiliary mass flow (\textsc{AMFlow}~\cite{Liu:2022chg,Liu:2022mfb}) involves three steps.
First, an auxiliary mass $\eta$ is introduced into selected propagators, which renders the integrals functions of $\eta$.
Their derivatives with respect to $\eta$ are reduced via IBP identities to master integrals again.
This yields a closed system of differential equations in $\eta$.
Second, the boundary conditions are computed in the large $|\eta|$ regions, where the integrals drastically simplify. They follow from a large-mass expansion in terms of a few simple integrals.
Then the differential equations are solved numerically with series expansions from large $|\eta|$ back to $\eta\to0$, where the original integrals are recovered with very high numerical precision.
Third, the dependence on $\epsilon$ is reconstructed from the numerical values, and the rational coefficients of the Laurent expansion are determined in a basis of transcendental constants (here multiple zeta values) with the PSLQ algorithm~\cite{Ferguson:1999pslq}, which finds integer relations among real numbers.

\textsc{AMFlow} was introduced for quadratic propagators in ref.~\cite{Liu:2017jxz}, extended to integrals that include phase-space integrations in ref.~\cite{Liu:2020kpc}, and applied to collider processes in ref.~\cite{Liu:2021wks}.
The formulation for integrals with linear propagators was developed in ref.~\cite{Liu:2022tji}. We refer to this formulation as the \emph{linear-quadratic} mode. For our purposes, however, that generic linear-propagator setup is not optimal because mapping the problem back to a purely quadratic one largely restores the original complexity. We therefore use a streamlined variant tailored to eikonal denominators, in which the auxiliary mass is introduced directly into the linear propagators.
We refer to this new variant as the \emph{eikonal} mode.

\subsection{Phase-space integrals}
\label{sec:AMFlow_PS}

We first consider soft master integrals without loops (i.e. only phase-space integration). 
As an example, we take the soft RR integral associated with $X_{18}$ of ref.~\cite{Anastasiou:2012kq},
\beq\label{eq:AMFlow_RR}
M_{18}=\frac{1}{\Phi_{H+2}^S}\int\mathrm{d}\Phi^S_{H+2}\,
\frac{1}{s_{13}s_{24}s_{34}}\,,
\eeq
where $s_{ij}=2p_i\!\cdot p_j$ and the emitted momenta $p_3,p_4$ are outgoing.
The signs of $s_{13}$ and $s_{24}$ therefore differ from those in ref.~\cite{Anastasiou:2012kq}, but this factor cancels in their product.
Working in reverse unitarity, the integral contains the three cut propagators defining the soft phase space and the three uncut propagators displayed in eq.~\eqref{eq:AMFlow_RR}.
We leave the cut propagators unchanged and first deform the eikonal propagator $s_{13}$ by inserting $\eta$,
\beq\label{eq:AMFlow_RR_first}
M_{18}(\eta)=\frac{1}{\Phi_{H+2}^S}\int\mathrm{d}\Phi^S_{H+2}\,
\frac{1}{(s_{13}-\eta)s_{24}s_{34}}\,.
\eeq
Differentiating with respect to $\eta$ and reducing with IBP identities gives the auxiliary-mass differential equations in $\eta$.
The original integral is recovered at $\eta=0$.

In this case, the boundary conditions are particularly simple.
The momenta in the phase space are constrained by their delta functions and thus cannot become large, so every invariant in an uncut propagator is bounded by the available energy. That is, there is only one region to consider for large $|\eta|$. The deformed propagator can therefore be expanded in a geometric series,
\beq\label{eq:AMFlow_RR_boundary}
\begin{split}
M_{18}(\eta)
&=-\frac{1}{\eta\,\Phi_{H+2}^S}\int\mathrm{d}\Phi^S_{H+2}\,
\frac{1}{s_{24}s_{34}}\left(1+\frac{s_{13}}{\eta}+\ldots\right)\\
&=-\frac{1}{\eta\,\Phi_{H+2}^S}\int\mathrm{d}\Phi^S_{H+2}\,
\frac{1}{s_{24}s_{34}}+\mathcal{O}(\eta^{-2})\,.
\end{split}
\eeq

\begin{figure}[tbp]
\centering
\input{Diagrams/AMFlow_RR_recursion.tex}
\caption{Propagator-mode recursion for the RR integral in eq.~\eqref{eq:AMFlow_RR_first}.
The incoming legs $p_1,p_2$ are explicit, and the dashed line cuts $p_3$, $p_4$ and the Higgs $H$.
The red and blue double lines carry the hard $p_1$ and $p_2$ directions respectively.
Their internal segments are eikonal propagators.
The black double line denotes the Higgs, and black single lines are normal massless propagators.
The orange circle marks the deformation of $s_{13}\to s_{13}-\eta$.
The arrows indicate its large-mass contraction and the subsequent IBP reduction to $\Phi_{H+2}^S$.
Scalar prefactors and numerator insertions are suppressed.}
\label{fig:AMFlow_RR_recursion}
\end{figure}
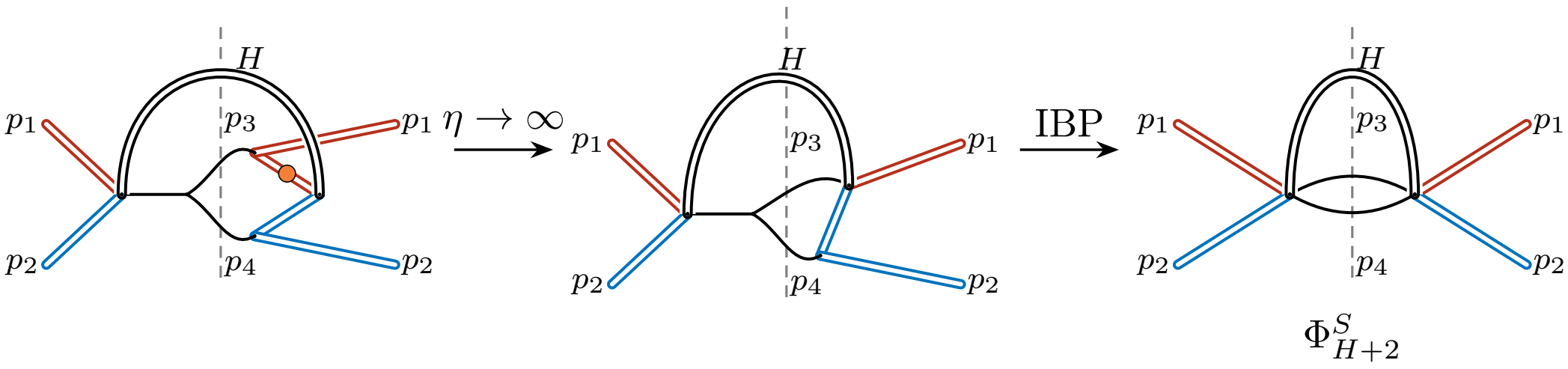

The boundary integrals have one fewer uncut denominator and are reducible by IBP identities.
For this example, the integrals with the remaining denominators $s_{24}$ and $s_{34}$ already reduce to the known soft phase-space volume in eq.~\eqref{eq:phase_volumn}, so a single flow suffices, as shown in fig.~\ref{fig:AMFlow_RR_recursion}.
In general, if irreducible boundary integrals remain, we repeat the procedure by deforming another linear propagator with an auxiliary mass.
This one-propagator-at-a-time construction closely follows \emph{propagator mode}~\cite{Liu:2022chg} and simplifies intermediate IBP reductions.
Additionally, polynomial numerators generated by the expansion give moments of this same phase space and are also reducible by IBP identities.
Returning to the example, we solve the differential equations starting from this boundary back to $\eta=0$ to obtain $M_{18}$.
Only the independent boundary coefficients have to be supplied explicitly.
The differential equations fix the remaining terms of each large-mass expansion.

This integral is known exactly in $\epsilon$, which provides a test of the numerical procedure~\cite{Duhr:2022cob}; for unit scales, it reads:
\beq\label{eq:AMFlow_RR_exact}
\begin{split}
M_{18}={}&-\frac{6(1-2\epsilon)(3-4\epsilon)(1-4\epsilon)
\Gamma(1-2\epsilon)^2}{\epsilon^3\Gamma(1-\epsilon)\Gamma(1-3\epsilon)}\\
&\times{}_3F_2\!\left(-\epsilon,-\epsilon,-\epsilon;
1-\epsilon,-3\epsilon;1\right)\,,
\end{split}
\eeq
with Laurent expansion:
\beq\label{eq:AMFlow_RR_expanded}
M_{18}=-\frac{18}{\epsilon^3}+\frac{132}{\epsilon^2}+\frac{1}{\epsilon}\left(2\pi^2-288\right)+\left(192-\frac{44\pi^2}{3}+60\zeta_3\right)+\mathcal{O}(\epsilon).
\eeq
We explicitly reproduced the latter analytic result using eikonal mode to compute the coefficients of the Laurent expansion numerically to 100-digit precision, subsequently reconstructing their analytic expressions in terms of zeta values using PSLQ.

\FloatBarrier
\subsection{Loop integrals}
\label{sec:AMFlow_loops}

Now, we add one virtual loop to the phase-space integration, yielding a double-real single-virtual (RRV) soft integral.
We use the example of the pentagon master $M^S_{13}$ of ref.~\cite{Anastasiou:2015yha}. We separate the loop sub-integral from the full object (on which we apply the flow) as follows. The nominal loop sub-integral is:
\beq\label{eq:AMFlow_pentagon}
\mathcal{I}_1=
\int\frac{\mathrm{d}^d\ell}{\imath\pi^{d/2}}\,
\frac{1}{\ell^2(\ell+p_3)^2(\ell-p_4)^2
[2p_2\!\cdot(\ell-p_4)][-2p_1\!\cdot(\ell+p_3)]}\,.
\eeq
All five denominators above carry the nominal $+\imath0$ prescription, which we suppress. Then, we define
\beq\label{eq:AMFlow_RRV}
F_{\mathrm{RRV}}(\eta)=\frac{1}{\Phi_{H+2}^S}\int\mathrm{d}\Phi^S_{H+2}\,
\frac{\widetilde{\mathcal{I}}_1(\eta;p_3,p_4)}{s_{23}s_{14}}\,,
\eeq
where $\widetilde{\mathcal{I}}_1(\eta;p_3,p_4)$ is the $\eta$-deformation of $\mathcal{I}_1$; the latter is recovered by setting $\eta=0$ in the former. 

We deform both loop-dependent eikonal denominators,
\beq\label{eq:AMFlow_RRV_deformed}
\widetilde{\mathcal{I}}_1(\eta)=
\int\frac{\mathrm{d}^d\ell}{\imath\pi^{d/2}}\,
\frac{1}{\ell^2(\ell+p_3)^2(\ell-p_4)^2
[2p_2\!\cdot(\ell-p_4)-\eta][-2p_1\!\cdot(\ell+p_3)-\eta]}\,.
\eeq
The phase-space-only denominators $s_{23}$ and $s_{14}$ are not deformed at this step.
We call this simultaneous deformation of the eikonal denominators of virtual loop(s) \emph{eikonal mode}.
Unlike the RR example, deforming the two linear denominators at once is helpful as it simplifies the large-mass region analysis. Additionally, leaving the quadratic propagators massless allows for a simpler IBP reduction and differential equations in $\eta$.

We use reverse unitarity~\cite{Anastasiou:2002yz} to map the phase-space integrals onto loop integrals with cut propagators, enabling us to construct differential equations in \(\eta\) using IBP reduction. 
For the boundary region analysis, we examine the loop sub-integral at fixed $p_3,p_4$.
These two momenta remain bounded, but $\ell$ is unrestricted.
At fixed external scales, the non-vanishing homogeneous regions of this deformation are:
\beq\label{eq:AMFlow_regions}
\begin{aligned}
\mathrm{R}_1:&\quad (\ell^+,\ell^-,\ell_\perp)\sim(1,1,1)\,,\\
\mathrm{R}_2:&\quad (\ell^+,\ell^-,\ell_\perp)\sim(\eta,\eta,\eta)\,.
\end{aligned}
\eeq
Here the scaling is expressed in units of $s_{12}=1$.
Note these are regions of the large auxiliary-mass limit, not to be confused with the regions of the original threshold expansion.
Mixed scalings give scaleless transverse integrations for this deformation. We have confirmed this region analysis using \texttt{asy2.m}~\cite{Pak:2010pt,Jantzen:2012mw}.

In region $\mathrm{R}_1$, both eikonal denominators are expanded, leaving only a massless triangle.
Retaining the quadratic loop propagators, we next deform $s_{14}\to s_{14}-\eta$ in propagator mode.
IBP reduction of its large-mass boundary eliminates the remaining phase-space eikonal denominator and gives a quadratic self-energy with propagators $\ell^2$ and $(\ell-p_3-p_4)^2$, still integrated over phase space.
Lastly, we deform $\ell^2\to\ell^2-\eta$; the only surviving region $\ell\sim\sqrt{\eta}$ gives a single-mass vacuum integral times $\Phi_{H+2}^S$, both known analytically.
In general, one can combine the auxiliary-mass recursion and the trick of transforming an $n$-loop vacuum integral into a $(n-1)$-loop propagator-type integral to evaluate any quadratic loop integral~\cite{Liu:2022mfb}, including the vacuum integrals.

In region $\mathrm{R}_2$, we expand the bounded momenta out of the loop propagators.
The leading term factorizes,
\beq\label{eq:AMFlow_RRV_hard}
F_{\mathrm{RRV}}^{\mathrm{R}_2}(\eta)
=C_3(\eta)\,\frac{1}{\Phi_{H+2}^S}\int\mathrm{d}\Phi^S_{H+2}\,
\frac{1}{s_{23}s_{14}}+\ldots\,,
\eeq
with
\beq\label{eq:AMFlow_cusp_family}
C_a(\eta)=\int\frac{\mathrm{d}^d\ell}{\imath\pi^{d/2}}\,
\frac{1}{(\ell^2)^a[2p_2\!\cdot\ell-\eta][-2p_1\!\cdot\ell-\eta]}\,.
\eeq 
IBP identities reduce this one-loop family to an analytic eikonal master.
For positive real $\eta$, on the specified sheet, it can be written as
\beq\label{eq:AMFlow_cusp}
C_1(\eta)=-\frac{\Gamma(1-\epsilon)\Gamma(1+\epsilon)^2}{\epsilon^2}
\,\eta^{-2\epsilon}(-s_{12}-\imath0)^{-1+\epsilon}\,.
\eeq
The factor $\eta^{-2\epsilon}$ follows from the shifts $-\eta$ in both linear denominators.
For complex $\eta$, this expression is analytically continued along the flow contour.
Alternatively, instead of finding an analytic expression for the boundary eikonal integrals, one can use the native linear-quadratic mode~\cite{Liu:2022tji} to evaluate them, as they are still simpler than the original eikonal integral.  
Such eikonal integrals also appear in calculations of the cusp anomalous dimension~\cite{Grozin:2014hna}, for example.
The remaining phase-space integral in eq.~\eqref{eq:AMFlow_RRV_hard} is an RR integral and is evaluated as in section~\ref{sec:AMFlow_PS}.

\begin{figure}[tbp]
\centering
\input{Diagrams/AMFlow_RRV_recursion.tex}
\caption{Auxiliary-mass recursion for the phase-space integrated RRV pentagon in eq.~\eqref{eq:AMFlow_RRV}, with the line conventions of fig.~\ref{fig:AMFlow_RR_recursion}.
In region $\mathrm{R}_1$, two propagator-mode flows with intervening IBP reduction give a single-mass vacuum factor times $\Phi_{H+2}^S$.
In region $\mathrm{R}_2$, the loop factors directly into an analytic eikonal integral times an RR integral.  
}
\label{fig:AMFlow_RRV_recursion}
\end{figure}
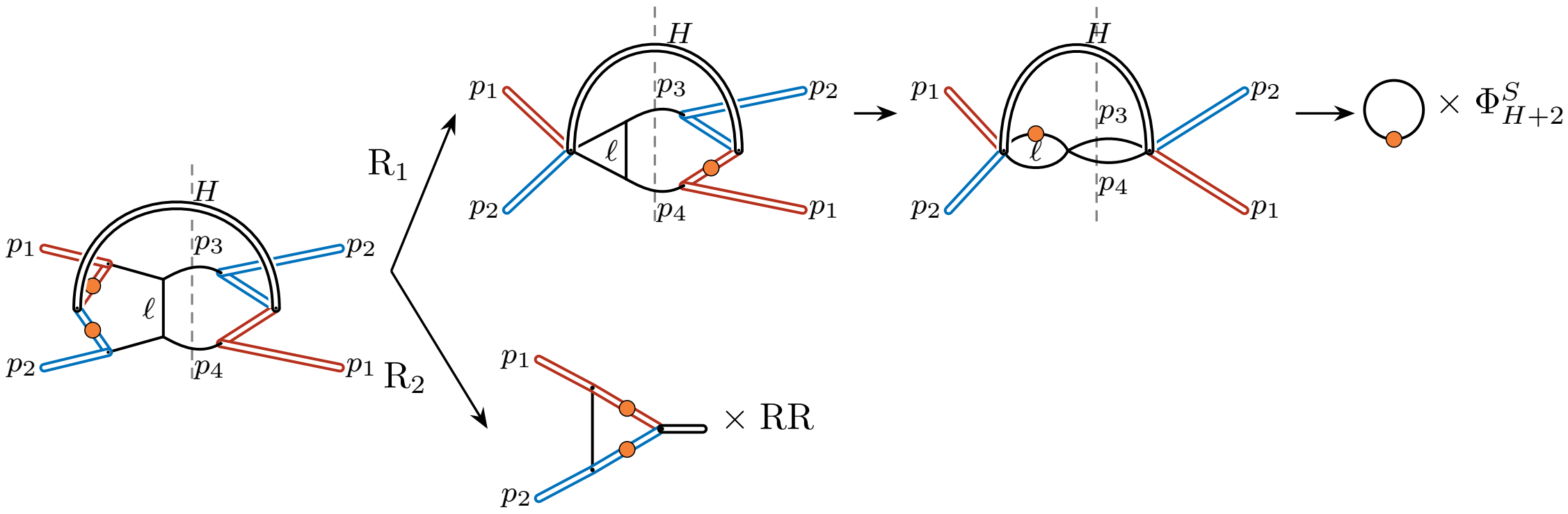

Figure~\ref{fig:AMFlow_RRV_recursion} shows this region analysis and recursion for the full cut integral.

Both regions therefore supply boundary data for this RRV system. We solve the differential equations along contours in the complex-$\eta$ plane, avoiding singularities and approaching $\eta=0$ on the sheet fixed by the prescription.
This procedure yields the target integral $F_{\mathrm{RRV}}(0)$.
To compare with the actual master quoted in ref.~\cite{Anastasiou:2015yha}, we use
\beq\label{eq:AMFlow_RRV_normalization}
M_{13}^S=\frac{\operatorname{Re}F_{\mathrm{RRV}}(0)}{c_\Gamma\cos(\pi\epsilon)}\,,
\qquad c_\Gamma=\frac{\Gamma(1+\epsilon)\Gamma(1-\epsilon)^2}{\Gamma(1-2\epsilon)}\,.
\eeq
Note we compute only the real parts of the master integrals, since these are the quantities that actually enter the cross section.
We evaluate $M^S_{13}$ numerically with a precision of 100 digits and subsequently reconstruct its analytic value using PSLQ to obtain 
\beq\label{eq:AMFlow_RRV_result}
\begin{aligned}
M_{13}^{S}={}&-\frac{50}{\epsilon^5}
+\frac{374}{3\epsilon^4}
+\frac{1}{\epsilon^3}\left(\frac{4502}{3}+458\zeta_2\right)\\
&+\frac{1}{\epsilon^2}\left(-8022-\frac{3866}{3}\zeta_2+3256\zeta_3\right)
+\mathcal{O}(\epsilon^{-1})\,.
\end{aligned}
\eeq
This is in agreement with ref.~\cite{Anastasiou:2015yha}.

\FloatBarrier
\subsection{\texorpdfstring{RRV$\times$V}{RRV×V} integrals}
\label{sec:AMFlow_RRVxV}

Using the eikonal mode, we can now evaluate the RRV$\times$V master integrals by applying the flow successively to the two sides of the cut.
As an example, consider the thirteen-propagator topology formed by a one-loop pentagon and a complex-conjugate one-loop box, with an additional propagator carrying the sum of the emitted momenta,
\beq\label{eq:AMFlow_RRVxV}
\mathcal{M}_{\mathrm{ex}}=
\frac{e^{2\gamma_E\epsilon}}{\Phi_{H+2}^S}\int\mathrm{d}\Phi^S_{H+2}\,
\frac{\mathcal{L}(p_3,p_4)\,\mathcal{R}(p_3,p_4)^*}{s_{34}}\,,
\eeq
where $s_{34}=(p_3+p_4)^2$ and
\beq\label{eq:AMFlow_RRVxV_loops}
\begin{aligned}
\mathcal{L}&=\int\frac{\mathrm{d}^d\ell_L}{\imath\pi^{d/2}}\,
\frac{1}{(\ell_L-p_4)^2(\ell_L-p_3-p_4)^2
[-2p_1\!\cdot\ell_L][-2p_1\!\cdot(\ell_L-p_4)][2p_2\!\cdot(\ell_L-p_3-p_4)]}\,,\\
\mathcal{R}&=\int\frac{\mathrm{d}^d\ell_R}{\imath\pi^{d/2}}\,
\frac{1}{\ell_R^2(\ell_R-p_3-p_4)^2[-2p_1\!\cdot \ell_R][2p_2\!\cdot(\ell_R-p_3-p_4)]}\,.
\end{aligned}
\eeq
The denominators of $\mathcal{L}$ and $\mathcal{R}$ carry the $+\imath0$ prescription before conjugation.

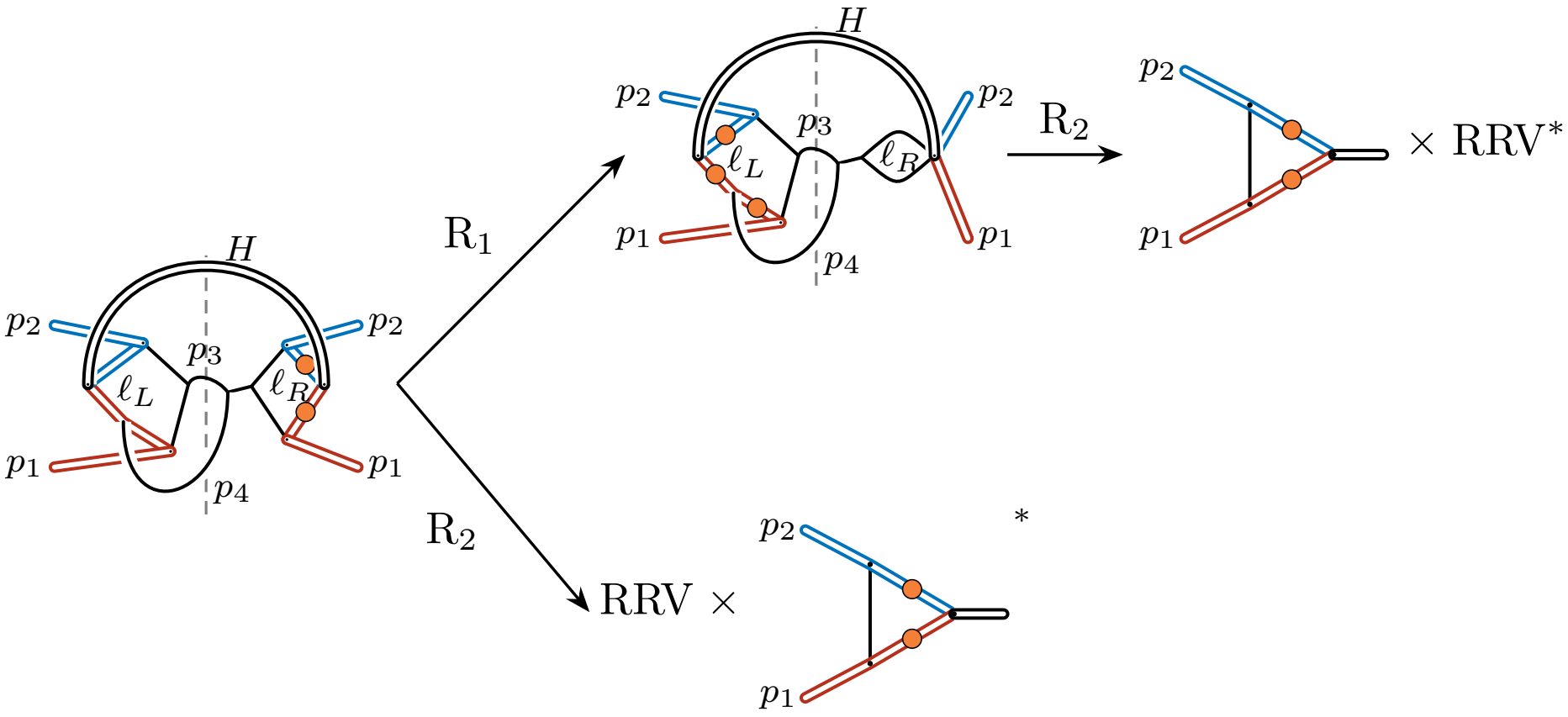
\begin{figure}[tbp]
\centering
\input{Diagrams/AMFlow_RRVxV_recursion.tex}
\caption{Auxiliary-mass recursion for the complete RRV$\times$V cut integral in eq.~\eqref{eq:AMFlow_RRVxV}, with the conventions of fig.~\ref{fig:AMFlow_RR_recursion}.
The first flow deforms the two eikonal lines of the right box, giving a bubble in region $\mathrm{R}_1$ or an analytic eikonal factor times an RRV integral in region $\mathrm{R}_2$.
In the first branch, a second eikonal flow shrinks the left pentagon to an analytic factor; its bounded-loop region is scaleless.
Both branches stop at RRV integrals and use section~\ref{sec:AMFlow_loops}.
Stars denote conjugate-amplitude factors.
}
\label{fig:AMFlow_recursion}
\end{figure}

The first graph in fig.~\ref{fig:AMFlow_recursion} represents this integral.
We begin on the right side of the cut, first deforming the two eikonal denominators of the conjugate box by inserting
$-2p_1\!\cdot \ell_R \to-2p_1\!\cdot \ell_R -\eta$ and
$2p_2\!\cdot(\ell_R -p_3-p_4)\to2p_2\!\cdot(\ell_R -p_3-p_4)-\eta$.
The pentagon and the additional phase-space propagator $1/s_{34}$ are unchanged at this step.
The box has the two large-mass regions described in section~\ref{sec:AMFlow_loops}.
In region $\mathrm{R}_1$, $\ell_R $ remains bounded, the two eikonal lines contract, and the box becomes a massless bubble with external momentum $p_3+p_4$.
This bubble still depends on $s_{34}$ and must be integrated over phase-space with the pentagon.
In region $\mathrm{R}_2$, $\ell_R \sim\eta$, the conjugate loop loses its dependence on the emitted momenta and gives the analytic eikonal factor $C_2(\eta)^*$ of eq.~\eqref{eq:AMFlow_cusp_family}.
The remaining cut integral contains only a single loop integration from the original pentagon and is an RRV soft integral.

For the $\mathrm{R}_1$ boundary we next deform all three eikonal denominators of the pentagon by subtracting $\eta$.
Its bounded-loop region vanishes, leaving only the large-loop region $\ell\sim\eta$ to contribute.
It gives an analytic eikonal integral in which the two denominators containing $p_1$ coincide, producing a squared eikonal propagator.
This factor is reduced by IBP identities to the same analytic eikonal master as in section~\ref{sec:AMFlow_loops}.
The remaining cut graph contains the conjugate bubble and again reduces to an RRV integral.
We stop the diagrammatic recursion  in fig.~\ref{fig:AMFlow_recursion} at these RRV boundaries, as the remaining loop and RR integrations follow sections~\ref{sec:AMFlow_loops} and~\ref{sec:AMFlow_PS}.
Starting from the terminal analytic boundaries, we solve the differential equations back through the sequence to the original RRV$\times$V integral.

We modified the \textsc{AMFlow} package~\cite{Liu:2022chg,Huang:2026rjb} to implement eikonal mode in a private version.
For the numerical solution of the auxiliary-mass differential equations, we employ a $d$-factorized basis~\cite{Usovitsch:2020jrk,Smirnov:2020quc}.
The Laurent coefficients of the real parts are then reconstructed with PSLQ in a basis of multiple zeta values.
Writing $\zeta_n=\zeta(n)$, the basis used through weight eight is:
\beq\label{eq:AMFlow_PSLQ_basis}
\begin{aligned}
\mathcal{B}_{\leq8}=\bigl\{&1,\ \zeta_2,\ \zeta_3,\ \zeta_2^2,\
\zeta_5,\ \zeta_2\zeta_3,\ \zeta_2^3,\ \zeta_3^2,\\
&\zeta_7,\ \zeta_2\zeta_5,\ \zeta_2^2\zeta_3,\
\zeta_2^4,\ \zeta_2\zeta_3^2,\ \zeta_3\zeta_5,\ \zeta_{5,3}\bigr\}\,.
\end{aligned}
\eeq
The elements are ordered by increasing weight: $\zeta_n$ has weight $n$, with weight adding under multiplication.
At weight eight, our reconstruction basis also must include the depth-two multiple zeta value $\zeta_{5,3}=\sum_{m>n\geq1}1/(m^5n^3)$.
For illustration, the first few orders of the real part of eq.~\eqref{eq:AMFlow_RRVxV} are
\beq\label{eq:AMFlow_RRVxV_result}
\begin{aligned}
\operatorname{Re}\mathcal{M}_{\mathrm{ex}}={}&
\frac{81}{10\epsilon^7}-\frac{9}{10\epsilon^6}
+\frac{1}{\epsilon^5}\left(-\frac{3423}{10}+\frac{747}{2}\zeta_2\right)\\
&+\frac{1}{\epsilon^4}\left(\frac{9467}{10}+\frac{3333}{10}\zeta_2-531\zeta_3\right)
+\mathcal{O}(\epsilon^{-3})\,,
\end{aligned}
\eeq
with the normalization and unit scales specified above.

To assess the computational cost, we evaluate the top sector integral at 31 values of $\epsilon\sim10^{-22}$, with 2000-digit working precision and 3432 terms in the local series expansions, together with 500 additional terms for the boundary matching.
We compare the eikonal mode with \texttt{RefineBasis} set to \texttt{False} and \texttt{True}, using 32 CPUs on an Intel Xeon Platinum 8475B machine.
Table~\ref{tab:AMFlow_basis_timing} compares the computational cost with and without basis refinement.
For the IBP reductions we use a private version of \textsc{Blade}~\cite{Guan:2024byi}. We use the factorize-basis algorithm in \textsc{Blade} instead of the built-in algorithm in \textsc{AMFlow}.
With basis refinement, the calculation takes $3.3$ elapsed hours, corresponding to $105$ allocated CPU hours.
Solving the differential equations with the C++ solver accounts for about $84\%$ of the total runtime.
The unrefined calculation takes 58.7 hours of elapsed time, making it about 18 times slower than the refined calculation.

\begin{table}[tbp]
\centering
\setlength{\tabcolsep}{10pt}
\begin{tabular}{lrr}
\toprule
\texttt{RefineBasis} & \texttt{False} & \texttt{True}\\
\midrule
System construction [CPU$\times$h] & 6 & 17\\
System solution [CPU$\times$h] & $1870$ & 88\\
Total [CPU$\times$h] & $1876$ & 105\\
Regular expansion points per $\epsilon$ in the first flow & 216--217 & 6\\
\bottomrule
\end{tabular}
\caption{Performance of the eikonal mode in the family of eq.~\eqref{eq:AMFlow_RRVxV}.
Construction and solution times include all systems in the recursion.
CPU hours are the total elapsed hours multiplied by the 32 CPUs assigned to each run.
Point counts refer to the contours selected for the 31 values of $\epsilon$.}
\label{tab:AMFlow_basis_timing}
\end{table}

The purpose of basis refinement is to remove spurious poles whose positions in the complex-$\eta$ plane depend on $\epsilon$.
Such poles can approach $\eta=0$ or move towards infinity as $\epsilon\to0$.
The local series solutions must then compensate by covering a wider range of scales along the integration path, which can substantially increase the number of regular expansion points at small $\epsilon$.
For the first flow at $\epsilon\sim10^{-22}$, the unrefined solver selects over 200 points.
With basis refinement, only six points suffice for every value of $\epsilon$.

We also compare with the linear--quadratic mode, which completes the linear denominators into quadratic ones, schematically,
\cite{Liu:2022tji}
\begin{equation}
    \frac{1}{2p_i\cdot\ell}\to \frac{1}{\lambda(\ell+p_i/\lambda)^2}\,.
\end{equation}
We can evaluate the deformed integral with the original mass-flow method and recover the linear-propagator integral in the limit $\lambda\to0$.
We first complete the two eikonal denominators of the conjugate box to perfect squares and derive the corresponding differential equation in $\lambda$. We choose $\lambda=1/8$ as the boundary point for this differential equation.
 To evaluate the integral at fixed $\lambda$, we then introduce an auxiliary mass $\eta$ into one of these quadratic propagators using the propagator mode.
The resulting $\eta$-dependent system contains 151 master integrals, compared with 81 in the first eikonal system.
Both counts are obtained without using symmetry relations.
We then introduce $\eta$ on the right-hand side iteratively using the propagator mode, complete the eikonal propagators on the left-hand side of the cut into perfect squares, and finally introduce $\eta$ on the left-hand side, again iteratively using the propagator mode.
With basis refinement and 32 CPUs allocated, the linear-quadratic mode in total requires approximately 21.4 elapsed hours: 2.1 hours for system construction and preparation and 19.3 hours for solving the systems. The eikonal mode with basis refinement requires 3.3 elapsed hours, giving an overall 6.5-fold speedup.

We employ the auxiliary mass flow method with eikonal mode and basis refinement to compute all soft inclusive master integrals required for the threshold RRV$\times$V contribution. The most computationally demanding topology takes approximately 700 CPU hours. Our results are expressed in terms of Laurent expansions of $\epsilon$, with analytic coefficients through weight 8. The applicability of eikonal mode extends beyond the threshold integrals considered here, as linear propagators also arise in effective theories such as Heavy-Quark Effective Theory~\cite{Georgi:1990um,Eichten:1989zv} and Non-Relativistic QCD~\cite{Bodwin:1994jh}. In addition, recent examples of multi-loop calculations involving eikonal lines include gravitational scattering~\cite{Driesse:2024xad,Bern:2025wyd}, soft functions~\cite{Baranowski:2024vxg}, and splitting-function-related quantities~\cite{Cheng:2024wyu}.

\FloatBarrier

%% file: Diagrams/AMFlow_RR_recursion.tex
\begingroup
\input{Diagrams/AMFlow_diagram_elements.tex}
\begin{tikzpicture}[font=\small,every node/.style={inner sep=3pt}]
  \node (a) at (0,0) {\AMFCutGraph{.46}{0}{0}{0}{2}{0}{1}{1}};
  \node (b) at (5,0) {\AMFCutGraph{.46}{0}{0}{0}{3}{0}{0}{1}};
  \node (c) at (10,0) {\AMFCutGraph{.46}{1}{0}{0}{1}{0}{0}{1}};
  \draw[amf flow] (a.east)--node[above] {$\eta\to\infty$}(b.west);
  \draw[amf flow] (b.east)--node[above] {IBP}(c.west);
  \node[below=2pt of c] {$\Phi_{H+2}^S$};
\end{tikzpicture}
\endgroup

%% file: Diagrams/AMFlow_RRV_recursion.tex
\begingroup
\input{Diagrams/AMFlow_diagram_elements.tex}
\begin{tikzpicture}[font=\small,every node/.style={inner sep=2pt}]
  \node (start) at (0,0) {\AMFCutGraph{.42}{4}{0}{3}{2}{1}{0}{1}};
  \node (hard) at (4.4,-1.5) {\AMFCusp{0}\;$\times$\;RR};
  \draw[amf flow] (start.east)--node[amf label,below left] {$\mathrm{R}_2$}(hard.west);
  \node (soft) at (4.4,1.5) {\AMFCutGraph{.42}{6}{0}{0}{2}{1}{2}{1}};
  \draw[amf flow] (start.east)--node[amf label,above left] {$\mathrm{R}_1$}(soft.west);
  \node (bubble) at (8.6,1.5) {\AMFCutGraph{.42}{7}{0}{1}{1}{1}{0}{1}};
  \draw[amf flow] (soft.east)--(bubble.west);
  \node (end) at (12.1,1.5) {\AMFVacuum\;$\times$\;$\Phi_{H+2}^S$};
  \draw[amf flow] (bubble.east)--(end.west);
\end{tikzpicture}
\endgroup

%% file: Diagrams/AMFlow_RRVxV_recursion.tex
\begingroup
\input{Diagrams/AMFlow_diagram_elements.tex}
\newcommand{\AMFFThreeGraph}[3]{%
  \begin{tikzpicture}[scale=#1,font=\scriptsize,
      baseline=(current bounding box.center)]
    \coordinate (LH) at (-3,.3);
    \coordinate (LA) at (-2.1,-.65);
    \coordinate (LB) at (-.9,-1.4);
    \coordinate (LC) at (-.45,.3);
    \coordinate (LD) at (-1.6,1.35);
    \coordinate (RH) at (3,.3);
    \coordinate (RJ) at (1.15,.25);
    \coordinate (RS) at (.55,.1);
    \coordinate (RU) at (2.05,1.3);
    \coordinate (RD) at (2.05,-1.1);
    \draw[amf cut] (0,-3)--(0,3.65);
    \draw[amf red] (LH)--(LA)--(LB);
    \draw[amf line] (LB)--(LC)--(LD);
    \draw[amf blue] (LD)--(LH);
    \draw[amf blue] (-3.85,1.8) node[left] {$p_2$} --(LD);
    \draw[amf red] (-3.85,-1.8) node[left] {$p_1$} --(LB);
    \ifnum#2=0
      \draw[amf red] (RH)--(RD);
      \draw[amf line] (RD)--(RJ)--(RU);
      \draw[amf blue] (RU)--(RH);
      \draw[amf blue] (RU)--(3.85,1.8) node[right] {$p_2$};
      \draw[amf red] (RD)--(3.85,-1.8) node[right] {$p_1$};
      \foreach \vertex in {RU,RD} {\fill (\vertex) circle (1pt);}
      \ifnum#3=1
        \node[amf mass] at ($(RH)!.5!(RU)$) {};
        \node[amf mass] at ($(RH)!.5!(RD)$) {};
      \fi
    \else
      \draw[amf line] (RH) to[out=140,in=40,looseness=1.8] (RJ);
      \draw[amf line] (RH) to[out=-140,in=-40,looseness=1.8] (RJ);
      \draw[amf blue] (RH)--(3.85,1.8) node[right] {$p_2$};
      \draw[amf red] (RH)--(3.85,-1.8) node[right] {$p_1$};
    \fi
    \draw[amf line] (RJ)--(RS);
    \draw[amf line,preaction={draw=white,line width=3.5pt}]
      (LA) .. controls ($(LA)+(0,-2.8)$) and ($(RS)+(0,-2.8)$) .. (RS);
    \draw[amf line] (LC) to[out=65,in=125] (RS);
    \node[above,inner sep=1pt] at (0,.64) {$p_3$};
    \node[below,inner sep=1pt,xshift=6pt,yshift=-2pt] at (0,-1.8) {$p_4$};
    \draw[amf higgs] (LH) .. controls ($(LH)+(0,4)$)
      and ($(RH)+(0,4)$) .. (RH)
      node[pos=.6,above,inner sep=2pt] {$H$};
    \foreach \vertex in {LH,LA,LB,LC,LD,RH,RJ,RS}
      {\fill (\vertex) circle (1pt);}
    \node at (-1.75,.15) {$\ell_L$};
    \node at (2.15,.28) {$\ell_R$};
    \ifnum#3=2
      \node[amf mass] at ($(LH)!.5!(LA)$) {};
      \node[amf mass] at ($(LA)!.5!(LB)$) {};
      \node[amf mass] at ($(LD)!.5!(LH)$) {};
    \fi
    \pgfresetboundingbox
    \path[use as bounding box] (-4.6,-3.05) rectangle (4.6,3.7);
  \end{tikzpicture}%
}
\begin{tikzpicture}[font=\small,every node/.style={inner sep=2pt}]
  \node (start) at (0,0) {\AMFFThreeGraph{.31}{0}{1}};
  \node (hard) at (4.8,-1.8) {RRV\;$\times$\;$\AMFCusp{1}^{*}$};
  \draw[amf flow] (start.east)--node[amf label,below left] {$\mathrm{R}_2$}(hard.west);
  \node (soft) at (4.8,1.8) {\AMFFThreeGraph{.31}{1}{2}};
  \draw[amf flow] (start.east)--node[amf label,above left] {$\mathrm{R}_1$}(soft.west);
  \node (end) at (9,1.8) {$\AMFCusp{1}$\;$\times$\;$\mathrm{RRV}^*$};
  \draw[amf flow] (soft.east)--node[amf label,above] {$\mathrm{R}_2$}(end.west);
\end{tikzpicture}
\endgroup

%% file: Chapters/PhaseSpaceIntegralsMB_v2.tex
\section{Computing master integrals with Mellin--Barnes representations}
\label{sec:MB}

In this section, we follow the approach of refs.~\cite{Anastasiou:2013srw,Anastasiou:2015yha} to compute all soft-inclusive master integrals by integrating their MB representations, thereby providing an independent cross-check of the results obtained with the auxiliary mass flow method in the previous section.
The section has four parts.
Section~\ref{sec:MB_deriv} describes the general strategy to derive MB representations of the soft master integrals.
Section~\ref{sec:MB_numerics} explains how these representations are evaluated numerically, and which obstacles occur and how we resolve them.
Section~\ref{sec:MB_example} illustrates the procedure with one master integral, and section~\ref{sec:MB_results} summarizes what we obtained with it.
\subsection{General strategy: derivation of the MB representations}
\label{sec:MB_deriv}

The integrand of a master integral is the product of a one-loop integral on the left of the phase-space cut and the complex conjugate of a one-loop integral on the right, times factors of the invariants $s_{ij}$ of eq.~\eqref{eq:Setup_sij} from propagators without loop momentum, see section~\ref{sec:Integrand_props}.
We write the loop integrals as MB integrals, continue them into the physical region, and integrate over the soft phase space, yielding a single formula for each master integral.
We measure each loop with $\mathrm{d}^d\ell/(\imath\pi^{d/2})$ instead of the $(2\pi)^{-d}$ of eq.~\eqref{eq:Integrand_generic}. The difference is a constant factor that is part of the normalization of $\mathcal{M}$ in eq.~\eqref{eq:MB_generic}. In the following, we outline the steps involved in deriving the MB representation for a master integral.

\paragraph{Step 1: MB representations of the loop integrals.}
We keep $s_{12}$ and $\bar z$ generic until the end of the derivation.
We treat the loop integral and its complex conjugate separately. Starting from their parametric representations, we repeatedly apply the identity
\beq\label{eq:mbmaster}
    \frac{1}{(A_1+A_2)^{\nu}}
    =\frac{1}{\Gamma(\nu)}\int\frac{\mathrm{d}z}{2\pi\imath}\,
    \Gamma(-z)\Gamma(\nu+z)\,
    \frac{A_2^{\,z}}{A_1^{\,\nu+z}}\,,
\eeq
to obtain the corresponding MB representations. For $\operatorname{Re}\nu>0$, eq.~\eqref{eq:mbmaster} can initially be used on a vertical contour $z=c+\imath y$ with $-\operatorname{Re}\nu<c<0$ and $|\arg(A_2/A_1)|<\pi$, provided that the complex powers are chosen consistently. The contour separates the poles of $\Gamma(\nu+z)$ on the left from those of $\Gamma(-z)$ on the right. More generally, the MB representations are understood by analytic continuation in their parameters: the contours are deformed to preserve this separation, or the residues of poles crossing a fixed contour are included.

\paragraph{Step 2: continuation to the physical region.}
The invariants of the loop integrals are negative in the Euclidean region in which the MB representations are derived, but may be positive in the physical region of the phase-space integration. We continue the loop integral on the left of the cut and the one on the right independently using the identities
\beq\label{eq:MB_branch}
    (-s_{ij}-\imath0)^q=e^{-\imath\pi q}s_{ij}^q\,,
    \qquad
    (-s_{ij}+\imath0)^q=e^{\imath\pi q}s_{ij}^q\,,
\eeq
for positive invariants, applying the first prescription to the loop integral on the left and the second to the complex conjugate one on the right. We use \texttt{barnesroutines}~\cite{Czakon:2005rk,Belitsky:2022gba} and a private implementation of the optimization algorithm of ref.~\cite{Prausa:2017frh} to minimize the dimensionality of the MB integrals.

\paragraph{Step 3: integration over the soft phase space.}
By eqs.~\eqref{eq:PS_diff_form} and~\eqref{eq:app_soft_scaling_main}, the homogeneity of the integrand fixes the integral over the soft phase space up to the Higgs-differential integral $F(x)$ at unit scales and a single integral over $x$.
For $m=2$ the measure $\mathrm{d}\Phi_m(k)$ of eq.~\eqref{eq:PS_dPhim} is the two-body phase space of the soft pair, so $F(x)$ is an integral over the direction of $p_3$ in the rest frame of $k=p_3+p_4$.
At unit scales the invariants that do not depend on this direction are
\beq
s_{12}=1\,,\qquad s_{13}+s_{14}=1\,,\qquad s_{23}+s_{24}=1\,,\qquad s_{34}=x\,,
\eeq
and only $s_{13}$, $s_{14}$, $s_{23}$ and $s_{24}$ depend on the direction.
We use the degrees $\alpha$ and $\beta$ of eq.~\eqref{eq:PS_degrees} and the degree under a common rescaling of $p_3$ and $p_4$,
\beq
\gamma=\Delta-\alpha-\beta\,.
\eeq
Then
\beq\label{eq:MB_F_f}
F(x)=\frac{2^{-\alpha-\beta}}{(4\pi)^{2-\epsilon}\,\Gamma(1-\epsilon)}\;x^{\xi}\,(1-x)^{-\epsilon}\,f(x)\,,
\qquad
\xi=\frac{\gamma-\alpha-\beta}{2}-\epsilon\,,
\eeq
with the angular integral
\beq\label{eq:MB_f}
f(x)=2^{1+\alpha+\beta-d}(2\pi)^{2-d}\,x^{-\epsilon-\xi}\int\mathrm{d}\Omega_3^{d-1}\,\mathcal{J}\,,
\eeq
where $\mathrm{d}\Omega_3^{d-1}$ is the solid angle of $p_3$, and $\mathcal{J}$ is evaluated at unit scales.
With the MB representations of the loop integrals, $f(x)$ is an angular integral of powers of the invariants, which is again an MB integral~\cite{vanNeerven:1985xr,Somogyi:2011ir}, and it contains only powers of $x$ and $1-x$.
Inserting eq.~\eqref{eq:MB_F_f} in eq.~\eqref{eq:app_soft_scaling_main}, setting $s_{12}=\bar z=1$ and normalizing to $\Phi^S_{H+2}(\epsilon)$, we obtain the master formula
\beq\label{eq:MB_master}
\begin{split}
    \mathcal{M}={}&\frac{e^{2\gamma_E\epsilon}}{\Phi^S_{H+2}(\epsilon)}
    \frac{1}{2^{\alpha+\beta}(4\pi)^{2-\epsilon}}\,
    \frac{\Gamma(2-\epsilon+\alpha+\xi)\Gamma(2-\epsilon+\beta+\xi)}
    {\Gamma(1-\epsilon)\Gamma(4-2\epsilon+\alpha+\beta+2\xi)}
    \int_0^1\mathrm{d}x\,x^\xi(1-x)^{-\epsilon}f(x)\,,
\end{split}
\eeq
where $x$ is defined in eq.~\eqref{eq:Threshold_wwx}.
We apply it to an example in section~\ref{sec:MB_example}.
Before the integration over $x$, eq.~\eqref{eq:MB_F_f} also gives the Higgs-differential master integrals at unit scales.

\subsection{Evaluation: general procedure and obstacles}
\label{sec:MB_numerics}

For some master integrals with lower-dimensional MB representations, we obtained analytic results using~\texttt{MBAnalytica}~\cite{MBAnalytica}, in agreement with those in section~\ref{sec:AMFlow}.
However, for the master integrals with MB representations of very high dimensionality\footnote{The most complicated master integrals have 11-fold MB representations.}, we obtained only numerical results.
We obtained these results for all master integrals using direct numerical integration.
To this end, we first resolved the $\epsilon$ singularities of the MB representations with \texttt{MBresolve}~\cite{Smirnov:2009up} and then integrated them with the \texttt{CUBA} library~\cite{Hahn:2004fe} through its interface with \texttt{MB}~\cite{Czakon:2005rk}.

This procedure works readily for most master integrals, but it fails for some of them for three different reasons.
First, the continuation of the invariants to the physical region leaves phases that depend on the integration variables and obstruct the numerical integration, as noted in section~\ref{sec:MB_phases}.
Second, \texttt{MBresolve} sometimes fails to resolve the $\epsilon$ singularities.
Third, for the most complicated integrals, the resolution of the $\epsilon$ singularities takes prohibitively long.
We discuss the second and third problems in section~\ref{sec:MB_eps}.

\subsubsection{Phases from the continuation to the physical region}
\label{sec:MB_phases}

A factor $e^{2\pi\imath\kappa z}$ that depends on an MB variable $z$ is left over from eq.~\eqref{eq:MB_branch} when the product of the MB representations of the two loop integrals is continued to the physical region. It changes the asymptotic behavior on a straight contour $z=c+\imath y$ and can obstruct direct numerical integration. To see its effect, we use Stirling's formula for fixed real $\sigma$,
\beq
|\Gamma(\sigma+\imath y)|\sim\sqrt{2\pi}\,|y|^{\sigma-1/2}e^{-\pi|y|/2}\,,\qquad |y|\to\infty\,.
\eeq
For arguments of the form $a\pm z$, with all other integration variables held fixed, each numerator $\Gamma$ function contributes $e^{-\pi|y|/2}$ to the exponential factor, while each denominator $\Gamma$ function contributes its inverse. A phase $e^{2\pi\imath\kappa z}$ with real $\kappa$ contributes $e^{-2\pi\kappa y}$, so with $N_+$ and $N_-$ such $\Gamma$ functions in the numerator and denominator, respectively, the leading exponential factor of the integrand is
\beq\label{eq:MB_asym}
    \exp\Big\{-\pi\Big[\tfrac{1}{2}\big(N_+-N_-\big)\pm2\kappa\Big]|y|\Big\}\,,
    \qquad y\to\pm\infty\,,
\eeq
and both tails are exponentially damped if
\beq\label{eq:MB_conv}
    N_+-N_--4|\kappa|>0\,.
\eeq
This is a sufficient condition for exponential damping in one integration variable rather than a necessary condition for convergence: when the left-hand side vanishes, the remaining powers must also be examined. For a multidimensional MB integral, one must additionally check directions in which several imaginary parts become large together.

If the condition fails, we remove the phase analytically.
For integrals with a pair of $\Gamma$ functions with $+z$ and a pair with $-z$ we use the identity
\beq\label{eq:MB_twobranch}
\begin{aligned}
    \int\frac{\mathrm{d}z}{2\pi\imath}\,
    &\Gamma(a+z)\Gamma(b+z)\Gamma(c-z)\Gamma(d-z)X^z\\
    ={}&X^c\Gamma(a+c)\Gamma(b+c)\Gamma(d-c)
    \,{}_2F_1(a+c,b+c;1+c-d;X)\\
    &+X^d\Gamma(a+d)\Gamma(b+d)\Gamma(c-d)
    \,{}_2F_1(a+d,b+d;1+d-c;X)\,,
\end{aligned}
\eeq
initially with $0<X<1$ and a contour separating the poles of $\Gamma(a+z)$ and $\Gamma(b+z)$ from those of $\Gamma(c-z)$ and $\Gamma(d-z)$. The two terms correspond to the residues at $z=c+n$ and $z=d+n$, with $n\geq0$, while coincident pole families are treated by taking limits after combining the terms.
To account for a factor $e^{2\pi\imath z}$ we analytically continue eq.~\eqref{eq:MB_twobranch} from $X=x$, with $0<x<1$, once counterclockwise around the origin within the unit disk.
This continuation defines the desired branch even when its original straight-contour representation does not converge. Along this path, the logarithm changes from $\log x$ to $\log x+2\pi\imath$, so that
\beq
X^{z}\to x^{z}e^{2\pi\imath z}\,.
\eeq
The hypergeometric functions are analytic in the unit disk and return to their values at $x$, whereas for non-integer $c$ and $d$ the prefactors retain non-trivial phases,
\beq
X^c\to x^c e^{2\pi\imath c}\,,\qquad X^d\to x^d e^{2\pi\imath d}\,.
\eeq
Where the hypergeometric function does not simplify, we use the following MB representation of ${}_2F_1$, evaluated at $X=x$,
\beq\label{eq:MB_2f1}
\begin{split}
    {}_2F_1(A,B;C;X)={}&
    \frac{\Gamma(C)}{\Gamma(A)\Gamma(B)\Gamma(C-A)\Gamma(C-B)}\\
    &\times\int\frac{\mathrm{d}t}{2\pi\imath}\,
    \Gamma(A+t)\Gamma(B+t)\Gamma(-t)
    \Gamma(C-A-B-t)(1-X)^t\,,
\end{split}
\eeq
whose contour separates the poles of $\Gamma(A+t)$ and $\Gamma(B+t)$ from those of $\Gamma(-t)$ and $\Gamma(C-A-B-t)$. Applying this representation and performing the $x$ integration, which gives beta functions, leaves MB integrals without integration-variable-dependent phases. As with the original representations, the resulting expressions are understood by analytic continuation in the parameters, with any necessary contour deformations or residue terms included before numerical evaluation.

\subsubsection{Singularities in \texorpdfstring{$\epsilon$}{ε}}
\label{sec:MB_eps}

In a few cases, \texttt{MBresolve} failed to resolve the $\epsilon$ singularities of the MB representations as $\epsilon\to0$, which we addressed by introducing an analytic regulator $\omega$ through a shift of a propagator power. The propagator power to be shifted was chosen on a case-by-case basis by testing which choice allowed \texttt{MBresolve} to resolve the singularities.
With this additional regulator, we resolved the singularities of the MB representations for both $\omega \to 0$ and $\epsilon \to 0$.

For the most complicated master integrals, resolving the $\epsilon$ singularities at $\epsilon \to 0$ with \texttt{MBresolve} becomes prohibitively time-consuming. Since eq.~\eqref{eq:MB_generic} defines a meromorphic function of $\epsilon$, we can instead continue the MB representations to regular fixed rational values of $\epsilon$ and compare their numerical values with the auxiliary mass flow results at the same points and in the same normalization. For the integrals considered here, suitable larger values of $|\epsilon|$ reduced the number of resolved MB integrals requiring numerical integration.

\subsection{Example: an integral with a phase}
\label{sec:MB_example}

We illustrate the procedure with the integral of eq.~\eqref{eq:MB_generic} whose integrand is a product of two one-loop box integrals with two linear propagators each, with $k=p_3+p_4$,
\beq\label{eq:MB_ex_props}
\begin{aligned}
    \mathcal{J}={}&\int\frac{\mathrm{d}^d\ell}{\imath\pi^{d/2}}\,
    \frac{1}{\big(-2p_1\!\cdot\ell\big)\,(\ell-p_4)^2\,
    \big(-2p_2\!\cdot(k-\ell)\big)\,(k-\ell)^2}\\
    &\times\left[\int\frac{\mathrm{d}^d\ell'}{\imath\pi^{d/2}}\,
    \frac{1}{\big(-2p_1\!\cdot\ell'\big)\,\ell'^2\,
    \big(-2p_2\!\cdot(k-\ell')\big)^2\,(k-\ell')^2}\right]^{*}\,.
\end{aligned}
\eeq
We call the first loop integral $B_1$ and the second one $B_2$.
We choose this integral because the continuation to the physical region leaves a phase that depends on an MB variable.

Step 1 gives one MB variable per loop,
\beq\label{eq:MB_ex_B1}
\begin{split}
    B_1={}&\frac{\Gamma(-\epsilon)\,\Gamma(1+\epsilon)}{\Gamma(-2\epsilon)}
    \int\frac{\mathrm{d}z_2}{2\pi\imath}\;
    (-s_{12})^{\epsilon}\,s_{14}^{\,z_2-\epsilon}\,
    (s_{13}+s_{14})^{-1-z_2}\,s_{23}^{-1-\epsilon}\\
    &\times\Gamma(-z_2)\,\Gamma(1+z_2)\,\Gamma(z_2-2\epsilon)\,
    \Gamma(\epsilon-z_2)\,,
\end{split}
\eeq
and
\beq\label{eq:MB_ex_B2}
\begin{split}
    B_2^{*}={}&{-}\,\frac{\Gamma(-\epsilon)\,\Gamma(-1-\epsilon)}
    {\Gamma(-1-2\epsilon)}
    \int\frac{\mathrm{d}z_1}{2\pi\imath}\;
    (-s_{12})^{\,z_1+\epsilon}\,(s_{13}+s_{14})^{-1-z_1-\epsilon}\\
    &\times(s_{23}+s_{24})^{-2-z_1-\epsilon}\,(-s_{34})^{\,z_1}\,
    \Gamma(-z_1)\,\Gamma(-z_1-\epsilon)\,
    \Gamma(1+z_1+\epsilon)\,\Gamma(2+z_1+\epsilon)\,.
\end{split}
\eeq
In step 2 we continue to the physical region with eq.~\eqref{eq:MB_branch}, which gives
\beq
(-s_{12})^{\epsilon}\to e^{-\imath\pi\epsilon}s_{12}^{\epsilon}
\eeq
in $B_1$ and
\beq
(-s_{12})^{z_1+\epsilon}(-s_{34})^{z_1}\to e^{\imath\pi(2z_1+\epsilon)}s_{12}^{z_1+\epsilon}s_{34}^{z_1}
\eeq
in $B_2^*$.
The product carries the phase $e^{2\pi\imath z_1}$, which depends on the MB variable $z_1$.

For step 3, we collect the invariants in $\mathcal{J}$,
\beq
    s_{12}^{\,z_1+2\epsilon}\,s_{14}^{\,z_2-\epsilon}\,
    (s_{13}+s_{14})^{-2-z_1-z_2-\epsilon}\,s_{23}^{-1-\epsilon}\,
    (s_{23}+s_{24})^{-2-z_1-\epsilon}\,s_{34}^{\,z_1}\,,
\eeq
and read off the degrees of homogeneity,
\beq
\alpha=-2\,,\qquad \beta=-3\,,\qquad \gamma=-5-4\epsilon\,,\qquad \xi=-3\epsilon\,.
\eeq
At unit scales this leaves the factor
\beq
x^{z_1}\,s_{14}^{\,z_2-\epsilon}\,s_{23}^{-1-\epsilon}\,,
\eeq
and the integral over the direction of $p_3$ in eq.~\eqref{eq:MB_f} is an integral over two powers, which we evaluate as in refs.~\cite{vanNeerven:1985xr,Somogyi:2011ir},
\beq\label{eq:MB_ex_ang}
\int\mathrm{d}\Omega_3^{d-1}\,s_{14}^{\,\rho_1'}s_{23}^{\,\rho_2'}
=2^{2-2\epsilon}\pi^{1-\epsilon}\,
\frac{\Gamma(1-\epsilon+\rho_1')\Gamma(1-\epsilon+\rho_2')}{\Gamma(1-\epsilon)\,\Gamma(2-2\epsilon+\rho_1'+\rho_2')}\;
{}_2F_1\big(-\rho_1',-\rho_2';1-\epsilon;x\big)\,,
\eeq
with
\beq
\rho_1'=z_2-\epsilon\,,\qquad \rho_2'=-1-\epsilon\,.
\eeq
In the rest frame of $k$, $s_{14}$ and $s_{23}$ are determined by the angles between the direction of $p_3$ and two reference directions, namely the direction opposite to $p_1$ and the direction of $p_2$.
By eq.~\eqref{eq:PS_xcos} the cosine of the angle between these two directions is $2x-1$, which gives the argument $x$ of the hypergeometric function.
We write the hypergeometric function as an MB integral with eq.~\eqref{eq:MB_2f1}, which introduces the variable $z_3$ and cancels the $\Gamma$ functions $\Gamma(\epsilon-z_2)$ and $\Gamma(1+\epsilon)$ of eq.~\eqref{eq:MB_ex_B1} against those of the angular integral.
When we insert everything into eq.~\eqref{eq:MB_master}, all powers of $2$ and $\pi$ cancel, and we find the three-fold MB representation before the integration over $x$,
\beq\label{eq:MB_F3M9}
\begin{split}
    \mathcal{M}={}&{-}\,e^{2\gamma_E\epsilon}\,
    \frac{\Gamma(-1-4\epsilon)\,\Gamma(4-4\epsilon)\,\Gamma(-4\epsilon)\,
    \Gamma(-1-\epsilon)\,\Gamma(-\epsilon)^{2}}
    {\Gamma(-1-8\epsilon)\,\Gamma(-1-2\epsilon)\,\Gamma(-2\epsilon)\,
    \Gamma(1-\epsilon)^{3}}\\
    &\times\int_0^1\mathrm{d}x
    \int\limits_{c_1-\imath\infty}^{c_1+\imath\infty}\frac{\mathrm{d}z_1}{2\pi\imath}
    \int\limits_{c_2-\imath\infty}^{c_2+\imath\infty}\frac{\mathrm{d}z_2}{2\pi\imath}
    \int\limits_{c_3-\imath\infty}^{c_3+\imath\infty}\frac{\mathrm{d}z_3}{2\pi\imath}\;
    e^{2\pi\imath z_1}\,x^{z_1-\epsilon}\,(1-x)^{z_3-\epsilon}\\
    &\times\Gamma(-z_1)\,\Gamma(-z_1-\epsilon)\,
    \Gamma(1+z_1+\epsilon)\,\Gamma(2+z_1+\epsilon)\\
    &\times\frac{\Gamma(-z_2)\,\Gamma(1+z_2)\,\Gamma(z_2-2\epsilon)\,
    \Gamma(-z_3)\,\Gamma(1+z_3+\epsilon)\,
    \Gamma(z_2-z_3-3\epsilon)\,\Gamma(z_3-z_2+\epsilon)}
    {\Gamma(1+z_2-4\epsilon)}\,.
\end{split}
\eeq

In eq.~\eqref{eq:MB_F3M9}, $z_1$ appears in four numerator $\Gamma$ functions and in no denominator $\Gamma$ functions, and the phase has $\kappa=1$, so that
\beq
N_+-N_-=4\,,\qquad N_+-N_--4|\kappa|=0\,,
\eeq
and the left-hand side of eq.~\eqref{eq:MB_conv} vanishes. At fixed $0<x<1$, exponential damping is lost for $y$ going to $-\infty$, and the remaining power $|y|^{1+\epsilon}$ grows for real $\epsilon$ near zero, preventing direct numerical integration of the displayed straight-contour expression with the package \texttt{MB}.

The variables $z_2$ and $z_3$ carry no phase and satisfy eq.~\eqref{eq:MB_conv} with $N_+-N_--4|\kappa|=4$ when varied separately, so we first treat the problematic $z_1$ dependence analytically.
For this purpose, we use eq.~\eqref{eq:MB_twobranch} for the $z_1$ integration.
The parameters of eq.~\eqref{eq:MB_twobranch} are
\beq\label{eq:MB_abcd}
    a=1+\epsilon\,,\qquad b=2+\epsilon\,,\qquad
    c=0\,,\qquad d=-\epsilon\,.
\eeq
In the first term, the first and third hypergeometric parameters coincide, so that
\beq
{}_2F_1(A,B;A;x)=(1-x)^{-B}\,,
\eeq
while the second term is rewritten with eq.~\eqref{eq:MB_2f1}.
After the integration over $x$, we obtain for eq.~\eqref{eq:MB_F3M9}
\beq
\mathcal{M}=T_1+T_2\,,
\eeq
with
\beq\label{eq:MB_T1_T2}
\begin{aligned}
    T_1={}&e^{2\gamma_E\epsilon}
    \frac{\Gamma(-1-4\epsilon)\Gamma(4-4\epsilon)\Gamma(-4\epsilon)
    \Gamma(-\epsilon)^{2}\Gamma(\epsilon)^{2}}
    {\Gamma(-1-8\epsilon)\Gamma(-1-2\epsilon)\Gamma(-2\epsilon)}
    \int\limits_{c_2-\imath\infty}^{c_2+\imath\infty}\frac{\mathrm{d}z_2}{2\pi\imath}
    \int\limits_{c_3-\imath\infty}^{c_3+\imath\infty}\frac{\mathrm{d}z_3}{2\pi\imath}\;
    \Gamma(-z_2)\Gamma(1+z_2)\\
    &\times\frac{\Gamma(z_2-2\epsilon)\Gamma(-z_3)\Gamma(1+z_3+\epsilon)
    \Gamma(z_3-1-2\epsilon)\Gamma(z_2-z_3-3\epsilon)
    \Gamma(z_3-z_2+\epsilon)}
    {\Gamma(1+z_2-4\epsilon)\Gamma(z_3-3\epsilon)}\,,\\[1.5ex]
    T_2={}&{-}\,e^{2(\gamma_E-\imath\pi)\epsilon}
    \frac{\Gamma(-1-4\epsilon)\Gamma(4-4\epsilon)\Gamma(1-2\epsilon)
    \Gamma(-4\epsilon)\Gamma(-\epsilon)\Gamma(\epsilon)}
    {\Gamma(-1-8\epsilon)\Gamma(-1-2\epsilon)\Gamma(-2\epsilon)
    \Gamma(1-\epsilon)^{2}}\\
    &\times\int\limits_{c_2-\imath\infty}^{c_2+\imath\infty}\frac{\mathrm{d}z_2}{2\pi\imath}
    \int\limits_{c_3-\imath\infty}^{c_3+\imath\infty}\frac{\mathrm{d}z_3}{2\pi\imath}
    \int\limits_{c_t-\imath\infty}^{c_t+\imath\infty}\frac{\mathrm{d}t}{2\pi\imath}\;
    \frac{\Gamma(-z_2)\Gamma(1+z_2)\Gamma(z_2-2\epsilon)
    \Gamma(-z_3)\Gamma(1+z_3+\epsilon)}
    {\Gamma(1+z_2-4\epsilon)}\\
    &\times\!\frac{\Gamma(z_2-z_3-3\epsilon)\Gamma(z_3-z_2+\epsilon)
    \Gamma(-t)\Gamma(1+t)\Gamma(2+t)
    \Gamma(-2-t-\epsilon)\Gamma(1+z_3+t-\epsilon)}
    {\Gamma(2+z_3+t-3\epsilon)}.
\end{aligned}
\eeq
The only phase that remains is the overall factor $e^{-2\pi\imath\epsilon}$ in $T_2$, so every integration variable of $T_1$ and $T_2$ has
\beq
\kappa=0\,,\qquad N_+=5\,,\qquad N_-=1\,,
\eeq
and satisfies the damping condition of eq.~\eqref{eq:MB_conv} when the other variables are held fixed. Stirling's formula also confirms exponential damping when several imaginary parts become large together in this example.

\subsection{Results and checks}
\label{sec:MB_results}
Applying the same phase-removal procedure, we removed the $z$-dependent phases from all master-integral MB representations in which they arose from the continuation prescribed by eq.~\eqref{eq:MB_branch}.
We then numerically evaluated all inclusive soft master integrals from their MB representations using the procedures described in this section. 

For all master integrals with at most eight-fold MB representations, we resolved the $\epsilon$ singularities as $\epsilon\to0$ and computed the first four orders of their Laurent expansions in $\epsilon$, which agree with the auxiliary mass flow results of section~\ref{sec:AMFlow}.
For three master integrals with higher-dimensional MB representations, up to 11-fold, resolving their $\epsilon$ singularities as $\epsilon\to0$ was prohibitively time-consuming. We therefore evaluated these three integrals at fixed values of $\epsilon$ as described in section~\ref{sec:MB_eps}, choosing values ranging in magnitude from $1/100$ to $16/11$.
The numerical results agree with those obtained with the auxiliary mass flow method at the same values of $\epsilon$.
Hence, this comparison checks the MB representations and the auxiliary mass flow setup, but it does not directly validate the analytic coefficients in the $\epsilon$-expansions of these integrals.

We emphasize that the MB approach evaluates the master integrals in an entirely different way from the auxiliary mass flow method of section~\ref{sec:AMFlow}, using neither IBP identities nor differential equations and performing the phase-space integration directly rather than via reverse unitarity.
The agreement between these two approaches therefore provides a strong check of our results for the master integrals.

%% file: Chapters/Results.tex
\section{Results \label{sec:Results}}

In this section we summarize the results of our calculation and enumerate the checks we performed in order to validate our results.

\subsection{Ancillary files and the inclusive delta coefficient}
We present the explicit results of this article as electronically readable files attached to the arXiv submission. 
Specifically, we attach the integrand definitions of our inclusive and differential master integrals in terms of Feynman propagators and scalar products as well as their relations to uniform transcendental functions. 
For the inclusive canonical master integrals, we provide the $\epsilon$-expansion of their real parts through transcendental weight eight.
For the differential case, we provide the canonical system of differential equations as well as a vector of the real parts of boundary constants through transcendental weight eight.  
We also provide a matrix relating the inclusive master integrals solved around $d=6$ dimensions to the solution around $d=4$ dimensions. 
Finally, we provide explicitly the solution for the inclusive and differential RRV$\times$V soft function for Higgs boson production. 
The inclusive soft function is distribution valued in the threshold parameter $\bar z$ and the coefficient of $\delta(\bar z)$ choosing the number of colors $n_c=3$ and number of flavors $n_f=5$ is given by
\begin{align}
\mathcal{S}^{\text{RRV}\times\text{V},\,\text{incl}}_{\text{adj}}\Bigg|_{\delta(\bar z)}={}& \frac{1}{4^8 }\Bigg[\frac{1161}{4\,\epsilon^{8}}
 + \frac{16541}{108\,\epsilon^{7}}
 + \frac{1}{\epsilon^{6}}\Big(\frac{178147}{324} - 7011\,\zeta_2\Big) \nonumber\\
&+ \frac{1}{\epsilon^{5}}\Big(\frac{1707377}{972} - \frac{214081}{54}\,\zeta_2
   - 48150\,\zeta_3\Big) \nonumber\\
&+ \frac{1}{\epsilon^{4}}\Big(\frac{15011881}{2916} - \frac{2359217}{162}\,\zeta_2
   - \frac{1792991}{81}\,\zeta_3 - \frac{337689}{4}\,\zeta_4\Big) \nonumber\\
&+ \frac{1}{\epsilon^{3}}\Big(\frac{61065607}{4374} - \frac{11293331}{243}\,\zeta_2
   - \frac{19211434}{243}\,\zeta_3 + 1170915\,\zeta_2\zeta_3 \nonumber\\
&\qquad\qquad - \frac{663347}{36}\,\zeta_4 - \frac{9682551}{5}\,\zeta_5\Big) \nonumber\\
&+ \frac{1}{\epsilon^{2}}\Big(\frac{233753824}{6561} - \frac{98474488}{729}\,\zeta_2
   - \frac{369358621}{1458}\,\zeta_3 + \frac{43527986}{81}\,\zeta_2\zeta_3 \nonumber\\
&\qquad\qquad + \frac{8006727}{2}\,\zeta_3^2 - \frac{4726789}{108}\,\zeta_4
   - \frac{129004046}{135}\,\zeta_5 - \frac{12915873}{4}\,\zeta_6\Big) \nonumber\\
&+ \frac{1}{\epsilon}\Big(\frac{6902006843}{78732} - \frac{787905026}{2187}\,\zeta_2
   - \frac{3258395261}{4374}\,\zeta_3 + \frac{488472526}{243}\,\zeta_2\zeta_3 \nonumber\\
&\qquad + \frac{748238681}{486}\,\zeta_3^2 - \frac{50999147}{324}\,\zeta_4
   + 13973850\,\zeta_3\zeta_4 - \frac{1381776247}{405}\,\zeta_5 \nonumber\\
&\qquad + \frac{234343089}{5}\,\zeta_2\zeta_5 - \frac{516035207}{216}\,\zeta_6
   - \frac{2451039993}{28}\,\zeta_7\Big) \nonumber\\
&+ \frac{49346968123}{236196} - \frac{5942543827}{6561}\,\zeta_2
   - \frac{13311176924}{6561}\,\zeta_3 + \frac{4719260804}{729}\,\zeta_2\zeta_3 \nonumber\\
&+ \frac{8078105887}{1458}\,\zeta_3^2 - 97531942\,\zeta_2\zeta_3^2
   - \frac{481253971}{972}\,\zeta_4 + \frac{128259761}{27}\,\zeta_3\zeta_4 \nonumber\\
&- \frac{26650957699}{2430}\,\zeta_5 + \frac{2987144672}{135}\,\zeta_2\zeta_5
   + 322288965\,\zeta_3\zeta_5 \nonumber\\
&- \frac{4991569747}{648}\,\zeta_6 - \frac{2460496909}{54}\,\zeta_7 - \frac{11117360553}{80}\,\zeta_8 \nonumber\\
&+ \frac{1035234}{5}\,\zeta_{5,3}\Bigg]
+\mathcal{O}(\epsilon).
\end{align}

\subsection{Checks}
We validated our calculation with the following checks, which test both the master integrals and the final soft functions.

\begin{enumerate}
\item We validate our methods by recomputing the lower-order contributions to the soft function with two emissions entering through N$^3$LO.
\item Starting from the same integrand, we computed the inclusive and differential soft functions separately. In each calculation, we mapped the integrals to families and performed the IBP reduction to master integrals. Using the phase-space IBPs described in section~\ref{sec:DE_xIBP}, we integrated the differential soft function over all differential variables and found agreement with the inclusive result (see eq.~\eqref{eq:Threshold_S_incl}).
\item We used two different methods to compute inclusive soft master integrals.
The first is via our improved \texttt{AMFlow} method for phase-space and loop integrals described in section~\ref{sec:AMFlow}. The second is via the evaluation of MB integrals in section~\ref{sec:MB} and we find complete agreement for all comparisons.
\item We postulated consistency relations among the boundaries of our differential equations in section~\ref{sec:DE_bc}.
We determined the boundaries of these differential equations by relating them to inclusive phase-space master integrals and find that the consistency relations are satisfied.
\item We derived dimensional shift identities for our inclusive master integrals, see section~\ref{sec:DimShift}.
We compute their solution via our \texttt{AMFlow}-based approach around $d=4$ and $d=6$ dimensions finding that these dimensional shift identities are satisfied.
\item We observe significant cancellations of polynomial complexity when representing the differential and inclusive soft functions in terms of canonical master integrals in contrast to intermediate steps of the computation.
\end{enumerate}

%% file: Chapters/Conclusions.tex
\section{Conclusions  \label{sec:Conclusions}}

In this article, we computed the contribution to the soft function for Higgs boson production in gluon fusion that arises from the square of the one-loop amplitudes with two soft real emissions, the RRV$\times$V contribution, at N$^4$LO in QCD.
We obtained it both for the inclusive cross section, where it is a distribution in the threshold variable $\bar z$, and for the Higgs-differential cross section, where it depends on the rapidity and the transverse momentum of the Higgs boson.
We provide both soft functions as needed for the finite term in $\epsilon$ in the
ancillary files.

The inclusive result contains distributions
in $\bar z$, with coefficients involving multiple zeta values up to weight
eight.
The differential result contains generalized polylogarithms in $x$
and distributions at $x$.
The results are not renormalized and therefore contain poles in $\epsilon$ up to $1/\epsilon^8$, which cancel against the remaining contributions to the soft function, the ultraviolet renormalization and the mass factorization.

In our calculation, we computed $109$ differential and $57$ inclusive soft master integrals, which contain linear propagators on both sides of the phase-space cut.
For the differential integrals, we derived a canonical system of differential equations in the single variable $x$ and fixed its boundary conditions with consistency relations and by relating to inclusive integrals.
We developed an eikonal variant of the auxiliary mass flow method and reconstructed the analytic Laurent coefficients from high-precision numerical values using the PSLQ algorithm for the inclusive soft master integrals.
By integrating the independently computed differential soft function, we recover our inclusive result, providing a stringent cross-check of our calculation.
In addition, we computed soft inclusive master integrals using MB representations of our integrals as an independent method and find agreement.
We describe our set-up and methods for integrand computations in detail in this article.
This includes integrand expansions around the soft limit, novel partial fraction algorithms for integrand simplification, checks combining dimensional recurrence relations and differential equations, and integration over phase space using single parameter IBPs.

The RRV$\times$V contribution is one of several ingredients of the N$^4$LO soft function.
Together with the four-loop form factor~\cite{Lee:2022nhh} and the RVV$\times$V contribution~\cite{Mistlberger:2025ksa}, it is one of the ingredients needed for the N$^4$LO cross section for Higgs boson production near threshold.
The remaining contributions to the soft function with up to four real emissions, as well as the terms beyond leading power in the threshold expansion, are required to obtain a complete prediction.
The Higgs-differential soft function can be used as well for the rapidity and transverse-momentum distributions of the Higgs boson in the soft limit.
The soft functions are universal objects beyond specific hard processes and our results will consequently be inputs to a larger range of calculations and phenomenology.

The methods developed here are not specific to this process.
Importantly, we plan to apply the eikonal auxiliary mass flow to the
remaining N$^4$LO contributions with additional real emissions.
Also, it would be interesting to extend the method to phase-space integrals with timelike eikonal propagators, e.g.\ for gravitational-wave physics~\cite{Herrmann:2021tct}.